\documentclass[a4paper,11pt]{article}
\pdfoutput=1

\usepackage{jheppub}

\usepackage[T1]{fontenc}
\usepackage{amsmath,amssymb}
\usepackage{booktabs}
\usepackage{microtype}
\usepackage{xspace}
\usepackage{xcolor}
\usepackage[compat=1.1.0]{tikz-feynman}
\tikzfeynmanset{warn luatex=false}

\newcommand{\TeV}{\ensuremath{\,\text{TeV}}}
\newcommand{\GeV}{\ensuremath{\,\text{GeV}}}
\newcommand{\pb}{\ensuremath{\,\text{pb}}}
\newcommand{\as}{\alpha_s}
\newcommand{\dd}{\mathrm{d}}
\newcommand{\pT}{p_T}
\newcommand{\kt}{k_\perp}
\newcommand{\order}[1]{\mathcal{O}(#1)}
\newcommand{\mgamc}{\textsc{MadGraph5\_aMC@NLO}\xspace}
\newcommand{\mcatnlo}{MC@NLO\xspace}
\newcommand{\pythia}{\textsc{Pythia8}\xspace}
\newcommand{\code}[1]{\texttt{#1}}
\newcommand{\clS}{\mathbb{S}}
\newcommand{\clH}{\mathbb{H}}
\newcommand{\Dens}{\mathcal{D}}
\newcommand{\PhiB}{\Phi_{\mathrm{B}}}
\newcommand{\PhiR}{\Phi_{\mathrm{R}}}
\newcommand{\glob}{global\xspace}
\newcommand{\loc}{local\xspace}
\newcommand{\locq}{local$\,{\times}\,r_q$\xspace}
\newcommand{\locqt}{local$\,{\times}\,r_qr_t$\xspace}

\title{MC@NLO matching to Pythia8 with local recoil: a proof of
  concept for $t$-channel single-top production}

\author[a]{Rikkert Frederix}
\author[b]{and Paolo Torrielli}

\affiliation[a]{Department of Physics, Lund University, Box 118, 221 00 Lund, Sweden}
\affiliation[b]{Dipartimento di Fisica, Universit\`a di Torino and INFN, Sezione di Torino,\\
Via P.~Giuria 1, I-10125 Torino, Italy}

\emailAdd{rikkert.frederix@fysik.lu.se}
\emailAdd{torriell@to.infn.it}

\abstract{
In \mgamc, the \mcatnlo matching to \pythia is defined for the global-recoil schemes of the shower. For processes with a $t$-channel
colour-singlet exchange, such as $t$-channel single-top production,
these global-recoil schemes do not respect the colour coherence of the
radiation, in contrast to the local recoil of the shower, in which
only the colour partner of the emitter absorbs the recoil. We present
a proof-of-concept
implementation of the \mcatnlo matching to \pythia with local recoil for the
$t$-channel production of a stable top quark. Moreover, we study two
corrections of the shower kernel that give the shower the soft and
collinear limits of the real-emission matrix elements for this
process. Compared to
global recoil, local recoil changes most inclusive observables by only
a few per cent, but reduces by
about $25$ to $45\%$ the rate of events with a second jet in
the rapidity interval between the top quark and the leading jet. This reduction is much larger than the
dependence of the local-recoil predictions on the hard scales and the
shower starting scale, whereas the global-recoil
prediction depends strongly on the shower starting scale. For the
radiation in the rapidity interval between the top quark and the
leading jet, a POWHEG prediction with local recoil lies between the local- and global-recoil \mcatnlo predictions.
}


\begin{document}
\maketitle
\flushbottom

\section{Introduction}
\label{sec:intro}

Next-to-leading-order (NLO) QCD calculations matched to parton showers
(NLO+PS)~\cite{Frixione:2002ik,Nason:2004rx,Frixione:2007vw,Alioli:2010xd,Hoeche:2011fd,Platzer:2011bc,Alwall:2014hca,Frederix:2020trv} are the standard for the simulation of scattering processes at the
Large Hadron Collider
(LHC).
In the \mcatnlo method~\cite{Frixione:2002ik}, the real-emission
matrix elements are combined with Monte Carlo (MC) counterterms, which
are the expansion of the shower to first order in the strong coupling
$\as$. These counterterms prevent the double counting of the first
emission, and they make the event weights finite only if they have
the same soft and collinear limits as the real-emission matrix
elements. In contrast to the POWHEG
method~\cite{Nason:2004rx,Frixione:2007vw}, in which the hardest
emission is generated independently of the shower, the MC
counterterms depend on all details of the first emission of the shower
that is used: its evolution variable, its splitting kernels and its
recoil scheme, i.e., the momentum mapping that absorbs the recoil of
an emission.
In the KrkNLO~\cite{Jadach:2015mza,Jadach:2016qti,Sarmah:2024hdk,Sarmah:2025vnb} and ESME~\cite{vanBeekveld:2025lpz} methods, which are designed to avoid negative weights, the first shower emission is corrected using the real-emission matrix elements and the shower's kinematic map, so that such matching prescriptions also depend on the recoil scheme.

In \mgamc~\cite{Alwall:2014hca,Frederix:2018nkq}, the MC counterterms
for \pythia~\cite{Sjostrand:2004ef,Bierlich:2022pfr} are defined for
the global-recoil schemes of the
shower~\cite{Alwall:2014hca,Frederix:2016rdc,Frederix:2020trv}. For final-state radiation
(FSR), the recoil of the first emission off $\clS$ events is shared
by all the other final-state partons, while for initial-state radiation (ISR) the recoil of an
emission is taken by the whole final state, which is the default in
\pythia. With global recoil, the kinematics of an emission does not
depend on the colour partner of the emitter. On one hand, this simplifies the
definition of the counterterms. On the other hand, however, this is not ideal, since for some
processes it does not respect the colour coherence of
the radiation. For instance, in Higgs production through vector-boson fusion (VBF), the
two incoming quarks are connected by colour only to the outgoing
quarks. Letting the whole final state absorb the recoil of the ISR
results in an unphysical enhancement of radiation in the central
rapidity region between the two tagging
jets~\cite{Jager:2020hkz,Hoche:2021mkv}, see also
ref.~\cite{Frixione:2013mta} for an earlier study of the matching
systematics in VBF. This is avoided
with the dipole-recoil option of
\pythia~\cite{Cabouat:2017rzi}, in which the recoil of the
radiation off an initial-final (IF) colour dipole is taken by the
final-state end of the dipole only, and in which the emissions off
the initial- and final-state ends of the dipole are described by a
single kernel. More generally, the role of the recoil in the
logarithmic accuracy of parton showers has received much attention in
recent
years~\cite{Dasgupta:2018nvj,Bewick:2019rbu,Dasgupta:2020fwr,Forshaw:2020wrq,vanBeekveld:2022zhl,Herren:2022jej,vanBeekveld:2023chs}.

Electroweak $t$-channel single-top production has the same colour
structure as VBF. It has been computed at NLO
QCD~\cite{Stelzer:1997ns,Harris:2002md,Campbell:2004ch,Campbell:2009ss}
and at NNLO QCD in the factorisable
approximation~\cite{Brucherseifer:2014ama,Berger:2016oht,Campbell:2020fhf},
while the non-factorisable corrections, which first appear at NNLO,
have been computed in ref.~\cite{Bronnum-Hansen:2022tmr}. Complete NLO
predictions, including electroweak corrections and non-resonant
contributions, are available for the fiducial $t$-channel
signature~\cite{Frederix:2019ubd}. The process has been matched to
parton showers at
NLO~\cite{Frixione:2005vw,Alioli:2009je,Frederix:2012dh}, also
including off-shell effects in the top-quark
decay~\cite{Frederix:2016rdc,vanBeekveld:2026mjv}, and for single-top
plus jet production with MiNLO~\cite{Carrazza:2018mix}. The
$t$-channel signature used in measurements at the
LHC~\cite{CMS:2018lgn,CMS:2019jjp,ATLAS:2024ojr} relies on a forward
spectator jet and on vetoes on additional jets, which makes it
particularly sensitive to the description of extra QCD radiation. In
ref.~\cite{Frederix:2019ubd}, the parton shower was found to reduce
the LO cross section in such a fiducial region by about a third, and
to increase the NLO one by about $8\%$. A faithful description of the
radiation pattern, and of the recoil in particular, is thus important
for this process.

Since the \mcatnlo counterterms in \mgamc correspond to the global-recoil schemes, \pythia's dipole recoil cannot be used directly in
\mcatnlo-matched simulations in \mgamc: the mismatch between the
counterterms and the actual first shower emission would spoil the NLO
accuracy. For this reason, in a recent comprehensive study of VBF
Higgs production, the \mcatnlo predictions of \mgamc were obtained
with the \textsc{Herwig} 7 shower only~\cite{Barone:2025jey}. A
partial solution is the two-step approach of
ref.~\cite{Frederix:2024psm}, proposed for matrix-element corrections
in top-quark decays, in which the first emission off $\clS$ events is
generated with global recoil, after which the shower may continue
with local recoil. Since, in the default setup, the global recoil of
the FSR is already restricted to the first emission, this is an
improvement only for the ISR, and only for the emissions after the
first one. In other
frameworks, \mcatnlo-type matching has been formulated~\cite{Hoeche:2011fd,Platzer:2011bc} for dipole
showers with local recoil~\cite{Schumann:2007mg,Platzer:2009jq}, based
on Catani--Seymour
factorisation~\cite{Catani:1996vz,Catani:2002hc}. In particular,
in ref.~\cite{Hoeche:2011fd} the first emission of the shower was
modified to reproduce the soft limit of the matrix elements, including its
subleading-colour terms. The \pythia and \textsc{Herwig} showers,
instead, are leading-colour showers, and the angular pattern of their
soft radiation does not agree with that of the matrix elements
either. In \mcatnlo, these mismatches are remedied with so-called G
functions~\cite{Frixione:2002ik,Frixione:2003ei,Alwall:2014hca}: in
a small region around the soft limit, they smoothly replace the MC
counterterms by the soft limit of the real-emission matrix elements.
Similar G functions around the collinear limits are used when the
shower does not feature the correct azimuthal correlations of the matrix
elements~\cite{Frixione:2003ei,Alwall:2014hca}.

In this paper, we present a proof of concept of \mcatnlo matching to
\pythia with local recoil in \mgamc, for $t$-channel single-top
production with a stable top quark in the five-flavour scheme. We
implement the local-recoil map of the shower in the FKS phase-space
generation~\cite{Frixione:1995ms,Frixione:1997np,Frederix:2009yq}, and
we construct the MC counterterms from the IF dipoles of the shower,
which describe the radiation off both ends of each colour line. We
find that the first-emission expansion of the shower reproduces
neither the hard-collinear limit of radiation off the outgoing light
quark, nor the soft limit of radiation off the massive top quark. As
discussed in refs.~\cite{Frixione:2002ik,Alwall:2014hca}, such
mismatches can either be handled with G functions in the MC
counterterms, or be avoided with a shower that has the correct
limits. We consider both: the unmodified \pythia shower with G
functions, extended to the hard-collinear limit, and two
modifications of the \pythia IF kernel  that restore the soft and
collinear limits, such that the counterterms need no G functions. We compare
these three local-recoil predictions with the default global-recoil one,
and we study their dependence on the G-function width, on the hard
scales and on the shower starting scale, as well as their differences
from a POWHEG prediction showered with local recoil.

This paper is organised as follows. In section~\ref{sec:recoil}, we
describe the local-recoil map, the corresponding first-emission
density and its singular limits. The matching, i.e., the phase-space
generation, the MC counterterms and the shower modifications, is
presented in section~\ref{sec:matching}, together with the validation
of the implementation. Results for $t$-channel single-top production at
the LHC are shown in section~\ref{sec:results}, and we conclude in
section~\ref{sec:conclusions}. Details of the matching implementation
and of the shower modifications are collected in
appendices~\ref{app:phasespace} and~\ref{app:pythia}, and the NLO+PS
predictions are compared with the corresponding LO+PS ones in
appendix~\ref{app:lops}.

\section{Local recoil and the first-emission expansion of the shower}
\label{sec:recoil}

\subsection{Process and colour structure}
\label{sec:process}

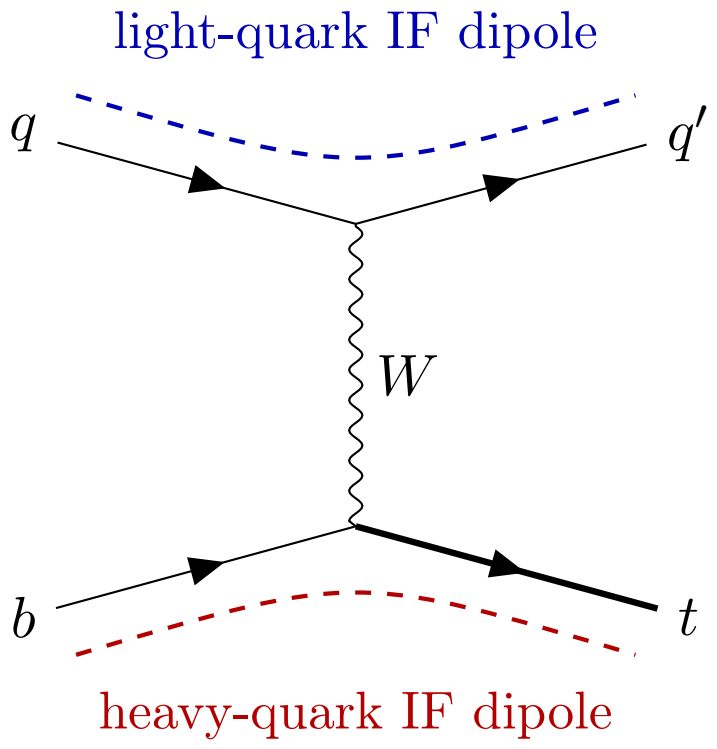
\begin{figure}[t]
  \centering
  \begin{tikzpicture}[baseline=(current bounding box.center)]
    \begin{feynman}
      \vertex (a) at (0, 1.6) {$q$};
      \vertex (v1) at (2.2, 1.0);
      \vertex (b) at (4.4, 1.6) {$q'$};
      \vertex (c) at (0, -1.6) {$b$};
      \vertex (v2) at (2.2, -1.0);
      \vertex (d) at (4.4, -1.6) {$t$};
      \diagram* {
        (a) -- [fermion] (v1) -- [fermion] (b),
        (v1) -- [boson, edge label=$W$] (v2),
        (c) -- [fermion] (v2) -- [fermion, very thick] (d),
      };
    \end{feynman}
    \draw[dashed, thick, blue!70!black] (0.35, 1.85) .. controls (2.2, 1.3) .. (4.05, 1.85);
    \draw[dashed, thick, red!70!black] (0.35, -1.85) .. controls (2.2, -1.3) .. (4.05, -1.85);
    \node[blue!70!black, font=\small] at (2.2, 2.25) {light-quark IF dipole};
    \node[red!70!black, font=\small] at (2.2, -2.25) {heavy-quark IF dipole};
  \end{tikzpicture}
  \caption{Born-level $t$-channel single-top production in the
    five-flavour scheme, with an indication of the two initial-final colour dipoles (dashed lines).}
  \label{fig:born}
\end{figure}

We consider $t$-channel single-top hadro-production in the five-flavour
scheme,
\begin{equation}
  pp\to t+j+X,
  \label{eq:process}
\end{equation}
at NLO in QCD, with a stable top quark of mass $m_t$ and massless
incoming partons. At the Born level, the process proceeds through the
partonic channels $q\,b\to q'\,t$ and $\bar q'\,b\to \bar q\,t$, with
the exchange of a $W$ boson in the $t$ channel, see
figure~\ref{fig:born}. In \mgamc, the process is generated with
\code{p p > t j \$\$ w+ w- [QCD]}, which excludes the $s$-channel $W$
boson. Since the $W$ boson carries no colour, the latter can only flow
from the incoming light (anti-)quark to the outgoing light
(anti-)quark, and from the incoming bottom quark to the top quark: the
Born process consists of two colour-disconnected lines, each of which
forms an initial-final (IF) colour dipole. At NLO, the interference between radiation
off the two lines vanishes upon colour summation; such
non-factorisable contributions first appear at
NNLO~\cite{Bronnum-Hansen:2022tmr}. The real emission
consists of gluon radiation off the light-quark line and off the
heavy-quark line, and of the channels with an incoming gluon that
splits into a quark--antiquark pair, one of which enters the Born
process.

\subsection{The local recoil map}
\label{sec:map}

With \code{SpaceShower:dipoleRecoil = on}~\cite{Cabouat:2017rzi},
\pythia describes the gluon emission off an IF dipole as a backward
ISR branching from the incoming parton, in which the latter's colour partner, i.e.~the final-state end of the dipole, absorbs the recoil. The same branching also describes
the emission off the final-state end of the dipole, which is therefore
not generated by the FSR, to avoid double counting. Consider a
real-emission configuration with an incoming massless quark with
momentum $p_a$, its outgoing colour partner with momentum $p_f$,
$p_f^2=m_f^2$, which is either the massless light quark ($m_f=0$) or
the top quark ($m_f=m_t$), and the emitted gluon with momentum $k$. We
define the invariants
\begin{equation}
  z=1-\frac{p_f\cdot k}{p_a\cdot(p_f+k)}\,,\qquad
  w=1-z\,,\qquad
  Q^2=2p_a\cdot k\,,\qquad
  \zeta=\frac{p_a\cdot p_f}{p_a\cdot(p_f+k)}\,.
  \label{eq:invariants}
\end{equation}
The momentum fraction $z$ is the backward-evolution variable of the
shower, with evolution variable $p_{\perp\mathrm{evol}}^2=wQ^2$. In
deep-inelastic scattering, $z$ and $\zeta$ coincide with the
variables $x$ and $z_1$ of ref.~\cite{Cabouat:2017rzi}. The local-recoil map projects the real-emission configuration onto the Born
configuration, denoted by tildes,
\begin{equation}
  \tilde p_a=z\,p_a\,,\qquad \qquad
  \tilde p_f=p_f+k-w\,p_a\,,
  \label{eq:projection}
\end{equation}
leaving all other momenta, including the other incoming parton,
unchanged. Momentum is conserved, since $p_a-\tilde p_a=p_f+k-\tilde
p_f$, and the definition of $z$ ensures that $\tilde p_f^2=m_f^2$:
the recoil changes the momentum of the colour partner, but preserves
its mass. This map has the same form as the Catani--Seymour map for an
initial-state emitter and a final-state
spectator~\cite{Catani:1996vz,Catani:2002hc}, and the momentum fraction
of the incoming parton changes as $x_a^{\mathrm{B}}=z\,x_a^{\mathrm{R}}$
between the Born and the real-emission configurations.
With the dipole
invariant $D=2\tilde p_a\cdot\tilde p_f$, one finds
\begin{equation}
  \zeta=1-\frac{zQ^2}{D}\equiv1-\delta\,,
  \label{eq:zeta}
\end{equation}
and the transverse momentum of the emission with respect to the dipole
is
\begin{equation}
  \kt^2=wQ^2\zeta-m_f^2\,\delta^2\,.
  \label{eq:kt}
\end{equation}

The inverse map, from a Born configuration and the radiation
variables $(z,Q^2,\varphi)$ to the real-emission configuration, can be
written in an invariant form. With the light-like vector $n_f=\tilde
p_f-m_f^2\,\tilde p_a/D$, which satisfies $2\tilde p_a\cdot n_f=D$, and
a space-like vector $k_\perp$ orthogonal to $\tilde p_a$ and $n_f$, with
$\kt\cdot\kt=-\kt^2$ and azimuth $\varphi$, the real-emission momenta are
\begin{equation}
  p_a=\frac{\tilde p_a}{z}\,,\qquad
  k=\left[\frac{w}{z}(1-\delta)-\frac{m_f^2}{D}\,\delta\right]\tilde p_a
  +\delta\,n_f+k_\perp\,,\qquad
  p_f=\tilde p_f+\frac{w}{z}\,\tilde p_a-k\,.
  \label{eq:inverse}
\end{equation}
These momenta satisfy $k^2=0$, $p_f^2=m_f^2$ and $2p_a\cdot k=Q^2$. The
physical region is given by
\begin{equation}
  x_a^{\mathrm{B}}<z<1\,,\qquad\qquad
  0<\delta<\frac{wD}{wD+z\,m_f^2}\,,
  \label{eq:support}
\end{equation}
where the latter condition stems from requiring $\kt^2>0$. This is the
kinematic support of the map. The shower restricts its emissions
further, through its starting scale, its cutoff and, for heavy quarks,
flavour thresholds. Of these, only the starting scale enters the MC
counterterms, see eq.~\eqref{eq:damping} below, while the FKS
subtraction covers the full kinematic support. Including the flux
factors, the real-emission phase space factorises as
\begin{equation}
  \frac{\dd x_a^{\mathrm{R}}\,\dd\PhiR}{2\hat s_{\mathrm{R}}}
  =\frac{\dd x_a^{\mathrm{B}}\,\dd\PhiB}{2\hat s_{\mathrm{B}}}\;
  \frac{\dd z\,\dd Q^2\,\dd\varphi}{32\pi^3}\,,
  \label{eq:measure}
\end{equation}
for both a massless and a massive colour partner, where $\hat
s_{\mathrm{R}}=\hat s_{\mathrm{B}}/z$ are the partonic centre-of-mass
energies squared.

\subsection{The first-emission density}
\label{sec:density}

To first order in $\as$, the probability that the shower emits a gluon
off the IF dipole of a Born configuration with squared matrix element
$B$ is given by the density
\begin{equation}
  \frac{\Dens_0}{B}=\frac{2g_s^2}{zQ^2}\,C_F\,\frac{1+z^2}{1-z}\,,
  \qquad g_s^2=4\pi\as\,,\qquad C_F=\frac{4}{3}\,,
  \label{eq:stockdensity}
\end{equation}
with respect to the measure of eq.~\eqref{eq:measure}, and with the
parton luminosity evaluated for the real-emission configuration. After
the azimuthal integration, this is the familiar backward-evolution
probability $(\as/2\pi)\,(\dd Q^2/Q^2)\,\dd z\,P_{qq}(z)/z$, with
$P_{qq}(z)=C_F(1+z^2)/(1-z)$, where the factor $1/z$ arises from the
ratio $x_a^{\mathrm{R}}f(x_a^{\mathrm{R}})/[x_a^{\mathrm{B}}f(x_a^{\mathrm{B}})]$
of the parton densities in the backward evolution. Hence, the \pythia kernel
for the IF dipoles is the DGLAP kernel of the incoming
quark~\cite{Cabouat:2017rzi}, independently of the momentum fraction
$\zeta$ of the outgoing colour partner. For the channels with an
incoming gluon that splits into a quark that enters the Born process,
the corresponding density is
\begin{equation}
  \frac{\Dens_{g\to q\bar q}}{B}=\frac{2g_s^2}{zQ^2}\,T_R\left[z^2+(1-z)^2\right],
  \qquad T_R=\frac{1}{2}\,,
  \label{eq:gqqdensity}
\end{equation}
which has no soft singularity.

These densities hold for massless incoming quarks, as in the
five-flavour calculation. In its backward evolution, \pythia retains
the masses of incoming charm and bottom quarks~\cite{Bierlich:2022pfr}: for these, the
numerators of the $q\to qg$ and $g\to q\bar q$ kernels become
$1+z^2-2z(1-z)^2m_q^2/p_{\perp\mathrm{evol}}^2$ and
$z^2+(1-z)^2+2z(1-z)m_q^2/p_{\perp\mathrm{evol}}^2$, respectively, and
close to the quark-mass threshold an incoming bottom or charm quark is
forced to originate from a gluon splitting. These effects are not
included in the MC counterterms. The mass terms decrease as
$m_q^2/p_{\perp\mathrm{evol}}^2$ at large evolution scales, whereas
the forced conversion acts near threshold. As in the usual matching of
a massless five-flavour calculation to the shower, we neglect these
effects, which are power suppressed for infrared-safe observables at
hard scales. They are not suppressed for observables that are
sensitive to transverse momenta of the order of the bottom-quark
mass, such as the fraction of events with $\pT(t+j_1)<5\GeV$, see
section~\ref{sec:distributions}.

In FKS subtraction~\cite{Frixione:1995ms,Frixione:1997np,Frederix:2009yq},
the real-emission phase space is partitioned into sectors in which the
gluon can only become collinear to one parton, in this case either to
the incoming quark or to its outgoing colour partner. For the massive
top quark, this sector contains no collinear
singularity, but it contributes to the soft one. Since a single
IF dipole of the shower describes both these regions, we use the same
local map, eq.~\eqref{eq:projection}, in both FKS sectors, and we
divide the density between them with
\begin{equation}
  \chi_{\mathrm{I}}=\frac{p_f\cdot k}{p_f\cdot k+p_a\cdot k}\,,\qquad\qquad
  \chi_{\mathrm{F}}=\frac{p_a\cdot k}{p_f\cdot k+p_a\cdot k}\,,\qquad\qquad
  \chi_{\mathrm{I}}+\chi_{\mathrm{F}}=1\,.
  \label{eq:partition}
\end{equation}
In this way, the density summed over the two sectors is the one of
eq.~\eqref{eq:stockdensity}. Adding independent ISR and FSR
counterterms instead would double count the radiation. The
density of eq.~\eqref{eq:gqqdensity} only contributes to the
initial-state sector.

\subsection{Soft and collinear limits}
\label{sec:limits}

In the collinear limit of the gluon and the incoming quark, $Q^2\to0$
at fixed $z$, one has $\zeta\to1$ and eq.~\eqref{eq:stockdensity}
reproduces the Altarelli--Parisi kernel. Likewise, in the soft limit,
eq.~\eqref{eq:stockdensity} reproduces the eikonal factor of the
dipole,
\begin{equation}
  \frac{\Dens_{0}}{B}\;\to\;2g_s^2C_F\,\frac{p_a\cdot p_f}{(p_a\cdot k)(p_f\cdot k)}\,.
  \label{eq:eikonal}
\end{equation}
There are, however, two limits in which the shower density differs
from QCD.

The first is the limit in which the gluon is collinear to an outgoing
massless quark. With $s_{fk}=2p_f\cdot k=wD/z$, this limit corresponds
to $w\to0$ at fixed $\zeta$, where $\zeta$ becomes the momentum
fraction of the outgoing quark. The coefficient of $2g_s^2/s_{fk}$ is
\begin{equation}
  \text{shower, eq.~\eqref{eq:stockdensity}:}\quad\frac{2\,C_F}{1-\zeta}\,,\qquad\qquad
  \text{QCD:}\quad C_F\,\frac{1+\zeta^2}{1-\zeta}\,.
  \label{eq:finalcollinear}
\end{equation}
The shower thus reproduces the soft-collinear splitting,
but not its hard-collinear part: the difference, $C_F(1+\zeta)$,
multiplies the collinear singularity $1/s_{fk}$. 
This was already noted in ref.~\cite{Cabouat:2017rzi}, where it was argued that the single IF description is adequate given its good overall agreement with the DIS matrix elements, while a separate final-initial description would require a non-trivial change of variables.
For the shower
itself, this is a reasonable approximation. For \mcatnlo matching, it
implies that the difference between the real-emission matrix element
and the MC counterterm has a non-integrable collinear singularity.

The second is the soft limit of the radiation off the heavy-quark
line. For a massive colour partner, the soft current of QCD
gives~\cite{Catani:2002hc}
\begin{equation}
  \frac{\Dens_{\mathrm{QCD,soft}}}{B}
  =2g_s^2C_F\,\frac{p_a\cdot p_f}{(p_a\cdot k)(p_f\cdot k)}
  -g_s^2C_F\,\frac{m_t^2}{(p_f\cdot k)^2}\,.
  \label{eq:softcurrent}
\end{equation}
The second term, the self-eikonal of the top quark, is responsible for
the dead cone around the top quark. It is not generated by the shower:
the top-quark mass enters the local recoil map, eq.~\eqref{eq:inverse},
and its phase-space boundary, eq.~\eqref{eq:support}, but not the
kernel of eq.~\eqref{eq:stockdensity}. Since the rightmost term in eq.~\eqref{eq:softcurrent} scales as the inverse
square of the gluon energy, the difference between the real-emission
matrix element in eq.~\eqref{eq:softcurrent} and the MC counterterm in eq.~\eqref{eq:eikonal} has a non-integrable soft
singularity. Conversely, we note that the radiation off the light-quark line has the
correct soft limit.

\section{MC@NLO matching with local recoil}
\label{sec:matching}

\subsection{Phase-space generation}
\label{sec:phasespace}

The MC counterterms must be evaluated with the Born configuration that
the shower would start from. We therefore implement the local-recoil
map of section~\ref{sec:map} in the FKS phase-space generation of \mgamc, in both FKS sectors
of each IF dipole, including the inverse map and the massive top quark.
The FKS radiation variables, the energy fraction $\xi$ of the gluon
and the cosine $y$ of its angle with respect to the emitting parton, are
defined in the partonic centre-of-mass frame of the real-emission
configuration. In the initial-state sector, $\xi$ is in general
different from the variable $w=1-z$ of the local-recoil map, and, at
fixed Born configuration and gluon direction, it is not a monotonic
function of $w$: a given value of $\xi$ can correspond to two values
of $w$. We therefore generate the radiation in this sector in terms of
$(w,y,\varphi)$, which covers the phase space continuously. The
resulting $\xi$, which enters the real-emission contribution, and the
Jacobian are given in appendix~\ref{app:radvariables}.

As a consequence, the soft singularity in the initial-state sector is
subtracted in $w$ rather than in $\xi$. The two variables are
proportional only near the soft limit, $\xi=a\,w+\order{w^2}$, with a
coefficient $a$ that depends on the direction of the gluon. The
integrated soft counterterms of \mgamc, which correspond to a
subtraction in $\xi$~\cite{Frixione:1995ms}, can nevertheless be used
unchanged, provided that the finite remainder of the change of
variable from $\xi$ to $w$, which we derive in
appendix~\ref{app:softsubtraction}, is added to the $\clS$ events.
Since $\xi=w$ in the
limit in which the gluon is collinear with the incoming parton, the integrated collinear
counterterms and the PDF counterterms are not affected.

\subsection{MC counterterms with G functions}
\label{sec:Gfunctions}

Schematically, and suppressing the sums over FKS sectors and colour
dipoles, the $\clS$- and $\clH$-event contributions of \mcatnlo
are~\cite{Frixione:2002ik,Alwall:2014hca}
\begin{equation}
  \clS:\quad B+V+I+\int\dd\Phi_{\mathrm{rad}}\left(\Dens_{\mathrm{MC}}-\Dens_{\mathrm{FKS}}\right),\qquad\qquad
  \clH:\quad R-\Dens_{\mathrm{MC}}\,,
  \label{eq:SH}
\end{equation}
where $R$ and $V$ are the real-emission and virtual contributions,
$\Dens_{\mathrm{FKS}}$ the FKS counterterms and $I$ their integrated counterparts, and
$\Dens_{\mathrm{MC}}$ the MC counterterm. Both $\clS$ and $\clH$
contributions are finite only if $\Dens_{\mathrm{MC}}$ has the same soft and
collinear singularities as $R$. As discussed in
section~\ref{sec:limits}, this is not the case for
$\Dens_{\mathrm{MC}}=d(q)\,\chi\,\Dens_0$, the first-emission density of the
shower in the sector, see eqs.~\eqref{eq:partition} and~\eqref{eq:damping}. In \mgamc, the mismatch in the
soft limit, which is due to the leading-colour approximation of the
\pythia and \textsc{Herwig} showers and to the angular pattern of
their soft radiation, is solved by replacing the MC counterterm by
the soft limit of the real-emission matrix element in the soft region, through a G
function~\cite{Frixione:2002ik,Frixione:2003ei,Alwall:2014hca}.
For the present process, interference between soft-gluon emission from the light- and heavy-quark lines vanishes at NLO, see section~\ref{sec:process}. The local-recoil shower considered here therefore reproduces the soft behaviour with the sole exception of the dead-cone suppression around the top quark. It also fails to reproduce the hard-collinear limit associated with the outgoing light quark, see section~\ref{sec:limits}, so the G-function replacement must be extended to this region as well.

Let $S$, $C$ and $SC$ denote the soft, collinear and
soft-collinear FKS counterterms of a sector, including their sector
functions. We define the smooth profile
\begin{equation}
  g_h(v)=\begin{cases}
    0\,, & v\le0\,,\\[2pt]
    \dfrac{(v/h)^2}{(v/h)^2+(1-v/h)^2}\,, & 0<v<h\,,\\[8pt]
    1\,, & v\ge h\,,
  \end{cases}
  \label{eq:profile}
\end{equation}
with width $h$, and we replace the MC counterterm of each sector in
eq.~\eqref{eq:SH},
\begin{equation}
  \Dens_{\mathrm{MC}}\;\to\;\Dens_G=d(q)\Big\{g_h(w)\,\chi\,\Dens_0+\left[1-g_h(w)\right]
  \Big[S+\left[1-g_h(1-y)\right]\left(C-SC\right)\Big]\Big\}.
  \label{eq:DG}
\end{equation}
Here, $y$ is the FKS angular variable of the sector, and $\chi$ is the partition $\chi_{\mathrm{I}}$ or
$\chi_{\mathrm{F}}$ of eq.~\eqref{eq:partition}, which assigns the
density of the dipole to the sector. It multiplies only the shower
density, since the FKS counterterms already contain the sector
function. In the notation of ref.~\cite{Alwall:2014hca}, $1-g_h$ plays the role
of the G function. Eq.~\eqref{eq:DG} follows the combination of soft,
collinear and soft-collinear replacements of
ref.~\cite{Frixione:2003ei} (eq.~(B.43) there), but restricts the
replacement to the region $w<h$ and uses the same width $h$ in the
angular profile $g_h(1-y)$, so that $h$ is the only parameter of the
prescription. The variable $w=1-z$ vanishes both for
soft gluons and for gluons collinear to the outgoing quark at finite
$\zeta$, so that $g_h(w)$ removes both mismatches of
section~\ref{sec:limits}. The damping profile
\begin{equation}
  d(q)=1-g_1\!\left(\frac{q-\mu_1}{\mu_2-\mu_1}\right),
  \label{eq:damping}
\end{equation}
is the function $D$ of ref.~\cite{Alwall:2014hca} (see
eqs.~(2.113)--(2.116) there), where $\mu_1$ and $\mu_2$ delimit the
range of shower starting scales of the Born dipole. In \mgamc, the
starting scale of each event
is generated in this range, such that the probability that it exceeds
$q$ is $d(q)$. The MC counterterms therefore include this factor,
evaluated with the evolution variable of the shower,
$q^2=p_{\perp\mathrm{evol}}^2=wQ^2$. It multiplies the replacement
terms as well, since otherwise the replacement would be active above
the shower starting scale. The
density of eq.~\eqref{eq:gqqdensity} has the correct collinear limit
and needs no replacement. We use $h=0.01$ as default value.

The difference between the first-emission density of the shower,
$\Dens_{\mathrm{PS}}=d(q)\,\Dens_0$, and the MC counterterm, summed
over the two sectors of the dipole, leads to a mismatch in the expansion of an infrared-safe observable $O$,
\begin{equation}
  \delta\sigma[O]=\int\dd\PhiR\,\left(\Dens_{\mathrm{PS}}-\Dens_G\right)
  \left[O(\PhiR)-O(\PhiB)\right],
  \label{eq:mismatch}
\end{equation}
which is restricted to the region $w<h$ and vanishes as $h\to0$.
Here, as in the MC counterterms, the shower cutoff and the masses of
incoming heavy quarks are neglected, see sections~\ref{sec:map}
and~\ref{sec:density}; eq.~\eqref{eq:mismatch} only describes the
mismatch due to the G functions.
These are the same power-suppressed effects as discussed in
ref.~\cite{Alwall:2014hca} for the soft G functions. At
finite $h$, this mismatch is not suppressed by an additional power of
$\as$, namely, it is not beyond the NLO accuracy of the matching, and the dependence on $h$ should be considered a matching
uncertainty. The mismatch vanishes as $h\to0$, but a smaller $h$
leads to larger cancellations between the event weights, and its size
at finite $h$ must be assessed by varying $h$, see
section~\ref{sec:gwidth}.

\subsection{Corrections to the Pythia8 kernel}
\label{sec:patches}

As noted in ref.~\cite{Alwall:2014hca}, for a shower with the correct
soft behaviour, the MC counterterms can be constructed without G
functions. For the $t$-channel single-top process, this requires two
corrections of the IF kernel of \pythia, which we have implemented in
\textsc{Pythia}~8.318 as optional weights in the veto step of the backward
evolution.

The first correction replaces the numerator of the kernel for an incoming quark
that emits a gluon, with an outgoing quark or antiquark as colour
partner,
\begin{equation}
  C_F\frac{1+z^2}{1-z}\;\longrightarrow\;C_F\frac{z^2+\zeta^2}{1-z}\,,
  \qquad\text{i.e.}\qquad
  r_q=\frac{z^2+\zeta^2}{1+z^2}\,.
  \label{eq:rq}
\end{equation}
In the physical region, $0\le\zeta\le1$ and thus $0\le r_q\le1$. In the
soft limit and in the collinear limit of the incoming quark, $r_q\to1$,
whereas in the collinear limit of the outgoing quark, $z\to1$, $r_q\to(1+\zeta^2)/2$, as required by
eq.~\eqref{eq:finalcollinear}. The numerator $z^2+\zeta^2$ is the one
of the singular part of the matrix element for DIS, cf.\
ref.~\cite{Cabouat:2017rzi}.\footnote{In DIS, \pythia uses this
  numerator, together with the finite terms of the matrix element, in
  a matrix-element correction of the first emission.}
Away from the
singular limits, however,
$r_q$ is a choice, which modifies the finite part of the emission rate,
also on the heavy-quark line.

The second correction multiplies the kernel for an incoming quark that emits a
gluon, with the top quark as colour partner, by
\begin{equation}
  r_t=1-\frac{m_t^2\,(p_a\cdot k)}{2(p_a\cdot p_f)(p_f\cdot k)}
     =1-\frac{m_t^2z^2Q^2}{w\,\zeta D^2}
     =\frac{\kt^2}{wQ^2\zeta}\,.
  \label{eq:rt}
\end{equation}
Multiplying the eikonal factor of eq.~\eqref{eq:eikonal} by $r_t$ gives
exactly the massive soft current of eq.~\eqref{eq:softcurrent}. In the
rest frame of the top quark, $r_t=(1+\cos\theta_{ak})/2$, with
$\theta_{ak}$ the angle between the incoming quark and the gluon; hence
$0\le r_t\le1$.
The zero of $r_t$ at $\theta_{ak}=\pi$ corresponds to the dead cone: in the centre-of-momentum frame of the incoming quark and the top, the zero lies along the top’s direction of motion, with the surrounding suppression confined to a narrow angular region when the top is highly relativistic.
Since the top quark is massive, $r_t$ does not correct a collinear
singularity, but suppresses the soft radiation in the direction of the
top quark. In the collinear limit of the incoming quark, $r_t\to1$.
As for $r_q$, the extension of $r_t$ away from the soft limit is a
choice, which modifies the finite part of the emission rate. Since the
corrections are applied before an emission is accepted, they
change the Sudakov form factor consistently with the emission rate.
Since $r_q$ and $r_t$ are bounded by one, the overestimates of the
trial emissions remain valid. Both corrections are switched off by
default; their implementation is described in appendix~\ref{app:pythia}.

With both corrections, the MC counterterm for the heavy-quark line is
\begin{equation}
  \frac{\Dens_2}{B}=\frac{2g_s^2}{zQ^2}\,C_F\,\frac{z^2+\zeta^2}{1-z}\,r_t\,,
  \label{eq:D2}
\end{equation}
and the one for the light-quark line is the same without $r_t$. For
massless incoming quarks, these have the correct soft and collinear
limits, so the MC counterterms can be used without G functions, i.e.,
$\Dens_{\mathrm{MC}}=d(q)\,\chi\,\Dens_2$ in each sector. In this case, the soft
singularities cancel only in the sum over the FKS sectors and colour
dipoles, see section~\ref{sec:sectorsums}.

With only the $r_q$ correction, the outgoing-quark collinear limit is
correct, but the soft limit of the heavy-quark line is not. In that
case, we use eq.~\eqref{eq:DG} with the corrected density, but with
the profile $g_h(\xi)$ in the energy fraction $\xi$ of the gluon in the
partonic centre-of-mass frame of the real-emission configuration,
which is independent of the FKS sector, instead of $g_h(w)$. In this
case, the replacement is thus active for gluon energies below
$h\sqrt{\hat s_{\mathrm{R}}}/2$ in that frame.

The $r_t$ correction applies to the current colour connection between
an incoming quark and the top quark. Hence it also applies to
subsequent emissions, as long as this connection is intact, for
example after an emission off the light-quark line. After a gluon
emission off the heavy-quark line, the top quark forms a final-final
dipole with the gluon, which is not modified: \pythia already includes
the mass effects of the top quark in its FSR~\cite{Norrbin:2000uu}, as
well as an additional suppression for a gluon that recoils against a
massive quark~\cite{Bierlich:2022pfr}. Configurations in which a top quark is
colour-connected to an incoming gluon, for example after a backward
$g\to b\bar b$ splitting, are not modified either. The corrections
change the hard-emission rates and the shower beyond the first
emission, and we make no claim about the logarithmic accuracy of the
modified shower. Matrix-element corrections are switched off in all
our simulations, as is usually recommended for \mcatnlo matching (see
refs.~\cite{Frixione:2023hwz,Frederix:2024psm} for a discussion); in
any case, they would have to be redefined with respect to the modified
emission rates.

\subsection{Sums over FKS sectors and colour dipoles}
\label{sec:sectorsums}

Eq.~\eqref{eq:SH} suppresses the sums over FKS sectors and colour
dipoles, which we now make explicit. For gluon emission, each of the
two IF dipoles of the Born process, $j=\ell$ for the light-quark line
and $j=h$ for the heavy-quark line, contributes to two FKS sectors:
$r=\mathrm{I}$, in which the gluon can become collinear to the incoming
quark, and $r=\mathrm{F}$, which is associated with the outgoing colour
partner and contains the collinear singularity for the light quark,
whereas for the top quark it only contributes to the soft singularity.
We label these four sectors by $\beta=(j,r)$ and denote their sector
functions, the standard FKS sector functions of
\mgamc~\cite{Frederix:2009yq}, by ${\cal S}_\beta$, with
$\sum_\beta {\cal S}_\beta=1$. For the \loc and \locq predictions, the MC
counterterm $M_\beta$ of sector $\beta$ is given by
eq.~\eqref{eq:DG}, with the shower density $\Dens_j$, the evolution
variable $q_j$ and the Born configuration of dipole $j$, the partition
$\chi_r$, and the FKS counterterms and the angular variable $y_\beta$
of sector $\beta$. For the \locq prediction, the shower density
includes the correction $r_q$, and the profile $g_h(w_j)$ is replaced
by $g_h(\xi)$, see section~\ref{sec:patches}. For the \locqt
prediction, $M_\beta=d(q_j)\,\chi_r\Dens_{2,j}$, with the corrected
density $\Dens_{2,j}$ of eq.~\eqref{eq:D2}, without
$r_t$ for the light-quark line. The channels with an incoming gluon
contribute only to initial-state sectors, with the density of
eq.~\eqref{eq:gqqdensity}, which has no soft singularity. For example,
in $g\,u\to d\,t\,\bar b$, the gluon splits into a $b\bar b$ pair
whose $b$ quark enters the Born process $u\,b\to d\,t$, so that this
channel only contributes to the initial-state sector of the
heavy-quark line.

The partition $\chi_r$ of the dipole density differs from the
partition of the phase space by the FKS sector functions. In the collinear
limits, this is irrelevant: when the gluon becomes collinear to the
incoming quark or to the outgoing light quark of dipole $j$, both
${\cal S}_\beta$ and $\chi_r$ tend to one for the corresponding sector, and
$M_\beta$ has the collinear limit of the real-emission matrix element
$R$, through the kernel corrections or through the G-function
replacement. The collinear singularities therefore cancel sector by
sector. In the soft limit, $R$ tends to the sum ${\cal E}_\ell+{\cal E}_h$ of the
soft limits of the radiation off the two colour lines, which do not
interfere at NLO, see section~\ref{sec:process}. In sector $\beta$, the
real-emission contribution ${\cal S}_\beta R$ thus contains the soft radiation
off both lines, whereas the MC counterterm contains only the fraction
$\chi_r$ of the soft radiation off line $j$. With G functions, $M_\beta$
tends to the FKS soft counterterm of sector $\beta$, and the soft
singularities cancel sector by sector as well. Without G functions,
i.e., for the \locqt prediction, $M_{(j,r)}\to\chi_r{\cal E}_j$, and the soft
singularities cancel only in the sum over all sectors,
\begin{equation}
  \sum_\beta\left({\cal S}_\beta R-M_\beta\right)\;\longrightarrow\;
  \left({\cal E}_\ell+{\cal E}_h\right)\sum_\beta {\cal S}_\beta
  -\sum_{j=\ell,h}{\cal E}_j\sum_{r=\mathrm{I},\mathrm{F}}\chi_r=0\,.
  \label{eq:softsum}
\end{equation}

We therefore construct the $\clS$ and $\clH$ events from the sums over
all sectors, rather than sector by sector,
\begin{eqnarray}
&&  \clS:\quad B+V+I+\sum_\beta\int\dd\Phi_{\mathrm{rad},\beta}
  \left(M_\beta-{\cal D}_{\rm FKS,\beta}\right)+\sum_{\beta,\,r=\mathrm{I}}L_\beta\,,
  \nonumber\\[4pt]
&&  \clH:\quad {\cal S}_\alpha\Big(R-\sum_\beta M_\beta\Big).
  \label{eq:SHsums}
\end{eqnarray}
Here, $R$, $M_\beta$ and ${\cal D}_{\rm FKS,\beta}$ are densities with respect to the
real-emission phase space of eq.~\eqref{eq:measure}, including the
flux factors and the parton luminosities, so that they can be summed
at a given real-emission configuration; $\dd\Phi_{\mathrm{rad},\beta}$
includes the Jacobian of the phase-space parametrisation of sector
$\beta$. For the $\clS$ events, the real-emission configurations of sector
$\beta$ are generated from the Born configuration with the local map
of dipole $j$, eq.~\eqref{eq:inverse}. ${\cal D}_{\rm FKS,\beta}$ denotes the FKS
counterterms of sector $\beta$, and $L_\beta$ the finite term of
eq.~\eqref{eq:softreference} for the initial-state sectors, integrated
over the direction of the gluon, see appendix~\ref{app:softsubtraction}.
For the soft cancellation of
eq.~\eqref{eq:softsum} to hold point by point in the $\clS$
integrand, the soft limits of all sectors must be evaluated at the
same soft-gluon momentum. Since the sectors use different frames and
energy variables, we generate them from a single gluon direction in
the Born centre-of-mass frame and with the same physical gluon energy
in the soft limit, see appendix~\ref{app:commonsoft}. For the $\clH$ events, a
real-emission configuration is generated with the phase-space
parametrisation of sector $\alpha$, and the MC counterterms of all
sectors are subtracted at this configuration, each with its own Born
configuration. The difference $R-\sum_\beta M_\beta$ is integrable,
and the sum over $\alpha$ gives the $\clH$-event contribution of
eq.~\eqref{eq:SH}. In both cases, the contributions of all sectors are
summed before the events are unweighted. Further details are given in
appendix~\ref{app:sums}.

The construction above relies on features of $t$-channel single-top
production that do not hold in general. Because of the colour-singlet
exchange, the Born process consists of two IF dipoles, and every
coloured parton has exactly one colour partner. Each dipole thus
contributes to exactly two FKS sectors, both of which can be generated with the local map of that dipole, and its density is divided between them by
$\chi_r$. Since the two lines do not interfere at NLO, the soft limit
of the real-emission matrix element is the sum ${\cal E}_\ell+{\cal E}_h$
of the eikonal factors of the two dipoles, each with the colour factor
$C_F$. This is the form that a leading-colour dipole shower generates;
with the dead cone of the top quark included through the $r_t$
correction, the shower has the exact soft limit, thereby allowing the cancellation in eq.~\eqref{eq:softsum} and the construction of the \locqt prediction without G functions. Finally, incoming gluons only appear in
the real emission, through $g\to q\bar q$ splittings, which have no
soft singularity.

For Born processes with more than two colour-connected partons, or
with gluons, the soft limit contains colour correlations between all
pairs of coloured partons, which a leading-colour shower does not
reproduce: G functions then remain necessary in the soft region, as in
the global-recoil matching of
\mgamc~\cite{Frixione:2003ei,Alwall:2014hca}. A gluon in the Born
process has two colour partners, so that the soft radiation in its FKS
sectors comes from two dipoles with different local maps. Moreover,
the present construction covers only IF dipoles. Since local recoil is
in general not possible for II dipoles, whose incoming partons must
remain along the beam axis, what is missing for general processes is the matching of FF dipoles with local recoil, which
requires its own map and phase-space parametrisation. Processes with the same colour structure as the present
one, such as Higgs production through VBF and vector-boson scattering,
involve only massless quarks and should only require the $r_q$
correction.

\subsection{The four predictions}
\label{sec:predictions}

\begin{table}[t]
  \centering
  \begin{tabular}{@{}llll@{}}
    \toprule
    Prediction & Recoil & IF kernel numerator & MC counterterm\\
    \midrule
    \glob & global & standard & default~\cite{Alwall:2014hca}\\
    \loc & local & $1+z^2$ & $\Dens_G$ with $g_h(w)$\\
    \locq & local & $z^2+\zeta^2$ & $\Dens_G$ with $g_h(\xi)$\\
    \locqt & local & $(z^2+\zeta^2)\,r_t$ & $d(q)\,\Dens_2$\\
    \bottomrule
  \end{tabular}
  \caption{The four \mcatnlo predictions: the recoil scheme of
    \pythia, the numerator of its IF kernel, which multiplies
    $C_F/(1-z)$, and the MC counterterms. The numerator is given for
    the heavy-quark line; the $r_t$ factor does not apply to the
    light-quark line. The G-function width is $h=0.01$; the \locqt
    prediction needs no G functions.}
  \label{tab:predictions}
\end{table}

The four predictions that we compare are summarised in
table~\ref{tab:predictions}. The \glob prediction is the default of
\mgamc, with the global-recoil schemes of \pythia. The \loc, \locq and
\locqt predictions use \pythia with local recoil, without and with the
kernel corrections of section~\ref{sec:patches}, and the corresponding
MC counterterms. For the latter two, we use private builds of
\textsc{Pythia}~8.318 with the corrections switched on; with the corrections
switched off, these builds reproduce the unmodified \pythia shower.
Apart from the phase-space parametrisation and the MC counterterms,
the four predictions use the same short-distance cross sections, the
same parameters and the same functional prescription for the shower
starting scales. The numerical values of the latter can nevertheless
differ between the predictions, since they depend on the Born
configuration and the colour dipole, and thus on the recoil map. We have checked that the distributions of the shower starting
scales, normalised to the sum of the absolute weights, are very
similar for the four predictions, for both $\clS$ and $\clH$ events.

\subsection{Validation}
\label{sec:validation}

We have tested the implementation of the local-recoil map for both
beams, for quarks and antiquarks and for a massless and a massive
colour partner. In particular, we have verified the closure of the
forward and inverse maps, the preservation of masses and of the
momenta not involved in the emission, the boundaries of the phase
space and the Bjorken fractions.  The phase-space measure has been
compared with the numerical determinant of the Cartesian phase-space
parametrisation, and the finite soft term of
appendix~\ref{app:softsubtraction} with the dimensionally regulated
energy integral.

Since the phase-space parametrisation does not change the NLO cross
section, the fixed-order results obtained with the default FKS maps
and with the local map must agree.  We have verified this for the
total cross section, with the production setup of
section~\ref{sec:setup}, for two choices of the parameters that
delimit the ranges in which the soft and collinear counterterms are
subtracted numerically, $(\xi_{\mathrm{S,cut}},\delta_{\mathrm
  S})=(0.5,1)$ and $(0.25,0.5)$. The results must not depend on these
parameters either, which for the local map also tests the finite term
of appendix~\ref{app:softsubtraction}. Combining three independent
integrations for each case, we find $132.08\pm0.05\pb$ and
$132.05\pm0.05\pb$ with the default maps, and $132.10\pm0.06\pb$ and
$132.02\pm0.06\pb$ with the local map, respectively, where the
uncertainties are statistical. The four results agree within these
uncertainties, which correspond to about $0.06\%$ for the difference
between the two maps. Neither MC counterterms nor showers enter this
comparison.

For all subprocesses, the real-emission matrix elements approach the
FKS counterterms in the soft and collinear limits, as verified with
the standard tests of \mgamc. The MC counterterms approach them as
well: in the collinear limits sector by sector, and in the soft limit
either sector by sector, with G functions, or after the sum over
sectors and dipoles of section~\ref{sec:sectorsums}, for the \locqt
prediction. The infrared poles of the virtual corrections cancel.

The shower density of eq.~\eqref{eq:stockdensity} has been compared
with the unmodified \textsc{Pythia}~8.318 at the level of individual
emissions. For 1200 accepted first emissions, for both beams and for
quarks and antiquarks, we have verified that the recoil map of
section~\ref{sec:map} reproduces the kinematics of the shower and that
the colour partner is selected correctly. For 100 of them, we have
verified that the analytic density of eq.~\eqref{eq:stockdensity}, for
massless incoming quarks, agrees with the branching density of the
shower at the same kinematics. The same checks have been performed for 100
accepted emissions for each of the two shower modifications, together
with the bounds $0\le r_q,r_t\le1$, and we have verified that the
modified builds with the corrections switched off reproduce the
unmodified shower exactly. These pointwise checks test the map, the
colour routing and the analytic form of the density. They do not test
the no-emission probability of the shower, nor the mass and threshold
effects of incoming heavy quarks, which the MC counterterms neglect.

\section{Results for \texorpdfstring{$t$}{t}-channel single-top production at the LHC}
\label{sec:results}

\subsection{Setup}
\label{sec:setup}

We consider $pp$ collisions at $\sqrt{s}=13\TeV$, with $m_t=173\GeV$,
the NNPDF2.3 NLO parton densities~\cite{Ball:2012cx} and renormalisation and factorisation scales
\begin{equation}
  \mu_R=\mu_F=\frac{H_T}{2}\,,\qquad\qquad
  H_T=\sum_{i\in\mathrm{final}}\sqrt{m_i^2+p_{T,i}^2}\,,
  \label{eq:scales}
\end{equation}
where the sum runs over all final-state particles of the hard
process. No cuts are applied at generation level. For each of the four
predictions of table~\ref{tab:predictions}, we generate $10^7$
unweighted events with \mgamc and shower them with
\textsc{Pythia}~8.318. Only top quarks are generated, i.e., no antitop
quarks. For the
studies of section~\ref{sec:uncertainties}, we have generated further,
statistically independent samples of $10^6$ events each, with the same
setup: for the \loc and \locq predictions with the G-function widths
$h=0.005$ and $0.02$; for the \locq and \locqt predictions with the
G-function prescription of the \loc prediction; and for all four
predictions with the shower starting scales multiplied by $1/2$, $1$
and $2$, including event weights for variations of the hard scales
$\mu_R$ and $\mu_F$.

\begin{table}[t]
  \centering
  \begin{tabular}{@{}lcc@{}}
    \toprule
    \pythia setting & \glob & local recoil\\
    \midrule
    \code{SpaceShower:dipoleRecoil} & off & on\\
    \code{TimeShower:globalRecoil} & on & off\\
    \bottomrule
  \end{tabular}
  \caption{The recoil settings of \pythia for the \glob prediction and
    for the three local-recoil predictions.}
  \label{tab:settings}
\end{table}

The recoil settings of \pythia are listed in table~\ref{tab:settings}.
The \glob prediction uses the global-recoil settings of the default
\mgamc interface, in which the recoil of the first FSR emission off
$\clS$ events is shared by all final-state partons and the recoil of
an ISR emission is taken by the whole final state. The three
local-recoil predictions use \code{SpaceShower:dipoleRecoil = on},
which, as required, is not combined with global recoil for FSR.
For all four predictions, we switch off all effects that are not
related to the perturbative QCD shower, i.e., QED and weak showers,
multiple parton interactions, beam remnants, primordial transverse
momentum, colour reconnection and hadronisation, and we keep the top
quark stable. Matrix-element corrections are switched off as well,
see section~\ref{sec:patches}. The regularisation of the ISR at small
transverse momenta, \code{SpaceShower:pT0Ref}, is switched off, while
the shower cutoff remains active, and the shower uses the NNPDF2.3
QCD+QED NLO parton densities included in \pythia
(\code{PDF:pSet = 15}). The shower starting scales and their smooth
damping are the default ones of \mgamc.

\subsection{Analysis}
\label{sec:analysis}

Final-state partons, apart from the top quark, are clustered into jets
with the anti-$k_T$ algorithm~\cite{Cacciari:2008gp} with $R=0.4$, as
implemented in \textsc{FastJet}~\cite{Cacciari:2011ma}. Jets are
required to have $\pT>20\GeV$ and $|y|<4.5$, and they are ordered in
transverse momentum. The leading jet $j_1$ is a proxy for the
spectator jet; it is not identified by flavour or by its origin. In
particular, $j_1$ can originate from additional radiation, for example
from the antiquark of an initial-state gluon splitting, rather than from
the outgoing light quark of the Born process, which can also lead to
migrations between the selections. We consider three selections:
\begin{itemize}
\item ALL: all events;
\item TAG: events with $\pT(j_1)>30\GeV$;
\item GAP: events in TAG with, in addition, $|y(t)-y(j_1)|>3$ and
  $m(t,j_1)>500\GeV$.
\end{itemize}
The GAP selection is similar to typical VBF selections, with the top
quark taking the place of one of the tagging jets; it serves as a
diagnostic of the radiation pattern, rather than as an experimental
fiducial region. To study the
position of the second jet $j_2$ with respect to the top quark and the
leading jet, we use the oriented Zeppenfeld variable~\cite{Rainwater:1996ud}
\begin{equation}
  z^*_{j_2}=s\,\frac{y(j_2)-\frac{1}{2}\left[y(t)+y(j_1)\right]}{|y(j_1)-y(t)|}\,,
  \qquad\qquad
   s=\mathrm{sign}\left[y(j_1)-y(t)\right],
  \label{eq:zstar}
\end{equation}
for which the top quark is at $z^*=-1/2$ and the leading jet at
$z^*=+1/2$, independently of their orientation. For this variable, we
require $|y(j_1)-y(t)|>1$, in addition to the TAG or GAP selections.
For a selection with cross
section $\sigma_{\mathrm{sel}}$, we define the fraction of events with a
small transverse momentum of the top-quark--leading-jet system and the
fraction of events with the second jet in the rapidity interval between
the top quark and the leading jet,
\begin{equation}
  F_{<5}=\frac{\sigma_{\mathrm{sel}}\big(\pT(t+j_1)<5\GeV\big)}{\sigma_{\mathrm{sel}}}\,,
  \label{eq:lowrecoilfrac}
\end{equation}
\begin{equation}
  C_{j_2}=\frac{\sigma_{\mathrm{sel}}\big(|z^*_{j_2}|<1/2\big)}{\sigma_{\mathrm{sel}}}\,.
  \label{eq:centralfrac}
\end{equation}
In $C_{j_2}$, the numerator requires a second jet and, as for $z^*$,
$|y(j_1)-y(t)|>1$, whereas the denominator is the cross section of the
complete selection, including the events without a second jet.
Finally, we define the gap fraction $f_{\mathrm{gap}}(Q_0)$ as the
fraction of events in a selection that have no jet with $\pT\ge Q_0$ in the rapidity interval between the top quark and
the leading jet. Since jets are required to have $\pT>20\GeV$, we
consider $Q_0\ge20\GeV$.

All uncertainties shown are statistical, unless stated otherwise. The
\mcatnlo event weights are signed, and their uncertainties are computed
from the sum of the squared weights. For fractions of a cross section,
such as the gap fraction, the correlation between the numerator and
the denominator is taken into account. The dependence of the
predictions on the G-function width, the separation of the effects of
the kernel corrections from those of the G functions, the dependence
on the hard and shower starting scales and a comparison with POWHEG
are discussed in section~\ref{sec:uncertainties}. We do not consider
PDF uncertainties.

\subsection{Rates and event weights}
\label{sec:rates}

\begin{table}[t]
  \centering
  \begin{tabular}{@{}lcccc@{}}
    \toprule
    & \glob & \loc & \locq & \locqt\\
    \midrule
    ALL [pb] & $132.15\pm0.10$ & $132.03\pm0.08$ & $131.98\pm0.07$ & $132.08\pm0.06$\\
    TAG [pb] & $101.72\pm0.09$ & $99.87\pm0.07$ & $100.12\pm0.06$ & $100.22\pm0.05$\\
    GAP [pb] & $18.25\pm0.04$ & $18.02\pm0.03$ & $18.12\pm0.03$ & $18.02\pm0.02$\\
    \midrule
    TAG, $N_{\mathrm{jets}}\ge2$ [pb] & $52.99\pm0.06$ & $48.07\pm0.04$ & $47.69\pm0.04$ & $45.92\pm0.03$\\
    GAP, $N_{\mathrm{jets}}\ge2$ [pb] & $8.98\pm0.03$ & $6.98\pm0.02$ & $6.90\pm0.01$ & $6.55\pm0.01$\\
    TAG, $|z^*_{j_2}|<1/2$ [pb] & $10.79\pm0.03$ & $7.89\pm0.02$ & $7.72\pm0.01$ & $7.61\pm0.01$\\
    GAP, $|z^*_{j_2}|<1/2$ [pb] & $4.02\pm0.02$ & $2.37\pm0.01$ & $2.31\pm0.01$ & $2.27\pm0.01$\\
    \midrule
    $N_{\mathrm{eff}}/N$ & $0.174$ & $0.260$ & $0.362$ & $0.466$\\
    negative-weight fraction & $29.1\%$ & $24.5\%$ & $19.9\%$ & $15.9\%$\\
    \bottomrule
  \end{tabular}
  \caption{Cross sections in the three selections, in the selections with at least two jets, and with the second jet in the rapidity interval between the top quark and the leading jet; for the latter, $|y(j_1)-y(t)|>1$ is required in addition, which only affects the TAG selection. The last two rows give the effective sample size of the total cross section relative to the number of events, and the fraction of negative-weight events inferred from it. The uncertainties are the statistical uncertainties of the event samples; they do not include the uncertainty of the phase-space integration, which affects the overall normalisation.}
  \label{tab:rates}
\end{table}

The cross sections in the three selections defined above are given in the upper part
of table~\ref{tab:rates}. The total cross section is not affected by
the MC counterterms, and the four predictions agree to within $0.13\%$.
The largest difference, between the \glob and \locq predictions,
corresponds to 1.4 times the statistical uncertainties given in the
table. The integration uncertainties of the normalisations of these
two samples, of $0.09\%$ and $0.26\%$, are not included; with them, the
difference corresponds to 0.4 standard deviations. The total cross
sections also agree with the fixed-order
NLO cross section of section~\ref{sec:validation},
$132.08\pm0.05\pb$, to within $0.1\%$. Since the integrated MC
counterterms cancel between the $\clS$ and $\clH$ events, this also
tests their cancellation at that level. The fiducial cross sections
are smaller with local recoil, by about $2\%$ in the TAG and by about
$1\%$ in the GAP selection.
The differences are larger for the cross
sections that require additional radiation. With at least two jets,
the local-recoil cross sections are lower by $9$ to $13\%$ in the TAG
and by $22$ to $27\%$ in the GAP selection. With the second jet between
the top quark and the leading jet, they are lower by $27$ to $30\%$ in
the TAG and by $41$ to $44\%$ in the GAP selection.
In the GAP selection, the fraction of events with at least two jets that satisfy $|z^*_{j_2}|<1/2$ (the ratio of the third to the second GAP entry in table~\ref{tab:rates}) decreases from $45\%$ with global recoil to $33$--$35\%$ with local recoil. Thus, local recoil changes not only the overall two-jet rate but also the fraction of second jets lying between the top quark and the leading jet.

In each sample, all events have the same absolute weight. The four
samples have the same number of events, but their statistical
precision is different, due to the different fractions of negative
weights. For unweighted events with a fraction $f$ of negative weights,
the effective sample size is
\begin{equation}
  N_{\mathrm{eff}}=\frac{\left(\sum_iw_i\right)^2}{\sum_iw_i^2}=N\left(1-2f\right)^2,
  \label{eq:neff}
\end{equation}
with $N$ the number of events. The effective sample size of
the total cross section increases from $0.174\,N$ with global recoil
to $0.260\,N$, $0.362\,N$ and $0.466\,N$ for the \loc, \locq and \locqt
predictions, respectively, i.e., the fraction of negative weights
decreases from $29.1\%$ to $24.5\%$, $19.9\%$ and $15.9\%$. To reach
the same statistical precision for the total cross section, the \locqt
prediction thus requires only about $37\%$ of the number of events of
the \glob one. The gain depends on the observable and on the selection: for both the TAG and GAP
fiducial cross sections, the effective sample size of the \locqt
prediction is larger than the \glob one by a factor of $2.8$, compared to $2.7$ for the total cross section. Moreover,
a smaller number of events need not imply the same reduction of the
computing time, which also depends on the efficiency of the
integration and of the unweighting. The reduction by the kernel
corrections is consistent with the expectation that they bring the MC
counterterms closer to the real-emission matrix elements, which
reduces the $\clH$-event contributions and the cancellations between
the $\clS$- and $\clH$-event contributions. We have not studied in
detail why the local recoil by itself already reduces the fraction of
negative weights. The fraction of negative weights could be reduced
further with methods that we have not used here: folding, i.e., the
integration over several radiation configurations of an $\clS$ event
before unweighting~\cite{Nason:2007vt,Alioli:2010xd,Frederix:2020trv}, Born
spreading~\cite{Frederix:2023hom}, or the MC@NLO-$\Delta$
matching~\cite{Frederix:2020trv}.

\subsection{Distributions}
\label{sec:distributions}

\begin{figure}[t]
  \centering
  \includegraphics[width=0.49\textwidth]{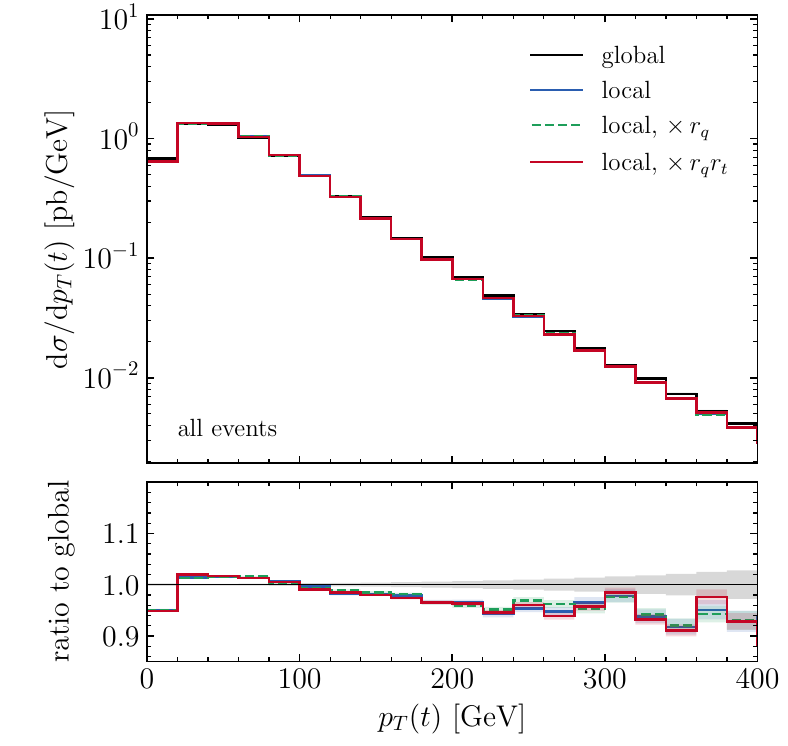}\hfill
  \includegraphics[width=0.49\textwidth]{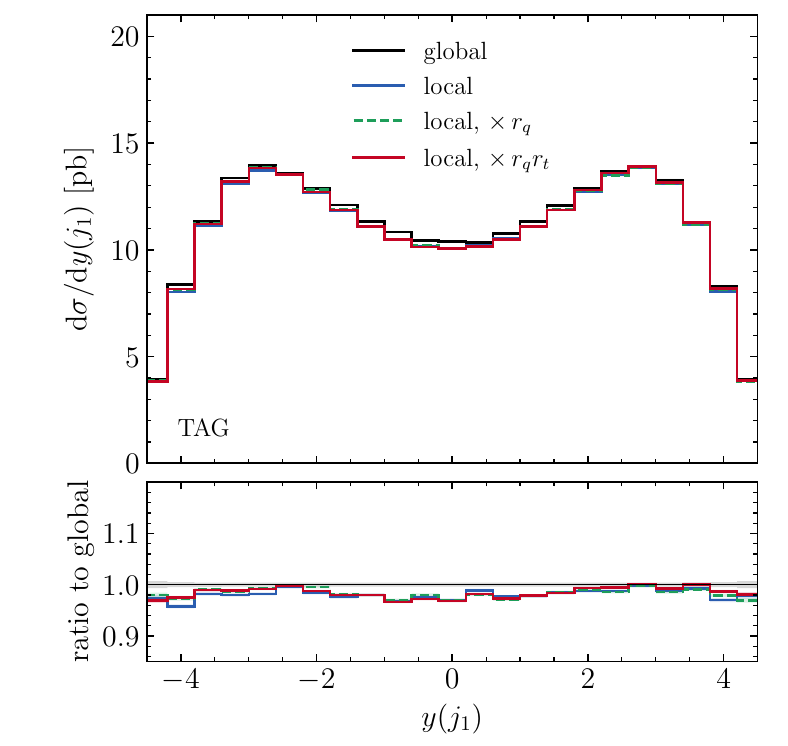}
  \caption{Transverse momentum of the top quark for all events (left),
    and rapidity of the leading jet in the TAG selection (right). The
    lower panels show the ratios to the \glob prediction. The bands
    show the statistical uncertainties; in the lower panels, the
    coloured bands show the statistical uncertainties of the respective
    predictions divided by the \glob prediction, and the gray band
    shows the relative statistical uncertainty of the \glob
    prediction.}
  \label{fig:inclusive}
\end{figure}

Observables that are inclusive over additional radiation, such as
those of the top quark and the leading jet, are described at NLO
accuracy. Observables that require a second jet are described at LO
accuracy by the real-emission matrix elements, while a third and
further jets, as well as the regions of a small transverse momentum of
the top-quark--leading-jet system and of near back-to-back top quarks
and leading jets, are determined by the shower. For the gap fraction,
the probability $1-f_{\mathrm{gap}}$ of an additional jet in the gap is
described at LO accuracy, and the shower resums the logarithms of
$Q_0$ over the hard scale.

We start with observables that are described at NLO accuracy, in
figure~\ref{fig:inclusive}. The transverse momentum of the top quark
and the rapidity of the leading jet agree to within a few per cent
between the four predictions. The largest difference is in the tail of
the top-quark transverse momentum, which is about $4$--$5\%$ lower with
local recoil between 200 and $400\GeV$. This is consistent with the
fact that, with global recoil, the top quark also absorbs part of the
recoil of the ISR off the light-quark line, whereas with local recoil
such a recoil is taken by the outgoing light quark only. Other
observables of the top quark and the leading jet, such as their
rapidity difference and invariant mass, agree to within about $3\%$
(not shown). This agreement is a result of the NLO matching: at LO+PS,
where all radiation is generated by the shower, the recoil scheme
changes such observables considerably more. A discussion on LO+PS results is presented in appendix~\ref{app:lops}.

\begin{figure}[t]
  \centering
  \includegraphics[width=0.49\textwidth]{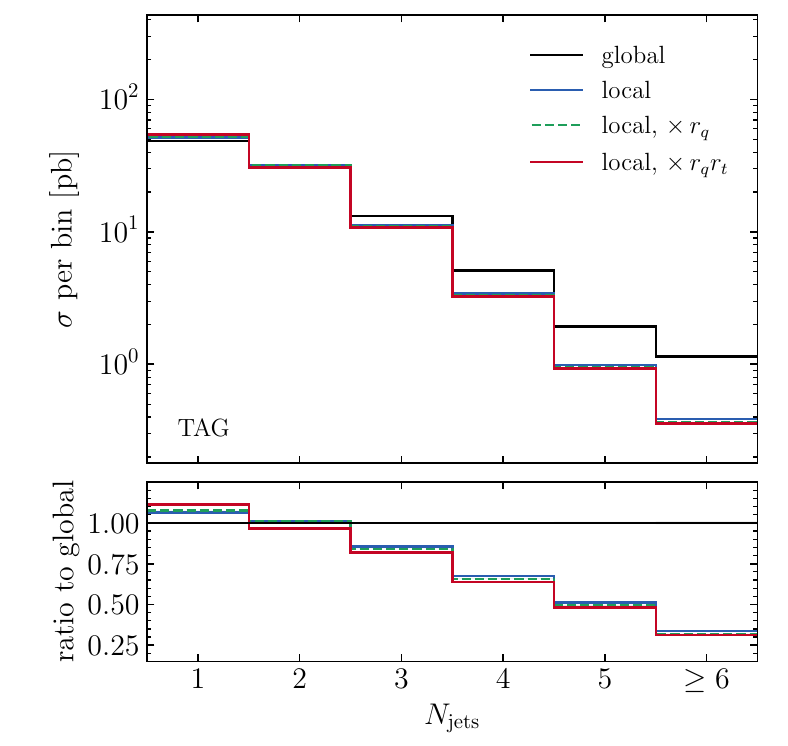}\hfill
  \includegraphics[width=0.49\textwidth]{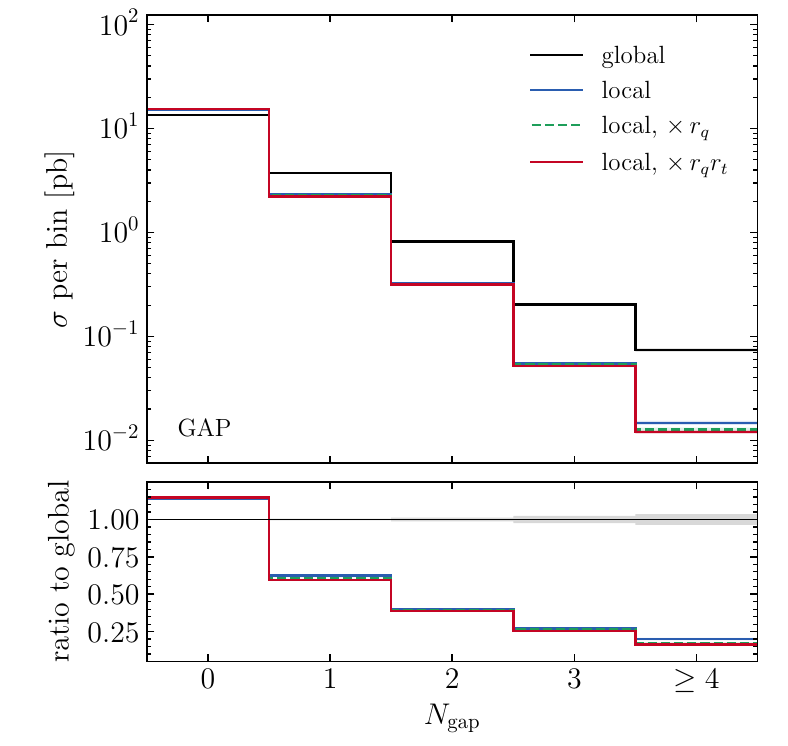}
  \caption{Jet multiplicity in the TAG selection (left) and multiplicity
    of jets, other than the leading jet, in the rapidity interval
    between the top quark and the leading jet in the GAP selection
    (right). The rightmost bins include the higher multiplicities. Lower
    panels and bands are as in figure~\ref{fig:inclusive}.}
  \label{fig:multiplicities}
\end{figure}

The jet multiplicities are shown in figure~\ref{fig:multiplicities}.
In the TAG selection (left panel), with local recoil, the rate of events with one jet increases by $6$
to $11\%$ and the one with two jets changes by at most $3\%$, while
those with more jets are strongly reduced: by $15$ to $18\%$ for three
jets, by about a third for four jets, by about a half for five jets,
and by about a factor of three for six or more jets. In the GAP selection (right panel), the rates of events with one, two and
three jets in the rapidity gap are reduced by about $40\%$, $60\%$ and
$75\%$, respectively. Apart from the two leftmost multiplicity bins (one and two jets for the TAG selection, zero and one for the GAP selection), which are
described at NLO and LO accuracy, respectively, these multiplicities
are determined by the shower, and the significant differences between the
predictions reflect the impact of different shower recoil schemes. In the global case, the recoil of each ISR emission,
and of the first FSR emission off $\clS$ events, is distributed over the whole final
state, including the hard jets and the top quark. As in VBF Higgs
production~\cite{Jager:2020hkz}, this results in more radiation, in
particular in the central region.

\begin{figure}[t]
  \centering
  \includegraphics[width=0.49\textwidth]{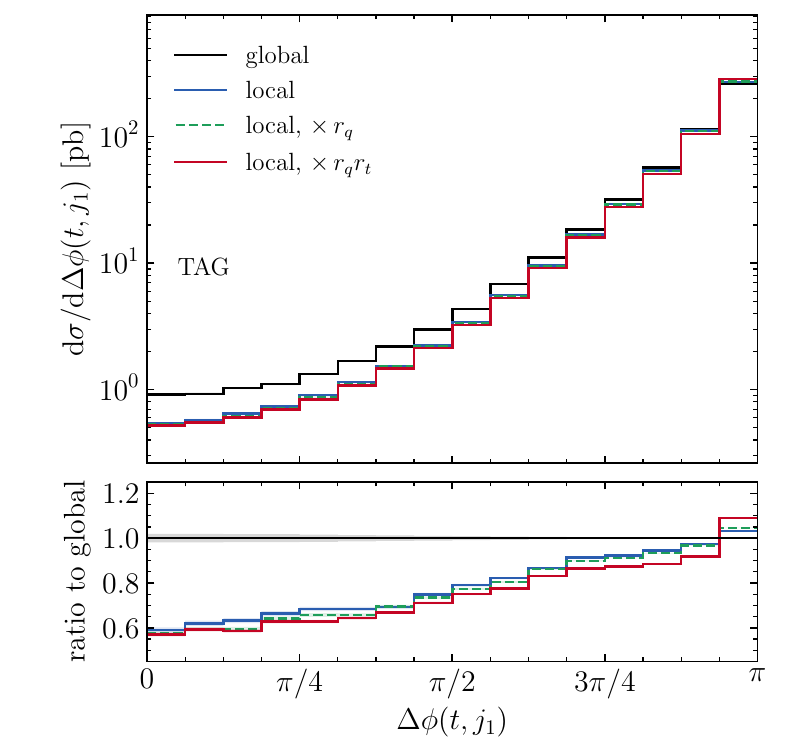}\hfill
  \includegraphics[width=0.49\textwidth]{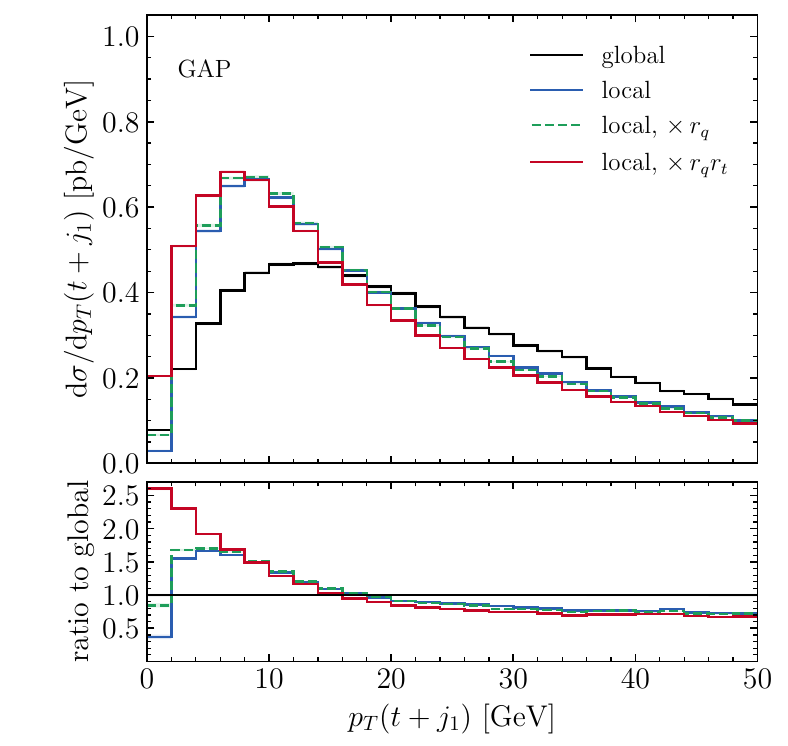}
  \caption{Azimuthal separation between the top quark and the leading
    jet in the TAG selection (left), and transverse momentum of the
    system of the top quark and the leading jet in the GAP selection
    (right). Lower panels and bands are as in figure~\ref{fig:inclusive}.}
  \label{fig:recoil}
\end{figure}

The recoil of the top-quark--leading-jet system against additional
radiation is shown in figure~\ref{fig:recoil}. At the Born level, the
top quark and the leading jet are back to back. With local recoil, the
rate of configurations far from back to back is lower: by about $40\%$
for $\Delta\phi(t,j_1)<\pi/4$ and by about $30\%$ for
$\pi/4<\Delta\phi(t,j_1)<\pi/2$ in the TAG selection (left panel), and by about a
half in the GAP selection (not shown).
With only one additional parton, transverse-momentum conservation implies that, for $\Delta\phi(t,j_1)<\pi/2$, the other final-state parton must have a larger transverse momentum than $j_1$. Since $j_1$ is the leading jet within the acceptance, this harder parton must lie outside it, at $|y|>4.5$; it is excluded from the jet collection, but the event can still pass the selection. This region is therefore populated both by such real-emission configurations, described at LO accuracy, and by configurations with multiple emissions generated by the shower, making it particularly sensitive to the jet acceptance and shower evolution. Consistently with this picture, the transverse momentum of the top-quark--leading-jet system is
smaller with local recoil, with up to $30\%$ lower rates for
$\pT(t+j_1)>40\GeV$ in the GAP selection (right panel). At small values of
$\pT(t+j_1)$, below $5\GeV$, the local-recoil predictions differ among
themselves, with the \locqt prediction being significantly higher both in the TAG and in the GAP selection. This region,
which contains between $5$ and $11\%$ of the cross section, is
sensitive to all soft radiation, including the shower cutoff and the
treatment of the bottom-quark mass in the shower, which the MC
counterterms neglect, see section~\ref{sec:density}, and the $r_t$
correction suppresses the soft radiation off the top quark in the
direction of its dead cone. In the GAP selection, the \loc prediction
is lower than the \locq one in this region, in particular in the first
bin, where it is negative, see section~\ref{sec:gwidth}. As shown in
section~\ref{sec:uncertainties}, this region depends strongly on the
G-function width, through the mismatch of eq.~\eqref{eq:mismatch},
and the difference between the \loc and \locq predictions is due to
their different G-function profiles, whereas the effect of the $r_t$
correction is not. The latter is nevertheless mainly an effect of the
matching rather than of the shower radiation: at LO+PS, the $r_t$
correction changes this region by a few per cent only, see
appendix~\ref{app:lops}.

\begin{figure}[t]
  \centering
  \includegraphics[width=0.49\textwidth]{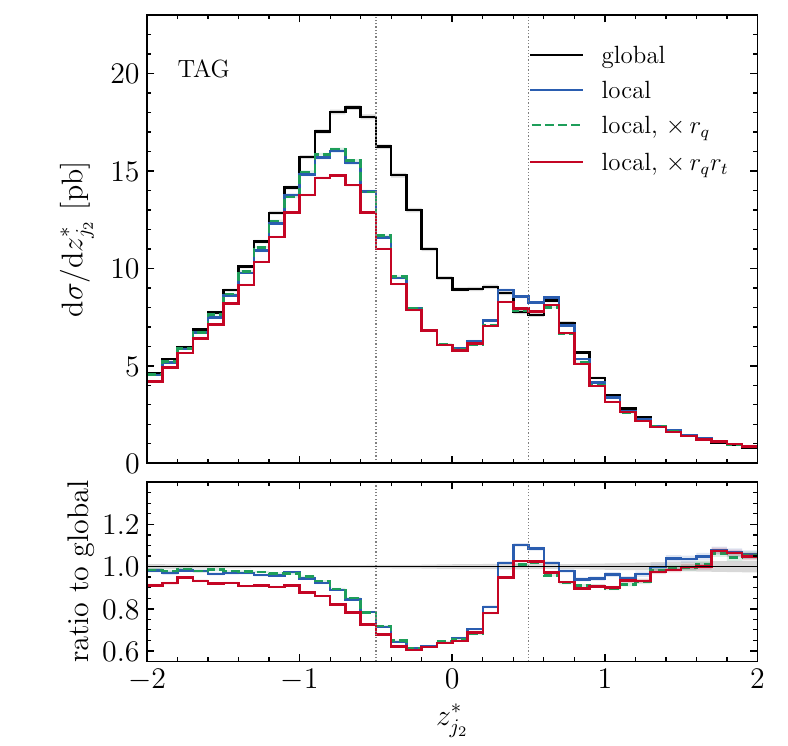}\hfill
  \includegraphics[width=0.49\textwidth]{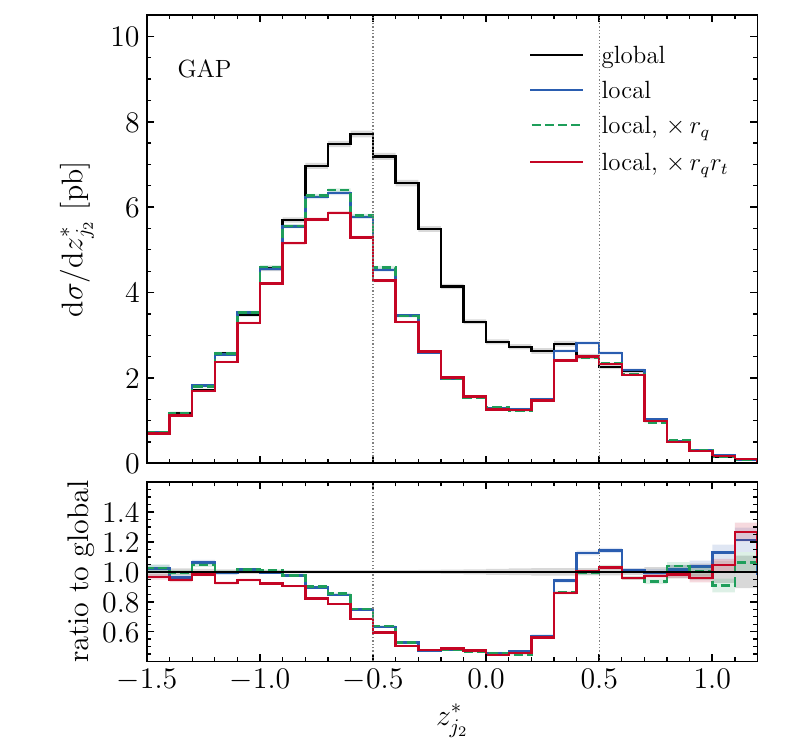}
  \caption{Oriented Zeppenfeld variable of the second jet,
    eq.~\eqref{eq:zstar}, in the TAG (left) and GAP (right) selections,
    with $|y(j_1)-y(t)|>1$. The top quark is at $z^*=-1/2$ and the
    leading jet at $z^*=+1/2$, as indicated by the dotted lines.
    Lower panels and bands as in figure~\ref{fig:inclusive}.}
  \label{fig:zstar}
\end{figure}

The position of the second jet is shown in figure~\ref{fig:zstar} for the TAG (left panel) and GAP (right panel) selection. The
second jet is mostly found close to the top quark, with a maximum just
outside the rapidity interval between the top quark and the leading
jet, and with a second maximum close to the leading jet.
Local recoil strongly suppresses second jets in the rapidity interval between the top quark and the leading jet. In the half closer to the top quark, $-1/2<z^*_{j_2}<0$, the rate is reduced relative to global recoil by about one third (one half) in the TAG (GAP) selection.
This is qualitatively similar to
what has been observed in VBF Higgs
production~\cite{Jager:2020hkz,Hoche:2021mkv}. Outside the interval,
the differences between global and local recoil are smaller, and the
distributions show the effects of the two kernel corrections.
Integrated over the region just
beyond the leading jet, $1/2<z^*_{j_2}<1$, the \loc prediction agrees with
the \glob one in the TAG selection and is about $6\%$ higher in the GAP
selection, whereas the fraction of events with the second jet there is
lower by roughly $6\%$ for
the \locq prediction than for the \loc one, and similarly for the
\locqt prediction. To the extent that the leading jet
originates from the outgoing light quark, this is consistent with the
effect of the $r_q$ correction, which reduces the hard-collinear
radiation off this quark: in the unmodified shower, the corresponding
numerator, $2$ instead of $1+\zeta^2$, overestimates it. Just beyond
the top quark, $-1<z_{j_2}^*<-1/2$, the fraction of events with a second jet
decreases by $8\%$ from the \locq to the \locqt prediction. This is consistent with
the expected effect of the $r_t$ correction, which suppresses the soft
radiation off the top quark in its direction of motion. Across the
\loc, \locq and \locqt predictions, however, also the G-function
prescription changes, from the profile $g_h(w)$ to $g_h(\xi)$ and then
to no G functions. We
separate the effects of the kernel corrections from those of the G
functions in section~\ref{sec:commong}.

\begin{figure}[t]
  \centering
  \includegraphics[width=0.49\textwidth]{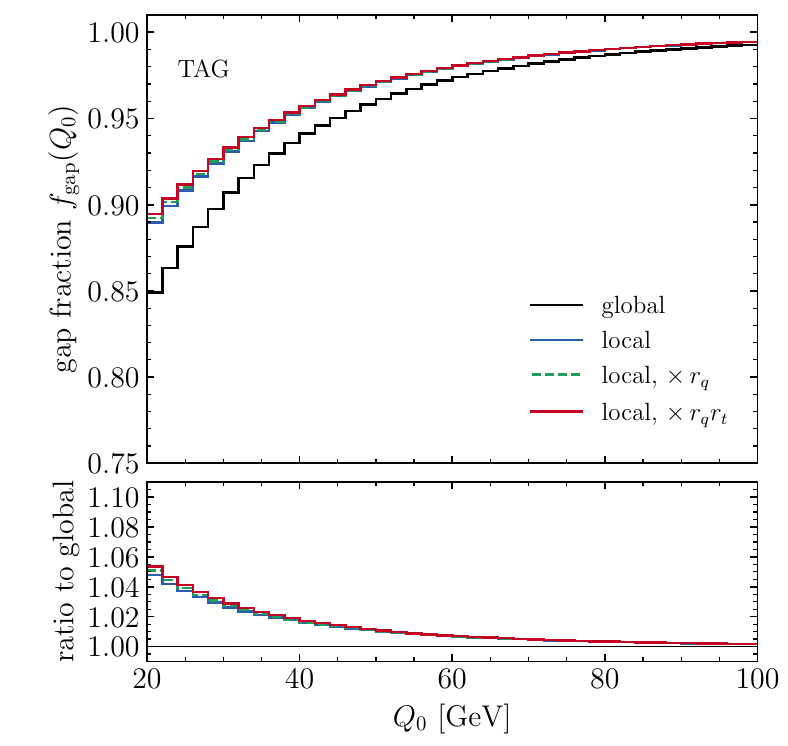}\hfill
  \includegraphics[width=0.49\textwidth]{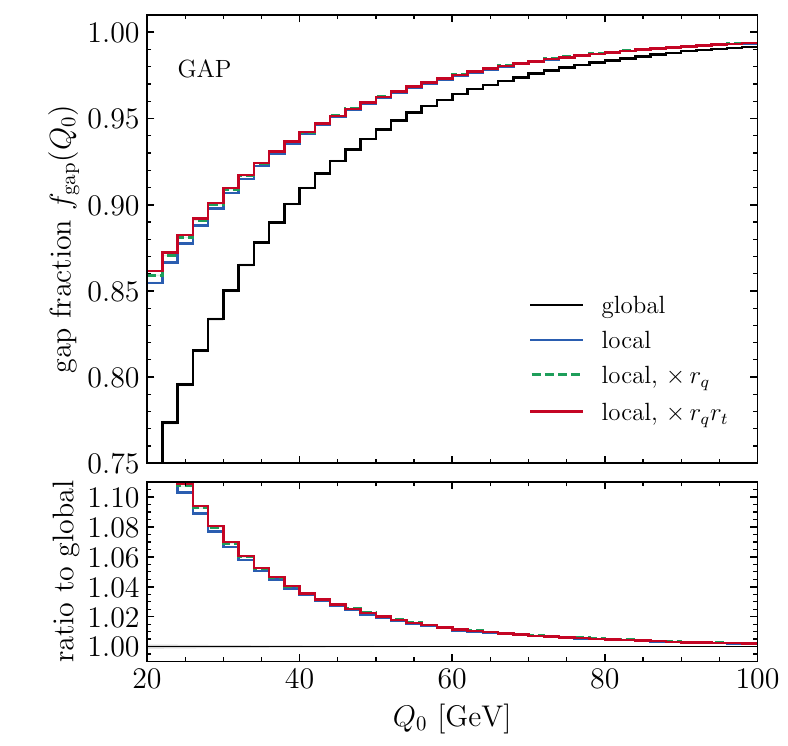}
  \caption{Gap fraction as a function of the veto scale $Q_0$, for the
    TAG (left) and GAP (right) selections, evaluated at
    $Q_0=21,23,\ldots,99\GeV$. The values at different $Q_0$ are
    statistically correlated. Lower panels and bands as in
    figure~\ref{fig:inclusive}.}
  \label{fig:veto}
\end{figure}

Finally, the gap fractions are shown in figure~\ref{fig:veto}. At
$Q_0=20\GeV$, the gap fraction increases from $0.84$ with global
recoil to $0.88$ with local recoil in the TAG
selection (left panel), i.e., by about four percentage points, and from $0.74$ to $0.85$ in the GAP selection (right panel), i.e., by about
eleven percentage points. In other words, the
probability to find an additional jet with $\pT\ge20\GeV$ in the
rapidity gap of the GAP selection is reduced by roughly $45\%$. Unlike
the rate of second jets in the gap, $f_{\rm gap}$ is sensitive to
any additional jet in the gap, not only to the second. The
difference between recoil schemes decreases with $Q_0$: at $Q_0=40\GeV$ ($60\GeV$), the gap
fractions in the GAP selection are $0.91$ ($0.96$) with global recoil
and $0.94$ ($0.97$) with local recoil. The
three local-recoil predictions agree with each other to better than $1\%$
for all values of $Q_0$. Hence, for the gap fraction, the effect of the recoil
scheme is much larger than that of the kernel corrections. At LO+PS,
the difference between the recoil schemes in the radiation between the
top quark and the leading jet is larger still, and the NLO+PS
predictions lie between the LO+PS ones, see appendix~\ref{app:lops}.

\subsection{Dependence on the G functions, the scales and the matching}
\label{sec:uncertainties}

In this section, we study the dependence of the predictions on the
G-function width and prescription, on the hard scales and the shower
starting scale, and on the matching method. We do not vary other
parameters of the shower, such as its strong coupling and the scale at
which it is evaluated, or its cutoff. Since the normalisation of
each sample carries an uncertainty from the phase-space integration,
we mostly compare quantities that are normalised to the cross section
of a selection: the acceptances
$A_{\mathrm{sel}}=\sigma_{\mathrm{sel}}/\sigma_{\mathrm{ALL}}$, with ${\rm sel = TAG,GAP}$,
the fractions $F_{<5}$ and $C_{j_2}$ of
eqs.~\eqref{eq:lowrecoilfrac} and~\eqref{eq:centralfrac}, and the gap
fraction.

\subsubsection{G-function width}
\label{sec:gwidth}

\begin{table}[t]
  \centering
  \small
  \setlength{\tabcolsep}{4pt}
  \begin{tabular}{@{}lccccccc@{}}
    \toprule
    Prediction & $h$ & $\sigma_{\rm ALL}$ [pb] & $A_{\rm TAG}$ [\%] & $A_{\rm GAP}$ [\%] & $F_{<5}$ [\%] & $C_{j_2}$ [\%] & $f_{\rm gap}$ [\%]\\
    \midrule
    \loc & $0.005$ & $132.61\pm0.29$ & $75.16\pm0.11$ & $13.48\pm0.07$ & $5.30\pm0.21$ & $13.3\pm0.2$ & $84.6\pm0.2$\\
     & $0.010$ & $132.03\pm0.08$ & $75.64\pm0.03$ & $13.65\pm0.02$ & $6.98\pm0.06$ & $13.1\pm0.1$ & $84.8\pm0.1$\\
     & $0.020$ & $132.75\pm0.27$ & $74.93\pm0.10$ & $13.56\pm0.07$ & $8.19\pm0.18$ & $13.1\pm0.2$ & $85.0\pm0.2$\\
    \midrule
    \locq & $0.005$ & $132.04\pm0.25$ & $75.64\pm0.09$ & $13.76\pm0.06$ & $6.07\pm0.18$ & $12.8\pm0.1$ & $85.3\pm0.2$\\
     & $0.010$ & $131.98\pm0.07$ & $75.86\pm0.02$ & $13.73\pm0.02$ & $7.70\pm0.05$ & $12.7\pm0.1$ & $85.3\pm0.1$\\
     & $0.020$ & $132.57\pm0.24$ & $75.57\pm0.09$ & $13.57\pm0.06$ & $8.97\pm0.16$ & $12.8\pm0.1$ & $85.3\pm0.1$\\
    \bottomrule
  \end{tabular}
  \caption{Dependence on the G-function width $h$ for the \loc and \locq predictions, with the production setup. Each row is an independent sample, of $10^7$ events for $h=0.01$ and of $10^6$ events otherwise. $A_{\rm TAG,GAP}=\sigma_{\rm TAG,GAP}/\sigma_{\rm ALL}$, $F_{<5}$ and $C_{j_2}$ are defined in eqs.~\eqref{eq:lowrecoilfrac} and \eqref{eq:centralfrac}, and $f_{\rm gap}$ is the gap fraction for $Q_0=20\GeV$; the last three are given for the GAP selection. The uncertainties are statistical; the fractions include their numerator--denominator covariance. The integration uncertainty of the normalisation is additional.}
  \label{tab:gwidth}
\end{table}

\begin{figure}[t]
  \centering
  \includegraphics[width=0.49\textwidth]{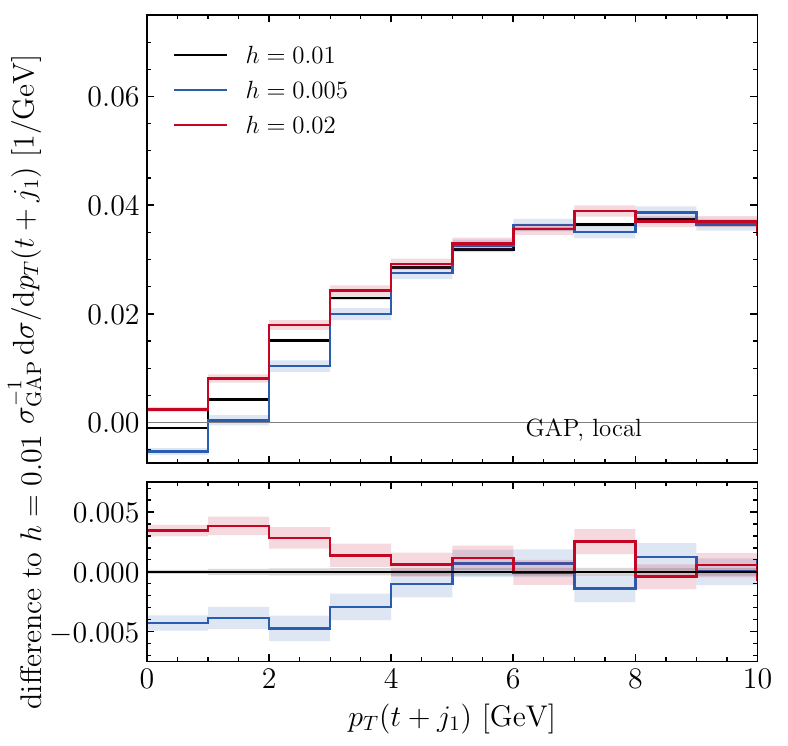}\hfill
  \includegraphics[width=0.49\textwidth]{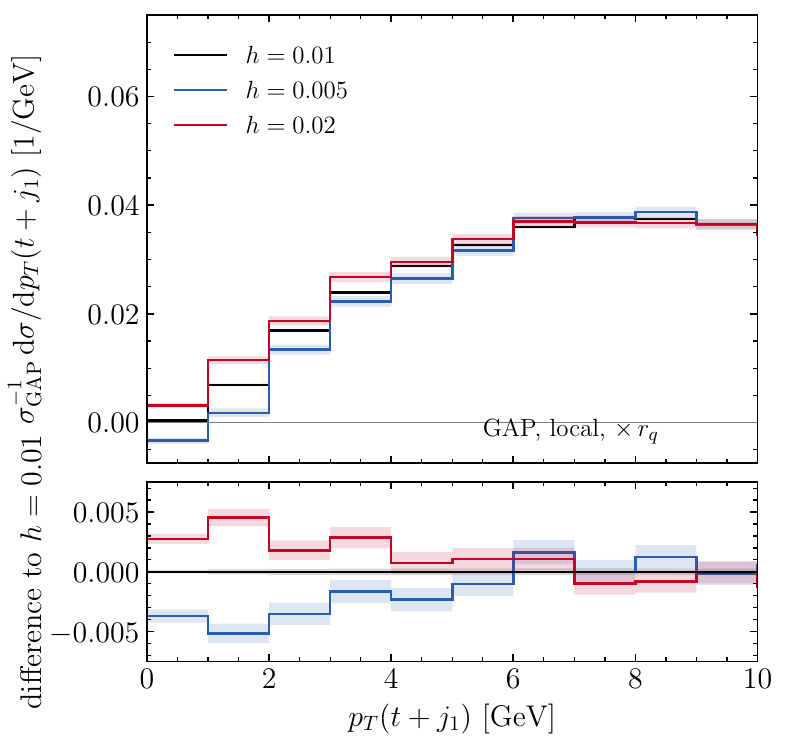}
  \caption{Transverse momentum of the system of the top quark and the
    leading jet in the GAP selection, normalised to the GAP cross
    section, for the \loc (left) and \locq (right) predictions with the
    G-function widths $h=0.005$, $0.01$ and $0.02$. The lower panels
    show the differences from the predictions with $h=0.01$. The bands show the statistical uncertainties; in the lower panels, the
    coloured bands show those of the respective predictions, and the gray
    band shows that of the reference prediction, as in figure~\ref{fig:inclusive}.}
  \label{fig:gwidth}
\end{figure}

Table~\ref{tab:gwidth} shows the dependence of the \loc and \locq
predictions on the width $h$ of the G functions, see
eq.~\eqref{eq:profile}, which we vary by factors of two around the
default value $h=0.01$. The total cross
sections agree within their statistical and integration uncertainties
(the latter being about $0.25\%$ for the samples with $h=0.005$ and $0.02$),
as they must.
The acceptances, the fraction $C_{j_2}$ and the gap fraction change by
at most $2\%$. The fractions of events in the TAG selection
with the second jet just beyond the top quark or just beyond the
leading jet, shown in table~\ref{tab:commong}, change by less than $3\%$. The
fraction $F_{<5}$ of
events with $\pT(t+j_1)<5\GeV$ in the GAP selection, instead,
decreases by $24\%$ ($21\%$) when $h$ is halved, and increases by
$17\%$ ($16\%$) when $h$ is doubled, for the \loc (\locq) prediction. As shown in
figure~\ref{fig:gwidth}, this dependence is concentrated below
$\pT(t+j_1)\approx4\GeV$, where a smaller $h$ gives a smaller cross
section. In the first bin, $0<\pT(t+j_1)<1\GeV$, the cross section is
even significantly negative: by $6$ to $9$ standard deviations for
both predictions with $h=0.005$, in the TAG selection (not shown) and in the GAP selection, and by
$6$ standard deviations for the \loc prediction with $h=0.01$ in the
GAP selection. This region is the one most affected by the mismatch of
eq.~\eqref{eq:mismatch}, which is restricted to soft and collinear
emissions with $w<h$ or $\xi<h$, and it is also sensitive to the
shower cutoff and to the treatment of the bottom-quark mass, see
section~\ref{sec:distributions}. In the present setup,
the predictions with G functions are thus not under quantitative
control for $\pT(t+j_1)\lesssim4\GeV$: their dependence on $h$ is large
and shows no sign of convergence at the tested widths. This does not
apply to the \locqt prediction. A larger $h$ also reduces the fraction of negative
weights, from $27.5\%$ ($23.5\%$) for $h=0.005$ to $25.2\%$ ($21.9\%$)
for $h=0.02$, for the \loc (\locq) prediction.

\subsubsection{Kernel corrections at a common G prescription}
\label{sec:commong}

\begin{table}[t]
  \centering
  \begin{tabular}{@{}llcc@{}}
    \toprule
    Correction & Quantity & Production prescriptions & Common $g_h(w)$\\
    \midrule
    $r_q$ & TAG, $1/2<z^*_{j_2}<1$ & $0.946\pm0.005$ & $0.948\pm0.011$\\
    $r_t$ & TAG, $-1<z^*_{j_2}<-1/2$ & $0.920\pm0.002$ & $0.940\pm0.009$\\
    $r_q$ & GAP, $F_{<5}$ & $1.10\pm0.01$ & $0.98\pm0.03$\\
    $r_t$ & GAP, $F_{<5}$ & $1.47\pm0.01$ & $1.68\pm0.05$\\
    \bottomrule
  \end{tabular}
  \caption{Ratios of the predictions after and before the indicated
    kernel correction (i.e., of the \locq to the \loc prediction for
    `$r_q$' and of the \locqt to the \locq prediction for `$r_t$'), for
    the fractions of the TAG cross section with the second jet just
    beyond the leading jet ($1/2<z^*_{j_2}<1$) or just beyond the top
    quark ($-1<z^*_{j_2}<-1/2$), and for $F_{<5}$,
    eq.~\eqref{eq:lowrecoilfrac}, in the GAP selection. With the
    production prescriptions, the profiles are $g_h(w)$, $g_h(\xi)$
    and no G functions for the \loc, \locq and \locqt predictions,
    respectively; the common prescription uses $g_h(w)$ and the same
    angular replacement for all three, with $h=0.01$. The
    uncertainties are statistical.}
  \label{tab:commong}
\end{table}

\begin{figure}[t]
  \centering
  \includegraphics[width=0.49\textwidth]{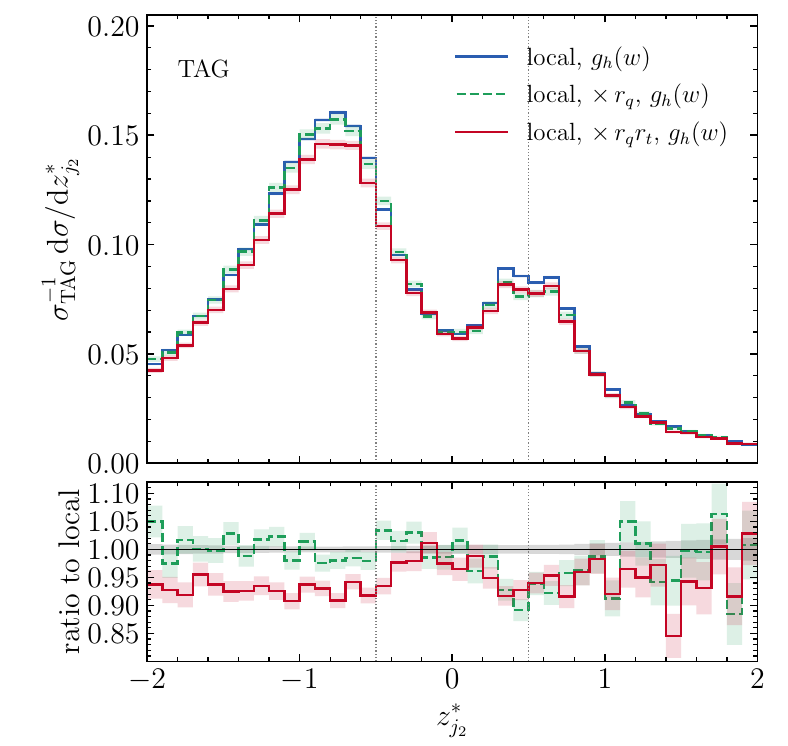}\hfill
  \includegraphics[width=0.49\textwidth]{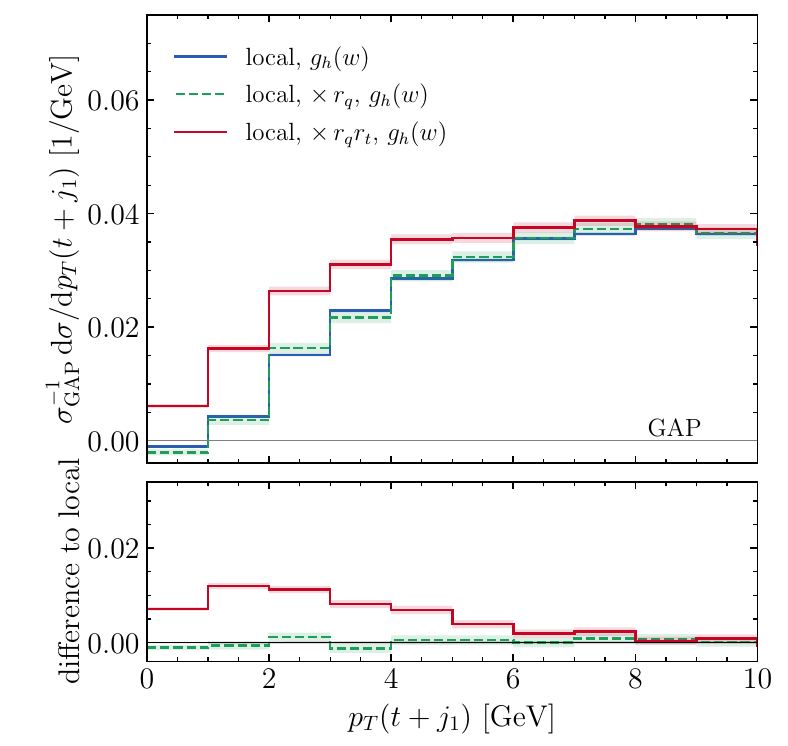}
  \caption{Oriented Zeppenfeld variable of the second jet in the TAG
    selection, normalised to the TAG cross section (left), and
    transverse momentum of the system of the top quark and the leading
    jet in the GAP selection, normalised to the GAP cross section
    (right), for the three local-recoil predictions with the common
    G-function prescription, i.e., the profile $g_h(w)$ with $h=0.01$.
    The lower panels show the ratios to (left) and the differences from
    (right) the \loc prediction. The bands show the statistical uncertainties; in the lower panels, the
    coloured bands show those of the respective predictions, and the gray
    band that of the reference prediction, as in figure~\ref{fig:inclusive}.}
  \label{fig:commong}
\end{figure}

Between the \loc, \locq and \locqt predictions, both the shower kernel
and the G-function prescription change. To separate the two, we have
also generated the \locq and \locqt predictions with the G-function
prescription of the \loc prediction, i.e., with the profile $g_h(w)$,
the same angular replacement and $h=0.01$. For the \locqt prediction,
this adds G functions that are not needed.
Table~\ref{tab:commong}
compares the ratios of the predictions after and before each kernel
correction, with the production prescriptions detailed above and with a common $g_h(w)$ factor. The
reductions of the radiation close to the leading jet by the $r_q$
correction and close to the top quark by the $r_t$ correction are
similar for both prescriptions: in
the TAG selection, the fraction of
events with the second jet just beyond the leading jet,
$1/2<z^*_{j_2}<1$, decreases by $5.4\pm0.5\%$ ($5.2\pm1.1\%$), and the
fraction with the second jet just beyond the top quark,
$-1<z^*_{j_2}<-1/2$, by $8.0\pm0.2\%$ ($6.0\pm0.9\%$), with the
production (common) prescriptions, see also figure~\ref{fig:commong}.
The changes of $F_{<5}$, instead, depend on the prescription. The
$r_t$ correction increases $F_{<5}$ by about $50\%$ ($70\%$), while
the increase by the $r_q$ correction, $10\pm1\%$ with the production
prescriptions, disappears with the common one ($-2\pm3\%$). The
latter is thus an effect of the change of the profile from $g_h(w)$ to
$g_h(\xi)$, consistent with the strong dependence of $F_{<5}$ on the G
functions found above. Finally, adding G functions to the \locqt
prediction changes none of these quantities beyond the statistical
uncertainties, as expected for a shower with the correct soft and
collinear limits.

\subsubsection{Hard scales and shower starting scale}
\label{sec:scales}

\begin{table}[t]
  \centering
  \begin{tabular}{@{}llr@{${}\pm{}$}lr@{\,/\,}lr@{\,/\,}l@{}}
    \toprule
    Prediction & Quantity & \multicolumn{2}{c}{Central value} & \multicolumn{2}{c}{$\mu_R, \mu_F$ [\%]} & \multicolumn{2}{c}{$\mu_Q$ [\%]}\\
    \midrule
    \glob & $\sigma_{\rm ALL}$ [pb] & $132.1$ & $0.1$ & $-1.7$ & $+2.8$ & $-0.1$ & $+0.2$\\
     & $A_{\rm TAG}$ [\%] & $76.98$ & $0.03$ & $-0.9$ & $+0.9$ & $-0.8$ & $+1.6$\\
     & $A_{\rm GAP}$ [\%] & $13.81$ & $0.03$ & $-1.1$ & $+1.3$ & $-0.8$ & $0.0$\\
     & $C_{j_2}$ [\%] & $22.0$ & $0.1$ & $-2.3$ & $+2.7$ & $-27.3$ & $+28.2$\\
     & $f_{\rm gap}$ [\%] & $73.6$ & $0.1$ & $-0.9$ & $+0.7$ & $-8.4$ & $+9.0$\\
    \midrule
    \loc & $\sigma_{\rm ALL}$ [pb] & $132.03$ & $0.08$ & $-1.7$ & $+2.7$ & $0.0$ & $+1.8$\\
     & $A_{\rm TAG}$ [\%] & $75.64$ & $0.03$ & $-1.2$ & $+1.3$ & $-3.3$ & $+0.5$\\
     & $A_{\rm GAP}$ [\%] & $13.65$ & $0.02$ & $-0.4$ & $+0.9$ & $0.0$ & $+1.3$\\
     & $C_{j_2}$ [\%] & $13.13$ & $0.05$ & $-8.9$ & $+10.3$ & $-4.0$ & $+2.7$\\
     & $f_{\rm gap}$ [\%] & $84.83$ & $0.05$ & $-1.9$ & $+1.6$ & $-0.7$ & $+1.8$\\
    \midrule
    \locq & $\sigma_{\rm ALL}$ [pb] & $131.98$ & $0.07$ & $-1.8$ & $+2.8$ & $0.0$ & $+0.8$\\
     & $A_{\rm TAG}$ [\%] & $75.86$ & $0.02$ & $-1.1$ & $+1.2$ & $-0.9$ & $+0.6$\\
     & $A_{\rm GAP}$ [\%] & $13.73$ & $0.02$ & $-0.1$ & $+0.7$ & $-1.7$ & $0.0$\\
     & $C_{j_2}$ [\%] & $12.74$ & $0.04$ & $-10.0$ & $+11.0$ & $-1.9$ & $+0.1$\\
     & $f_{\rm gap}$ [\%] & $85.31$ & $0.04$ & $-1.9$ & $+1.8$ & $-0.5$ & $+1.1$\\
    \midrule
    \locqt & $\sigma_{\rm ALL}$ [pb] & $132.08$ & $0.06$ & $-1.8$ & $+2.7$ & $-1.8$ & $0.0$\\
     & $A_{\rm TAG}$ [\%] & $75.88$ & $0.02$ & $-1.0$ & $+1.2$ & $-3.1$ & $0.0$\\
     & $A_{\rm GAP}$ [\%] & $13.64$ & $0.02$ & $-0.3$ & $+0.7$ & $-0.9$ & $0.0$\\
     & $C_{j_2}$ [\%] & $12.59$ & $0.04$ & $-10.5$ & $+11.5$ & $-3.0$ & $0.0$\\
     & $f_{\rm gap}$ [\%] & $85.55$ & $0.04$ & $-2.0$ & $+1.8$ & $0.0$ & $+1.1$\\
    \bottomrule
  \end{tabular}
  \caption{Scale dependence of the total cross section, the acceptances, the fraction $C_{j_2}$ of eq.~\eqref{eq:centralfrac} and the gap fraction for $Q_0=20\GeV$, the last two for the GAP selection. The central values, with their statistical uncertainties, are those of the scale-weighted samples with $\mu_R=\mu_F=H_T/2$ and the default shower starting scales. The variations of the hard scales $\mu_R$ and $\mu_F$ are the seven-point envelopes of $\mu_R$ and $\mu_F$ at the default starting scales $\mu_Q$; the starting-scale variations are the envelopes of the independent samples with starting scales multiplied by $1/2$, $1$ and $2$, at the central hard scales, and they include the statistical fluctuations of these samples. For $\sigma_{\rm ALL}$, which does not depend on the starting scale, they also include the integration uncertainties of their normalisations.}
  \label{tab:scales}
\end{table}

\begin{figure}[t]
  \centering
  \includegraphics[width=0.49\textwidth]{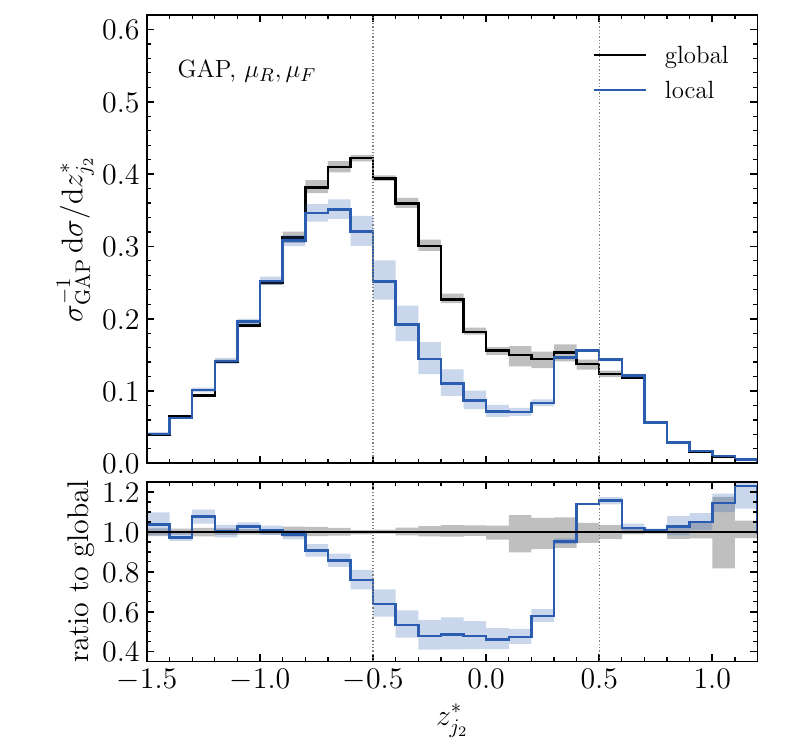}\hfill
  \includegraphics[width=0.49\textwidth]{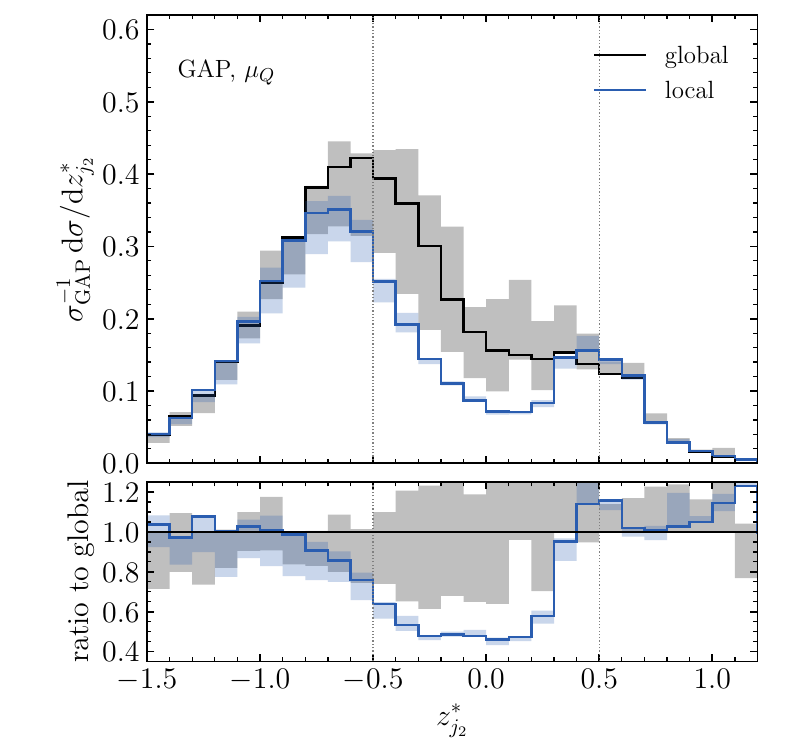}\\[2mm]
  \includegraphics[width=0.49\textwidth]{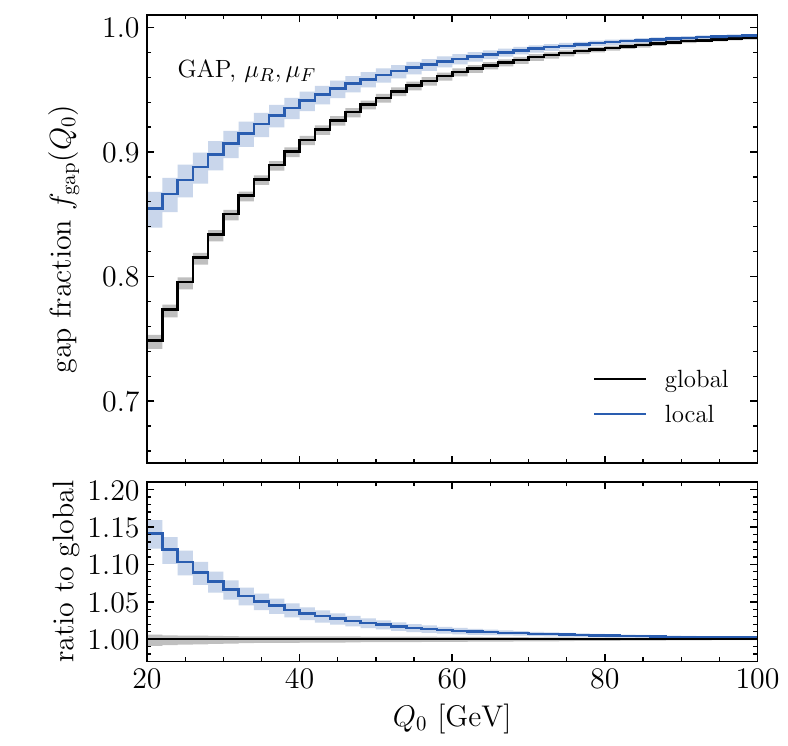}\hfill
  \includegraphics[width=0.49\textwidth]{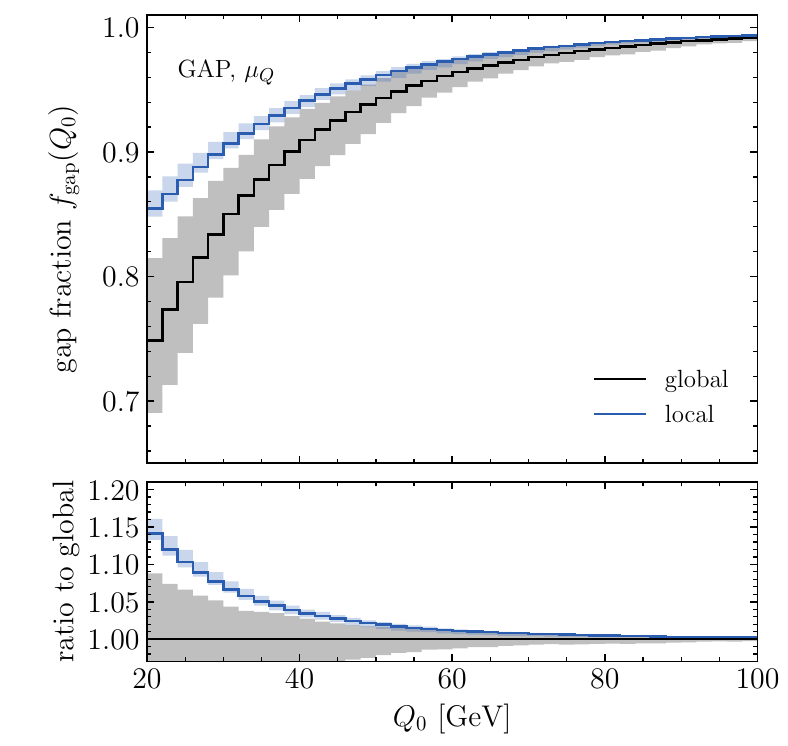}
  \caption{Oriented Zeppenfeld variable of the second jet, normalised
    to the GAP cross section (top), and gap fraction (bottom), in the
    GAP selection, for the \glob and \loc predictions. The bands show
    the seven-point variation of the hard scales $\mu_R$ and $\mu_F$
    (left) and the variation of the shower starting scales $\mu_Q$ by
    factors of $1/2$ and $2$ (right). The lower panels show the ratios
    to the central \glob prediction.}
  \label{fig:scales}
\end{figure}

The dependence on the renormalisation and factorisation scales is
obtained with event weights, from the usual seven-point variation of
$\mu_R$ and $\mu_F$ by factors of two around $H_T/2$. The dependence on
the shower starting scales $\mu_Q$ is obtained from independent
samples, in which the starting scales, and with them the bounds
$\mu_1$ and $\mu_2$ of eq.~\eqref{eq:damping}, are multiplied
by $1/2$ and $2$. The resulting envelopes are given in
table~\ref{tab:scales} for all four predictions. The total cross
section changes by about $-2/{+3}\%$ with the hard scales $\mu_R$ and $\mu_F$, for all
four predictions. It does not depend on the starting scale $\mu_Q$; the
corresponding variations in the table, of up to $2\%$, reflect the
integration uncertainties of the independent samples. The acceptances
change by about $1\%$ with the hard scales and by up to $3\%$ with the shower
starting scale.

For the radiation in the rapidity gap, the scale dependence differs
strongly between the recoil schemes, see also figure~\ref{fig:scales}.
With global recoil, $C_{j_2}$ changes by $-27/{+28}\%$ and the gap
fraction at $Q_0=20\GeV$ by $-8/{+9}\%$ when the starting scale is
varied, whereas the hard scales change them by less than $3\%$. With
local recoil, the starting-scale variations of these quantities are at
most $4\%$ for $C_{j_2}$ and $2\%$ for the gap fraction. For $C_{j_2}$,
they are within about two statistical standard deviations of the
independent samples, so that they are not resolved. The hard-scale
dependence is about $\pm10\%$ for $C_{j_2}$ and $\pm2\%$ for the gap
fraction. For the probability $1-f_{\mathrm{gap}}$ of an additional jet
in the gap, which local recoil reduces by about $40\%$, the latter
corresponds to about $\pm10\%$, and the starting-scale variations to at
most $10\%$. The larger hard-scale
dependence of $C_{j_2}$ is expected for an observable that is described
at LO accuracy by the real-emission matrix elements, whereas the large
starting-scale dependence with global recoil indicates that much of
its central radiation is generated by the shower. Even the combined
envelopes over all 21 combinations of the seven hard-scale choices and
the three starting scales overlap only marginally for the global and
local predictions: $14\%<C_{j_2}<27\%$ and
$0.68<f_{\mathrm{gap}}<0.83$ with global recoil, compared to
$11\%<C_{j_2}<15\%$ and $0.83<f_{\mathrm{gap}}<0.88$ with local
recoil. The scale dependence of the \locq and \locqt predictions is
similar to that of the \loc one.

\subsubsection{Comparison with POWHEG}
\label{sec:powheg}

\begin{table}[t]
  \centering
  \begin{tabular}{@{}lccc@{}}
    \toprule
    Quantity & MC@NLO, \glob & MC@NLO, \loc & POWHEG, local\\
    \midrule
    ALL [pb] & $132.1\pm0.1$ & $132.03\pm0.08$ & $132.0\pm0.1$\\
    TAG [pb] & $101.72\pm0.09$ & $99.87\pm0.07$ & $101.3\pm0.1$\\
    GAP [pb] & $18.25\pm0.04$ & $18.02\pm0.03$ & $17.60\pm0.05$\\
    $A_{\rm TAG}$ [\%] & $76.98\pm0.03$ & $75.64\pm0.03$ & $76.72\pm0.04$\\
    $A_{\rm GAP}$ [\%] & $13.81\pm0.03$ & $13.65\pm0.02$ & $13.33\pm0.03$\\
    $F_{<5}$ [\%] & $4.96\pm0.04$ & $6.98\pm0.06$ & $5.57\pm0.06$\\
    $C_{j_2}$ [\%] & $22.0\pm0.1$ & $13.13\pm0.05$ & $16.1\pm0.1$\\
    $f_{\rm gap}$ [\%] & $73.6\pm0.1$ & $84.83\pm0.05$ & $82.0\pm0.1$\\
    \bottomrule
  \end{tabular}
  \caption{Comparison of the MC@NLO predictions with global and local recoil with the POWHEG prediction showered with the unmodified \pythia shower with local recoil. The MC@NLO samples contain $10^7$ events and the POWHEG one $10^6$; all use the same hard-process parameters and analysis. $F_{<5}$ and $C_{j_2}$ are defined in eqs.~\eqref{eq:lowrecoilfrac} and \eqref{eq:centralfrac}, and $f_{\rm gap}$ is the gap fraction for $Q_0=20\GeV$; the last three are given for the GAP selection. The uncertainties are statistical; the integration uncertainties of the normalisations are additional.}
  \label{tab:powheg}
\end{table}

\begin{figure}[t]
  \centering
  \includegraphics[width=0.49\textwidth]{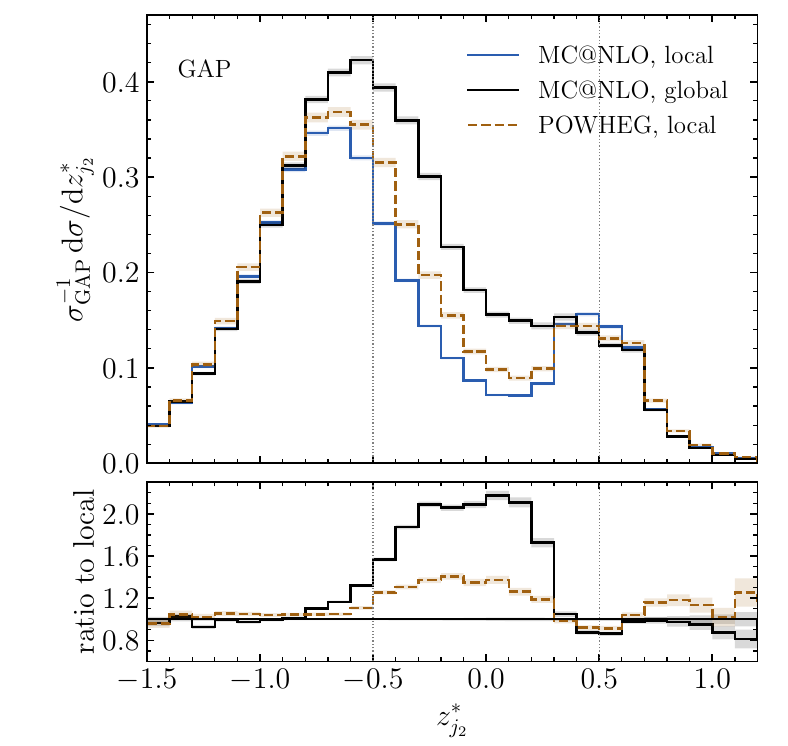}\hfill
  \includegraphics[width=0.49\textwidth]{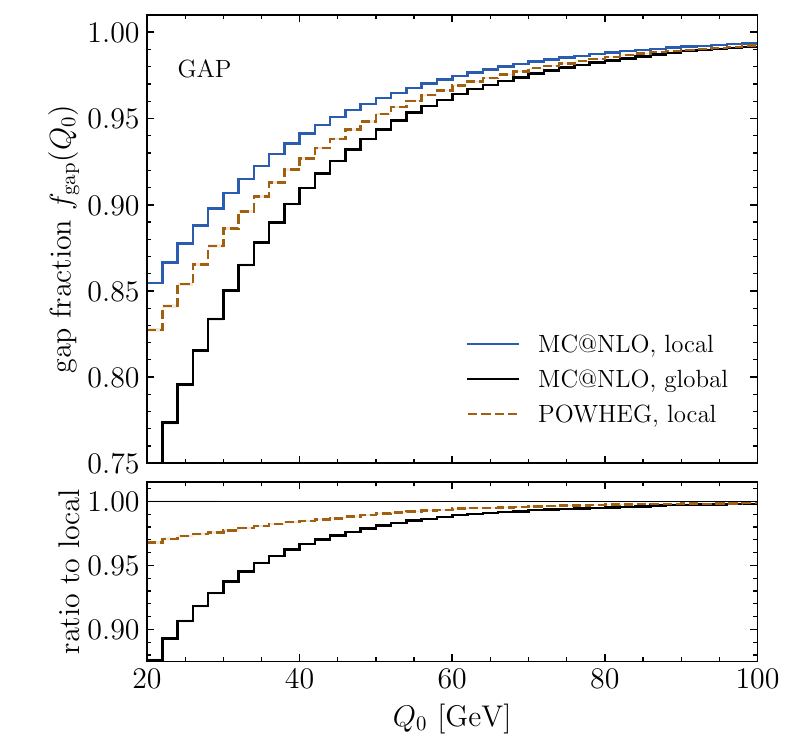}
  \caption{Oriented Zeppenfeld variable of the second jet, normalised
    to the GAP cross section (left), and gap fraction (right), in the
    GAP selection, for the \mcatnlo predictions with local and global
    recoil and the POWHEG prediction with local recoil. The lower
    panels show the ratios to the \mcatnlo prediction with local
    recoil. The bands show the statistical uncertainties; in the lower panels, the
    coloured bands show those of the respective predictions, and the gray
    band that of the reference prediction, as in figure~\ref{fig:inclusive}.}
  \label{fig:powheg}
\end{figure}

Finally, we compare with an NLO+PS prediction obtained with a different
matching method: a POWHEG~\cite{Nason:2004rx,Frixione:2007vw} sample of
$10^6$ events for $t$-channel single-top production in the
five-flavour scheme, generated with the \textsc{POWHEG-BOX}~V2
implementation of $t$-channel single-top
production~\cite{Alioli:2010xd,Alioli:2009je} (\code{ST\_tch}), with
the same hard-process parameters, PDFs and scales, the latter set to
$H_T/2$ through a modified scale setting, and showered with the
unmodified \textsc{Pythia}~8.318 shower with local recoil, using its
\code{PowhegHooks} to veto shower emissions harder than the POWHEG
emission~\cite{Bierlich:2022pfr}. In POWHEG, the hardest
emission is generated with the real-emission matrix elements, and the
recoil scheme of the shower only affects the subsequent emissions. Referring to table~\ref{tab:powheg}, we note that the
total cross section agrees to within $0.2\%$ with the \mcatnlo ones,
and the acceptances agree to within about $2\%$ with those of the \loc
prediction. For the radiation in the rapidity gap, the
POWHEG prediction lies between the \mcatnlo predictions with global and
local recoil, see also figure~\ref{fig:powheg}:
$C_{j_2}=16.1\%$, compared to $22.0\%$ and $13.1\%$, and
$f_{\mathrm{gap}}(20\GeV)=0.820$, compared to $0.736$ and $0.848$,
respectively. Hence, about $65\%$ ($75\%$) of the difference between
global and local recoil in \mcatnlo for $C_{j_2}$ (the gap fraction) is
also found comparing \mcatnlo global with POWHEG and local recoil. The remaining
discrepancy reflects the differences between the two complete matching
setups, including the generation of the hardest emission, the shower
starting scales and the subsequent shower history. The difference between \mcatnlo local and POWHEG, of
$23\%$ for $C_{j_2}$, is larger than the scale dependence of the
\mcatnlo prediction with local recoil, and it indicates a sizeable
matching uncertainty of these observables, which are described at LO
accuracy only. A single POWHEG setup does not, however, provide a
complete estimate of this uncertainty. The fraction $F_{<5}$ of the POWHEG prediction,
$5.6\%$, lies between those of the global and local \mcatnlo
predictions, and within the G-function dependence of the latter.

\begin{table}[t]
  \centering
  \begin{tabular}{@{}lcccc@{}}
    \toprule
    & \multicolumn{3}{c}{MC@NLO} & POWHEG\\
    \cmidrule(lr){2-4}\cmidrule(l){5-5}
    Quantity & \loc & \locq & \locqt & local\\
    \midrule
    TAG, $-1<z^*_{j_2}<-1/2$ [\%] & $7.60\pm0.02$ & $7.63\pm0.01$ & $7.02\pm0.01$ & $7.66\pm0.03$\\
    TAG, $1/2<z^*_{j_2}<1$ [\%] & $3.33\pm0.01$ & $3.15\pm0.01$ & $3.159\pm0.009$ & $3.32\pm0.02$\\
    GAP, $F_{<5}$ [\%] & $6.98\pm0.06$ & $7.70\pm0.05$ & $11.31\pm0.04$ & $5.57\pm0.06$\\
    \bottomrule
  \end{tabular}
  \caption{Fractions of the TAG cross section with the second jet just beyond the top quark ($-1<z^*_{j_2}<-1/2$) or just beyond the leading jet ($1/2<z^*_{j_2}<1$), and the fraction $F_{<5}$ of eq.~\eqref{eq:lowrecoilfrac} in the GAP selection, for the \mcatnlo predictions with local recoil, without and with the kernel corrections, and for the POWHEG prediction showered with the unmodified \pythia shower with local recoil. The uncertainties are statistical.}
  \label{tab:powhegkernels}
\end{table}

The POWHEG prediction can also be compared with the \mcatnlo predictions that
include the kernel corrections. In POWHEG, the hardest emission is
generated with the real-emission matrix elements, and it thus has the
hard-collinear limit of the radiation off the outgoing light quark and
the dead cone of the top quark, which the kernel corrections give to
the shower. The subsequent emissions, however, are generated with the
unmodified shower. Close to the top quark and to the leading jet, the
POWHEG prediction agrees with the \loc prediction rather than with the
\locqt one, see table~\ref{tab:powhegkernels}: in the TAG
selection, this holds for the fractions of events with the second jet
just beyond the top quark, $-1<z^*_{j_2}<-1/2$, and just beyond the
leading jet, $1/2<z^*_{j_2}<1$. Similarly, $F_{<5}$ is about twice as
large for the \locqt prediction as for POWHEG. These differences can
arise from the emissions after the hardest one, which do not include
the kernel corrections in the POWHEG prediction, from the extension of
the corrections away from the singular limits, see
section~\ref{sec:patches}, or from the different matching methods,
and the present comparison does not separate these effects. The LO+PS
predictions of appendix~\ref{app:lops} show how the kernel corrections
act on the shower itself, i.e., on all emissions: they reduce the rate of second jets close to the leading jet considerably more than at NLO+PS, while the reduction close to the top quark is similar to that at NLO+PS; however, they change $F_{<5}$ only slightly. For the second jets, this pattern is compatible with differences that arise from the emissions generated by the
shower, which is unmodified in the POWHEG prediction, as in the \loc
one.
For $F_{<5}$, instead, the small effect of the kernel corrections
at LO+PS suggests that the difference between the \locqt and
POWHEG predictions arises primarily from the different matching
procedures.

\section{Conclusions}
\label{sec:conclusions}

We have presented a proof of concept of \mcatnlo matching to \pythia
with local recoil, for $t$-channel single-top production with a stable
top quark in the five-flavour scheme. The local-recoil map of the IF
dipoles of \pythia has been implemented in the FKS phase-space
generation of \mgamc, in both FKS sectors of each dipole, and the MC
counterterms are given by the first-emission density of the IF
dipoles, which is divided over the two sectors. Since this partition
differs from the one of the FKS sectors, the soft singularities cancel
only in the sum over all sectors and dipoles, unless G functions are
used, and we construct the $\clS$ and $\clH$ events from these sums.

The first-emission expansion of the unmodified shower fails to
reproduce two limits of the real-emission matrix elements: the
hard-collinear limit of radiation off the outgoing light quark, and
the soft limit of radiation off the massive top quark, which lacks
the dead cone. Without further measures, the \mcatnlo short-distance
cross sections would then be divergent. We have considered two ways to
address this. With the unmodified \pythia shower, the MC counterterms
are replaced by the FKS soft and collinear counterterms in a small
region around these limits, through G functions, as is standard in \mgamc. Alternatively, the
IF kernel of the shower can be corrected, with a numerator
$z^2+\zeta^2$ instead of $1+z^2$ and a suppression factor $r_t$ for
radiation off the top quark in its IF dipole with an incoming quark.
Both corrections are bounded by one and are applied in the veto step
of the shower. With both, the shower has the correct soft and
collinear limits for this process, for massless incoming quarks, and
the MC counterterms need no G functions.

Compared to the default global recoil, the three local-recoil
predictions agree to within a few per cent for most observables that
are described at NLO accuracy. They predict, however, substantially
less radiation in the rapidity region between the top quark and the
leading jet. The rate of events with a second jet in this region is
reduced by about $25\%$ to $45\%$, the probability of an additional jet
above $20\GeV$ in the rapidity gap of the GAP selection by $40$ to
$45\%$, and the rate of events with many jets by up to a factor of
three. This is qualitatively similar to what has been found in VBF
Higgs production. These differences in the radiation between the top
quark and the leading jet are much larger than the
dependence of the local-recoil predictions on the hard scales, the
shower starting scale and the G-function width, whereas the
global-recoil prediction for the radiation in the rapidity gap depends
strongly on the starting scale. A POWHEG prediction showered with
local recoil lies between the \mcatnlo predictions with global and
local recoil, which indicates a sizeable matching uncertainty for
these observables, which are described at LO accuracy only.

The kernel corrections have smaller, localised effects, which are
similar for the two G-function prescriptions that we have compared: the
$r_q$ correction reduces
the rate of second jets just beyond the leading jet in rapidity by
about $5\%$, and the $r_t$ correction that just beyond the top quark
by about $6$ to $8\%$. The $r_t$ correction also strongly increases the rate of
events with a small transverse momentum of the top-quark--leading-jet
system, a region that, for the predictions with G functions, also
depends strongly on the G-function width. In these regions, the POWHEG
prediction, whose hardest emission has the limits that the kernel
corrections give to the shower, is closer to the local-recoil
prediction without kernel corrections than to the corrected one. The
origin of these differences may lie in the subsequent emissions, in
the extension of the corrections away from the singular limits or in
the matching method.
The LO+PS predictions in appendix~\ref{app:lops} show that, in the shower itself, the kernel corrections reduce the rate of second jets close to the leading jet more strongly than at NLO+PS, while the reduction close to the top quark is similar to that at NLO+PS.
For the second-jet observables, this is consistent with the effect of subsequent shower emissions. By contrast, at LO+PS the $r_t$ correction changes the rate at small transverse momentum of the top-quark--leading-jet system by only a few per cent, suggesting that its much larger effect at NLO+PS arises primarily through its interplay with the matching.
A quantitative separation of these effects remains to be
investigated. Finally,
the fraction of negative weights decreases from $29.1\%$ with global
recoil to $24.5\%$ with local recoil, and further to $15.9\%$ with
both kernel corrections.

The present implementation is restricted to Born processes with two
massless incoming quarks, one massive and one massless outgoing quark,
and two IF colour connections, and it fails explicitly for other
processes; the process-specific features on which it relies are
discussed at the end of section~\ref{sec:sectorsums}. We have not included the top-quark decay, hadronisation
and multiple interactions, nor PDF uncertainties. The two
kernel corrections are modifications of \pythia that are not part of
the public code; their extension away from the singular limits, their
effects on other processes and the logarithmic accuracy of the
modified shower remain to be studied.
Natural next steps are the extension to other processes with IF
dipoles only, such as VBF and vector-boson scattering, the inclusion of
the top-quark decay, which requires a consistent treatment of the
resonance in the matching~\cite{Jezo:2015aia} and for which
NLO+PS generators with off-shell effects
exist~\cite{Frederix:2016rdc,vanBeekveld:2026mjv}, and the extension to
final-final dipoles, which would make \mcatnlo
matching with local recoil available for general processes. Although
the GAP selection used here is a diagnostic rather than an experimental
fiducial region, the size of the effects that we observe suggests that
the recoil scheme should be considered in any assessment of the
uncertainties of NLO+PS predictions for $t$-channel single-top
production.

\section*{Code availability}

The implementation of the \mcatnlo matching with local recoil
described in this paper, including the two \pythia patches for the
kernel corrections, is available in the
\code{MCcntRefactor\_Sfun\_SingleTopLocal} branch of the MadGraph7
repository,
\url{https://github.com/MadGraphTeam/MadGraph7/tree/MCcntRefactor_Sfun_SingleTopLocal}.

\acknowledgments

We thank Torbj\"orn Sj\"ostrand for helpful discussions on the
dipole-recoil option and the matrix-element corrections of \pythia. We acknowledge the use of large-language models: in particular Claude (Anthropic) for assistance with the code implementation and with the drafting of the first version of this paper, and Codex (OpenAI) for cross-checks and validation.

\appendix

\section{Details of the matching implementation}
\label{app:phasespace}

In this appendix, we give the relation between the variables
$(w,y,\varphi)$ used to generate the radiation in the initial-state
FKS sector and the FKS energy fraction $\xi$, the resulting finite
term of the soft subtraction, the common parametrisation of the soft
limits of the contributions to an $\clS$ event, and further details of
the sums over FKS sectors and colour dipoles.

\subsection{Radiation variables in the initial-state sector}
\label{app:radvariables}

We use superscripts $\mathrm{B}$ and $\mathrm{R}$ to denote quantities in the Born and real-emission partonic centre-of-mass
frames, respectively. Independently of this frame label, momenta at Born (real-emission) level are denoted with (without) a tilde.

Let the emitting incoming parton move in the direction $\eta=\pm1$
along the beam axis, and let $\hat s_{\mathrm{B}}=4e^2$ be the
partonic centre-of-mass energy squared of the Born configuration.
The underlying Born incoming momenta in the Born centre-of-mass
frame are
\begin{equation}
  \tilde p_a^{\mathrm{B}}=e(1,0,0,\eta)\,,
  \qquad
  \tilde p_b^{\mathrm{B}}=e(1,0,0,-\eta)\,.
\end{equation}
We denote the underlying Born momentum of the outgoing colour
partner in this frame by $\tilde p_f^{\mathrm{B}}$, and define
its light-cone components by
\begin{equation}
  \tilde p_{f,\pm}^{\mathrm{B}}
  =\tilde p_f^{\mathrm{B},0}
   \pm\eta\,\tilde p_f^{\mathrm{B},3}\,,
  \qquad
  D=2\tilde p_a^{\mathrm{B}}\cdot\tilde p_f^{\mathrm{B}}
   =2e\tilde p_{f,-}^{\mathrm{B}}\,.
\end{equation}

The local-recoil map increases the emitting incoming momentum
by a factor $\lambda=1/z=1/(1-w)$, while leaving the other
incoming momentum unchanged:
\begin{equation}
  p_a^{\mathrm{B}}=\lambda\tilde p_a^{\mathrm{B}}\,,
  \qquad
  p_b^{\mathrm{B}}=\tilde p_b^{\mathrm{B}}\,.
\end{equation}
Writing $P=p_a+p_b$ for the total incoming momentum of the
real-emission configuration, its components in the Born
centre-of-mass frame are therefore
\begin{equation}
  P^{\mathrm{B}}
  =e\left(\lambda+1,0,0,\eta(\lambda-1)\right),
  \qquad
  \hat s_{\mathrm{R}}=P^2=4e^2\lambda\,.
\end{equation}
The real-emission centre-of-mass frame thus moves with rapidity
$\frac{1}{2}\eta\log\lambda$ along the beam axis with respect to
the Born centre-of-mass frame. Momenta are transformed from the
Born to the real-emission frame by a longitudinal boost with
rapidity $-\frac{1}{2}\eta\log\lambda$.

In the real-emission centre-of-mass frame, the incoming momenta
and their sum are
\begin{equation}
  p_a^{\mathrm{R}}=e\sqrt{\lambda}(1,0,0,\eta)\,,
  \qquad
  p_b^{\mathrm{R}}=e\sqrt{\lambda}(1,0,0,-\eta)\,,
  \qquad
  P^{\mathrm{R}}=2e\sqrt{\lambda}(1,0,0,0)\,.
\end{equation}
The underlying Born incoming momenta, expressed in the same
frame, are instead
\begin{equation}
  \tilde p_a^{\mathrm{R}}
  =\frac{e}{\sqrt{\lambda}}(1,0,0,\eta)\,,
  \qquad
  \tilde p_b^{\mathrm{R}}
  =e\sqrt{\lambda}(1,0,0,-\eta)\,.
\end{equation}
For the underlying Born colour partner, the boost gives
\begin{equation}
  \tilde p_{f,-}^{\mathrm{R}}
  =\sqrt{\lambda}\,\tilde p_{f,-}^{\mathrm{B}}\,,
  \qquad
  \tilde p_{f,+}^{\mathrm{R}}
  =\frac{\tilde p_{f,+}^{\mathrm{B}}}{\sqrt{\lambda}}\,,
  \qquad
  \tilde p_f^{\mathrm{R},1}
  =\tilde p_f^{\mathrm{B},1}\,,
  \qquad
  \tilde p_f^{\mathrm{R},2}
  =\tilde p_f^{\mathrm{B},2}\,.
\end{equation}
In particular, $\tilde p_f^{\mathrm{R}}$ is the boosted
underlying Born momentum; it is distinct from the real-emission
momentum $p_f^{\mathrm{R}}$, which also includes the recoil.

The direction of the gluon in the real-emission centre-of-mass
frame is
\begin{equation}
  n^{\mathrm{R}}
  =\left(1,\sqrt{1-y^2}\cos\varphi,
  \sqrt{1-y^2}\sin\varphi,\eta\,y\right),
  \qquad
  k^{\mathrm{R}}=E_k^{\mathrm{R}}n^{\mathrm{R}}\,.
  \label{eq:gluondirection}
\end{equation}
Here, $\varphi$ and $y$ are the azimuthal angle and the cosine
of the polar angle of the gluon with respect to the direction
of the emitting incoming parton in this frame. In general,
this $\varphi$ differs from the azimuth of $k_\perp$ in
eq.~\eqref{eq:inverse}, which is defined with respect to the
colour dipole; the Jacobian of eq.~\eqref{eq:measurexi} refers
to the variables $(w,y,\varphi)$ used here.

The local-recoil relation~(\ref{eq:projection}) between the outgoing momenta is
\begin{equation}
  p_f+k
  =\tilde p_f
   +(\lambda-1)\tilde p_a\,.
\end{equation}
Since $\tilde p_f^2=p_f^2=m_f^2$ and $\tilde p_a^2=0$,
the invariant mass of the colour partner and the gluon satisfies
\begin{align}
  (p_f^{\mathrm{R}}+k^{\mathrm{R}})^2-m_f^2
  &=
  (p_f^{\mathrm{B}}+k^{\mathrm{B}})^2-m_f^2=
  \left[\tilde p_f^{\mathrm{B}}
       +(\lambda-1)\tilde p_a^{\mathrm{B}}\right]^2-m_f^2
  \nonumber\\
  &=2(\lambda-1)\tilde p_a^{\mathrm{B}}
                      \cdot\tilde p_f^{\mathrm{B}}
   =(\lambda-1)D\,.
\end{align}

Upon setting
\begin{align}
  A&=\tilde p_{f,-}^{\mathrm{B}}(1+y)+2e(1-y)\,,
  \nonumber\\
  B_\varphi
  &=2\left(\tilde p_f^{\mathrm{B},1}\cos\varphi
          +\tilde p_f^{\mathrm{B},2}\sin\varphi\right)
       \sqrt{1-y^2}\,,
  \nonumber\\
  T_0
  &=\tilde p_{f,-}^{\mathrm{B}}(1+y)
   +\tilde p_{f,+}^{\mathrm{B}}(1-y)-B_\varphi\,,
  \nonumber\\
  T&=T_0+(\lambda-1)
     \left(A-\frac{B_\varphi}{\sqrt{\lambda}+1}\right),
  \label{eq:Tdef}
\end{align}
the boosted components above give
\begin{align}
  &2\sqrt{\lambda}\,
  \left[\tilde p_f^{\mathrm{R}}
       +(\lambda-1)\tilde p_a^{\mathrm{R}}\right]
       \cdot n^{\mathrm{R}}
  \nonumber\\
  &\qquad=
  \lambda\tilde p_{f,-}^{\mathrm{B}}(1+y)
  +\left[\tilde p_{f,+}^{\mathrm{B}}
        +2e(\lambda-1)\right](1-y)
  -\sqrt{\lambda}\,B_\varphi
  \nonumber\\
  &\qquad=
  T_0+(\lambda-1)A-(\sqrt{\lambda}-1)B_\varphi
  =T\,.
\end{align}
Thus, $T$ is proportional to a scalar product evaluated entirely
in the real-emission frame. The explicit expression for $T_0$
in eq.~\eqref{eq:Tdef} uses the Born-frame components of the
colour partner and the real-emission angular variables, without
requiring a scalar product between components in different frames.

The on-shell condition for the real-emission colour partner
now fixes the gluon energy:
\begin{align}
\label{eq:argdeltacons}
  m_f^2
  &=(p_f^{\mathrm{R}})^2
  \nonumber\\
  &=\left[\tilde p_f^{\mathrm{R}}
         +(\lambda-1)\tilde p_a^{\mathrm{R}}
         -E_k^{\mathrm{R}}n^{\mathrm{R}}\right]^2
  \nonumber\\
  &=m_f^2+(\lambda-1)D
    -\frac{T}{\sqrt{\lambda}}E_k^{\mathrm{R}}\,,
\end{align}
where $(n^{\mathrm{R}})^2=0$. Consequently,
\begin{equation}
  E_k^{\mathrm{R}}
  =\frac{\sqrt{\lambda}(\lambda-1)D}{T}\,.
\end{equation}
Using $\sqrt{\hat s_{\mathrm{R}}}=2e\sqrt{\lambda}$,
$D=2e\tilde p_{f,-}^{\mathrm{B}}$ and
$\lambda-1=\lambda w$, the energy fraction of the gluon in
the real-emission frame is
\begin{equation}
  \xi=\frac{2E_k^{\mathrm{R}}}{\sqrt{\hat s_{\mathrm{R}}}}
     =\frac{2\tilde p_{f,-}^{\mathrm{B}}(\lambda-1)}{T}
     =\frac{2\tilde p_{f,-}^{\mathrm{B}}\lambda w}{T}\,.
  \label{eq:xi}
\end{equation}

In the collinear limit of the gluon and the incoming parton,
$y\to1$, one has
\begin{equation}
  B_\varphi\to0\,,
  \qquad
  A\to2\tilde p_{f,-}^{\mathrm{B}}\,,
  \qquad
  T_0\to2\tilde p_{f,-}^{\mathrm{B}}\,.
\end{equation}
Hence,
\begin{equation}
  T\to2\lambda\tilde p_{f,-}^{\mathrm{B}}\,,
  \qquad
  \xi\to w\,.
\end{equation}
In the soft limit, at fixed gluon direction,
$\lambda=1+w+\order{w^2}$ and $T=T_0+\order{w}$, so that
\begin{equation}
  \xi=a\,w+\order{w^2}\,,
  \qquad
  a=\frac{2\tilde p_{f,-}^{\mathrm{B}}}{T_0}\,.
\end{equation}
This coefficient enters the finite soft term of
appendix~\ref{app:softsubtraction}.

To obtain the phase-space measure in these variables, an
intermediate form of eq.~\eqref{eq:measure}, with the
colour-partner on-shell constraint left explicit, is
\begin{align}
  \dd x_a^{\mathrm{R}}\,\dd\PhiR
  &=
  \dd x_a^{\mathrm{B}}\,\dd\PhiB\,
  \frac{D}{(2\pi)^3}\,\dd\lambda\,
  \frac{\dd^3 k^{\mathrm{R}}}{2E_k^{\mathrm{R}}}
  \nonumber\\
  &\quad\times
  \delta\!\left(
    \left[\tilde p_f^{\mathrm{R}}
         +(\lambda-1)\tilde p_a^{\mathrm{R}}
         -k^{\mathrm{R}}\right]^2-m_f^2
  \right),
\end{align}
with the positive-energy solution understood. Here, the
superscripts on $x_a$ label the Born and real-emission
configurations, as in eq.~\eqref{eq:measure}.

In the real-emission centre-of-mass frame,
\begin{equation}
  \frac{\dd^3 k^{\mathrm{R}}}{2E_k^{\mathrm{R}}}
  =\frac{E_k^{\mathrm{R}}}{2}\,
    \dd E_k^{\mathrm{R}}\,\dd y\,\dd\varphi\,,
\end{equation}
and the argument of the delta function, using eq.~(\ref{eq:argdeltacons}), is
\begin{equation}
  \left[\tilde p_f^{\mathrm{R}}
       +(\lambda-1)\tilde p_a^{\mathrm{R}}
       -k^{\mathrm{R}}\right]^2-m_f^2
  =(\lambda-1)D-\frac{T}{\sqrt{\lambda}}E_k^{\mathrm{R}}\,.
\end{equation}
Integration over $E_k^{\mathrm{R}}$ therefore gives
\begin{equation}
  \dd x_a^{\mathrm{R}}\,\dd\PhiR
  =
  \dd x_a^{\mathrm{B}}\,\dd\PhiB\,
  \frac{D E_k^{\mathrm{R}}\sqrt{\lambda}}
       {2(2\pi)^3T}\,
  \dd\lambda\,\dd y\,\dd\varphi\,.
\end{equation}
Finally, using
\begin{equation}
  \dd\lambda=\lambda^2\,\dd w\,,
  \qquad
  E_k^{\mathrm{R}}=e\sqrt{\lambda}\,\xi\,,
  \qquad
  \hat s_{\mathrm{R}}=4e^2\lambda\,,
\end{equation}
the phase-space measure becomes
\begin{equation}
  \dd x_a^{\mathrm{R}}\,\dd\PhiR
  =
  \dd x_a^{\mathrm{B}}\,\dd\PhiB\,
  \frac{\hat s_{\mathrm{R}}}{(4\pi)^3}\,
  \xi\,\frac{2\tilde p_{f,-}^{\mathrm{B}}\lambda^2}{T}\,
  \dd w\,\dd y\,\dd\varphi\,,
  \label{eq:measurexi}
\end{equation}
where we have factored out $\xi$, as is customary in the FKS
parametrisation.

The real-emission contribution uses the physical $\xi$ of
eq.~\eqref{eq:xi}, while the soft counterterm is the coefficient
of $\dd w/w$. To see the latter explicitly,
eq.~\eqref{eq:xi} implies
\begin{equation}
  \xi\,\frac{2\tilde p_{f,-}^{\mathrm{B}}\lambda^2}{T}\,\dd w
  =\lambda\xi^2\,\frac{\dd w}{w}\,.
\end{equation}
Since the real-emission density behaves as $1/\xi^2$ in the
soft limit, its product with this measure has the form of a
finite coefficient multiplying $\dd w/w$. The soft counterterm
is obtained by taking the $w\to0$ limit of that coefficient
at fixed Born kinematics and gluon direction.


\subsection{Soft subtraction in the initial-state sector}
\label{app:softsubtraction}

In the initial-state sector, the soft singularity is subtracted
locally in $w$, over the range $0<w<h_w$. Here,
$h_w=\min(W,\xi_{\mathrm{S,cut}})$, with $W=1-x_a^{\mathrm{B}}$ the
upper limit of $w$, see eq.~\eqref{eq:support}, and
$\xi_{\mathrm{S,cut}}$ a parameter that delimits the range in which
the soft counterterm is subtracted numerically. The integrated soft
counterterms of \mgamc, instead, correspond to a subtraction in $\xi$,
up to the cutoff $\xi_{\mathrm{cut}}$ of
ref.~\cite{Frixione:1995ms}. The two parameters are independent: also
with the default FKS maps, the numerical subtraction range need not
extend to $\xi_{\mathrm{cut}}$, and the difference is compensated by a
finite term, so that the results depend on neither parameter. With the
local map, this finite term also accounts for the change of variable
from $\xi$ to $w$. To derive it, consider the integral over the gluon
energy at fixed Born configuration and gluon direction.
In $4-2\epsilon$ dimensions,
the soft singularity enters with the measure
$\xi^{-1-2\epsilon}\dd\xi$, which near the soft limit becomes
$a^{-2\epsilon}w^{-1-2\epsilon}\dd w$, with $a$ deduced in section \ref{app:radvariables}. We write the real-emission
contribution as $a^{-2\epsilon}F(w)\,w^{-1-2\epsilon}\dd w$, where
$F$ is regular at $w=0$, and $F_0=F(0)$ is given by the soft limit of
the real-emission matrix element. Expanding in $\epsilon$, one finds
\begin{align}
 a^{-2\epsilon}\int_0^W\!\dd w\,\frac{F(w)}{w^{1+2\epsilon}}
 ={}&-\frac{F_0}{2\epsilon}+F_0\log\xi_{\mathrm{cut}}
 +\int_0^W\!\frac{\dd w}{w}
       \left[F(w)-F_0\,\Theta(h_w-w)\right]\nonumber\\
 &+F_0\log\frac{a h_w}{\xi_{\mathrm{cut}}}
 +\order{\epsilon}\,.
 \label{eq:softreference}
\end{align}
The first two terms on the right-hand side are those of the standard
integrated soft counterterm, and the third term is the real-emission
contribution with the soft counterterm subtracted locally in $w$.
The
last term combines this finite term with the remainder of the change
of variable from $\xi$ to $w$: for $a=1$, it is the finite term of the
default FKS maps, and for $h_w=\xi_{\mathrm{cut}}$ it reduces to
$F_0\log a$. We add it to the $\clS$ events, see
eq.~\eqref{eq:SHsums}. Since both $F_0$ and $a$ depend on the
direction of the gluon, it is integrated numerically together with the
other contributions to the $\clS$ events, for which it is distributed
uniformly over $0<w<h_w$.  Eq.~\eqref{eq:softreference} is an identity
for any value of $\xi_{\mathrm{cut}}$, which enters only its second
and last terms and cancels in their sum.
In particular, the soft reference value $w=\xi_{\mathrm{cut}}/a$,
obtained from the leading-power relation $\xi\simeq aw$, need not
lie in the subtraction range, nor in the physical range $w<W$: when $\xi_{\mathrm{cut}}/a>h_w$, as for Born configurations
with $x_a^{\mathrm{B}}$ close to one, the last term is negative and
accounts for the part of the analytic integral that lies beyond the
subtraction range. The same happens in the standard subtraction of
initial-state radiation, where the upper limit of $\xi$ can be smaller
than $\xi_{\mathrm{cut}}$. The standard integrated soft counterterms
can therefore be used without any restriction on $\xi_{\mathrm{cut}}$.
In the collinear limit of the gluon and the incoming parton, $\xi=w$
and $a=1$, so that the integrated collinear counterterms and the PDF
counterterms remain unchanged. The finite remainder belongs to the FKS
subtraction only; it does not enter the G-function replacements of
section~\ref{sec:Gfunctions}.

\subsection{Common soft limit of the \texorpdfstring{$\clS$}{S}-event contributions}
\label{app:commonsoft}

To evaluate the soft limits of the contributions to an $\clS$ event at
the same configuration (see section~\ref{sec:sectorsums}), we generate
the direction of the soft gluon once, in the Born centre-of-mass frame,
and transform it to the frame of each FKS sector, including the
corresponding Jacobian. The physical energies of the soft gluon are
matched in the soft limit as well.
Let $\rho\in[0,1]$ be the variable used to generate the gluon energy
in the common parametrisation, and $\rho'\in[0,1]$ the corresponding
variable in a given FKS sector. At fixed gluon direction, suppose
that the soft energies behave as $E_{\mathrm{common}}\simeq\kappa\rho^2$
and $E_{\mathrm{sector}}\simeq c\kappa\rho'^2$, where $c>0$ is the
ratio of the soft-energy coefficients, with both energies evaluated
in the same frame. Matching these energies therefore requires
$\rho'^2\simeq\rho^2/c$ near the soft limit. We implement this relation
through the following bijection of the unit interval:
\begin{equation}
  \rho'=\frac{\rho}{\sqrt{c\,(1-\rho^2)+\rho^2}}\,,
  \qquad
  \frac{\dd\rho'}{\dd\rho}
  =\frac{c}{\left[c\,(1-\rho^2)+\rho^2\right]^{3/2}}\,.
  \label{eq:commonsoft}
\end{equation}
This mapping preserves the endpoints and ensures that the two
parametrisations generate the same gluon energy to leading power
in the soft limit. This is needed because, without G functions,
the soft singularities cancel only in the sum over the sectors.
At a common gluon direction, the soft contribution of sector
$\beta$ is of the form $\omega_\beta\,\dd\rho/\rho$, with
$\sum_\beta\omega_\beta=0$. If the sectors instead generated
energies $E_\beta\simeq\kappa_\beta\rho^2$ with different coefficients
$\kappa_\beta$, a common cutoff on $\rho$ would correspond to
different physical energy cutoffs in the different sectors.
Although the divergent terms would still cancel, this mismatch
would introduce a finite contribution proportional to
$\sum_\beta\omega_\beta\log\kappa_\beta$ relative to a prescription
with a common energy cutoff. Matching the soft-energy coefficients
avoids this mismatch. The $\clH$ events retain the variables of
their own FKS sector.

\subsection{Implementation of the sector sums}
\label{app:sums}

Each term in eq.~\eqref{eq:SHsums} is evaluated with the phase-space
parametrisation, Jacobian, Born configuration and parton luminosity of
its own FKS sector. The MC counterterm $M_\beta$ uses the luminosity
of the real-emission configuration,
$f_a(x_a^{\mathrm{B}}/z,\mu_F)\,f_b(x_b^{\mathrm{B}},\mu_F)$, with $a$
the incoming parton of dipole $j$ in the real-emission configuration
and $b$ the other incoming parton. This also holds in the final-state
sector, $r=\mathrm{F}$, since the shower generates the emission off
both ends of an IF dipole by backward evolution. The factor $1/z$ of
the backward evolution is already included in the densities of
eqs.~\eqref{eq:stockdensity} and~\eqref{eq:gqqdensity}. The FKS
counterterms in the G-function replacement, instead, keep their own
luminosities and measures. In the $\clH$ events, the MC counterterms of
all sectors $\beta$ are evaluated at the real-emission configuration
generated in sector $\alpha$, each with its own Born configuration,
luminosity and starting-scale bounds $\mu_1$ and $\mu_2$, and they are
converted to the phase-space measure of sector $\alpha$. The resulting
$\clH$ event has the colour flow and the shower starting scale assigned
in sector $\alpha$. Integrated over the real-emission phase space, the
MC counterterms of the $\clH$ events cancel those of the $\clS$ events,
so that they do not change the total cross section.

\section{Implementation of the kernel corrections in Pythia8}
\label{app:pythia}

\begin{table}[t]
  \centering
  \begin{tabular}{@{}ll@{}}
    \toprule
    This paper & \pythia (\code{SimpleSpaceShower.cc})\\
    \midrule
    $z$ & \code{z}, the backward-evolution momentum fraction\\
    $Q^2$ & \code{Q2}, the space-like virtuality $-(p_a-k)^2$\\
    $\zeta$ & \code{z1}${}=1-zQ^2/(m_{\mathrm{dip}}^2-m_f^2)$\\
    $D$ & \code{m2ColPair - m2ColPartner}, i.e., $m_{\mathrm{dip}}^2-m_f^2$\\
    $wQ^2$ & \code{pT2}, the evolution variable $p^2_{\perp\mathrm{evol}}$\\
    $\kt^2$ & \code{pT2corr}, the transverse momentum of the emission\\
    \bottomrule
  \end{tabular}
  \caption{Correspondence between the variables of this paper and those
    of the IF branchings with \code{SpaceShower:dipoleRecoil = on} in
    \textsc{Pythia}~8.318.}
  \label{tab:pythiavariables}
\end{table}

Both corrections $r_q$ and $r_t$ of section~\ref{sec:patches} are implemented as
additional factors of the acceptance weight of a trial branching in
the backward evolution, in \code{SimpleSpaceShower.cc}, before the
branching is accepted. The correspondence of the variables is given in
table~\ref{tab:pythiavariables}. The corrections are controlled by two
new flags, both switched off by default,
\begin{flushleft}
  \code{SpaceShower:IFquarkCollinearCorrection = on}\,,\qquad
  \code{SpaceShower:IFtopSoftCorrection = on}\,,
\end{flushleft}
where we use the latter only together with the former. The former
multiplies the weight, for a $q\to qg$ branching of an incoming quark
whose colour partner is an outgoing quark or antiquark, by
\begin{flushleft}
  \code{double z1 = 1.\ - z * Q2 / (m2ColPair - m2ColPartner);}\\
  \code{wt *= (pow2(z) + pow2(z1)) / (1.\ + pow2(z));}
\end{flushleft}
which is $r_q=(z^2+\zeta^2)/(1+z^2)$ of eq.~\eqref{eq:rq}. The
second multiplies the weight, in addition, by
\begin{flushleft}
  \code{wt *= pT2corr / (pT2 * z1);}
\end{flushleft}
which is $r_t=\kt^2/(wQ^2\zeta)$ of eq.~\eqref{eq:rt}, for a branching
in which the incoming quark keeps its flavour and emits a gluon, and in
which the colour partner is an outgoing top quark or antitop quark. The
recoil kinematics, the masses, the thresholds and all other
branchings are unchanged. In \mgamc, the corresponding MC counterterms
are selected with two flags in \code{FKS\_params.dat}, which also set
the corresponding \pythia flags in the shower steering file.

\section{Comparison with LO+PS predictions}
\label{app:lops}

Across the four NLO+PS predictions presented in section~\ref{sec:results} and summarised in table~\ref{tab:predictions}, changes to the shower are accompanied by corresponding changes to the MC counterterms.
To show the effects of
the shower alone, we have generated the corresponding leading-order
predictions matched to the parton shower (LO+PS): for each of the four
predictions, $10^6$ Born-level events
with the setup of section~\ref{sec:setup} are showered with the same
\pythia build and settings as the corresponding NLO+PS sample. At this
accuracy, all radiation is generated by the shower, and there are no
MC counterterms or G functions: the four predictions differ only in
the recoil scheme and, for the three local-recoil ones, in the kernel
corrections. The Born events are showered from the upper limit $\mu_2$
of the range of starting scales of eq.~\eqref{eq:damping}, without
damping, which on average is about twice the starting scale of the
$\clS$ events of the NLO+PS samples. The LO cross section is about
$2\%$ larger than the NLO one.

\begin{figure}[tp]
  \centering
  \includegraphics[width=0.49\textwidth]{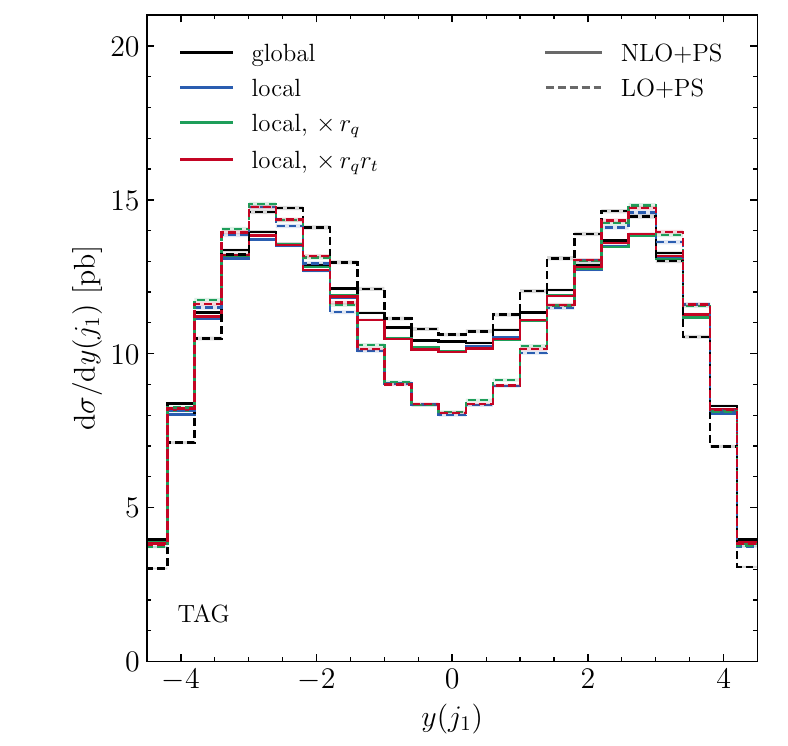}\hfill
  \includegraphics[width=0.49\textwidth]{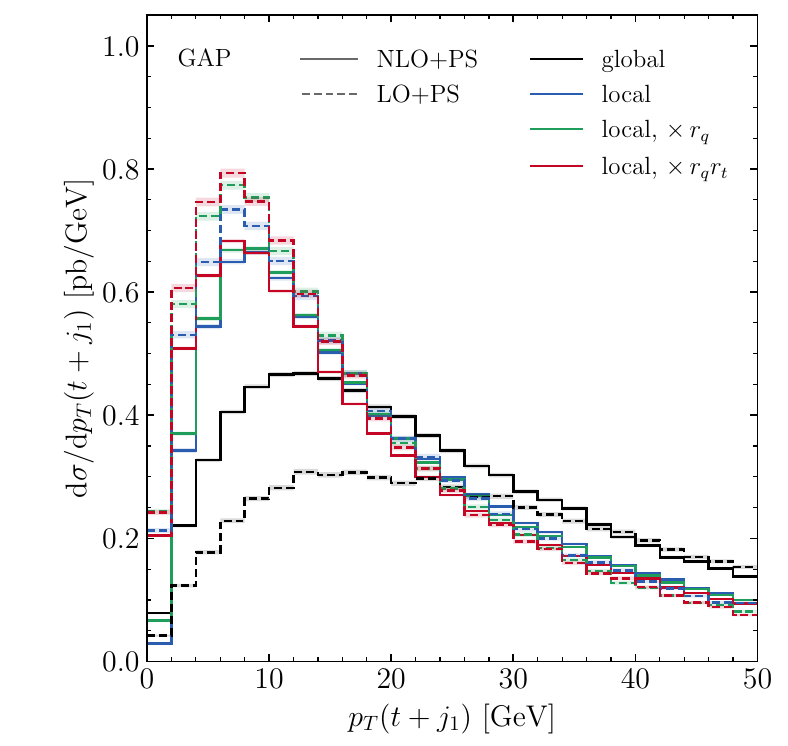}
  \caption{Rapidity of the leading jet in the TAG selection (left),
    and transverse momentum of the system of the top quark and the
    leading jet in the GAP selection (right), for the four predictions
    at NLO+PS (solid lines; the predictions of
    figures~\ref{fig:inclusive} and~\ref{fig:recoil}) and at LO+PS
    (dashed lines). The bands show the statistical uncertainties.}
  \label{fig:lo_system}
\end{figure}

\begin{figure}[tp]
  \centering
  \includegraphics[width=0.49\textwidth]{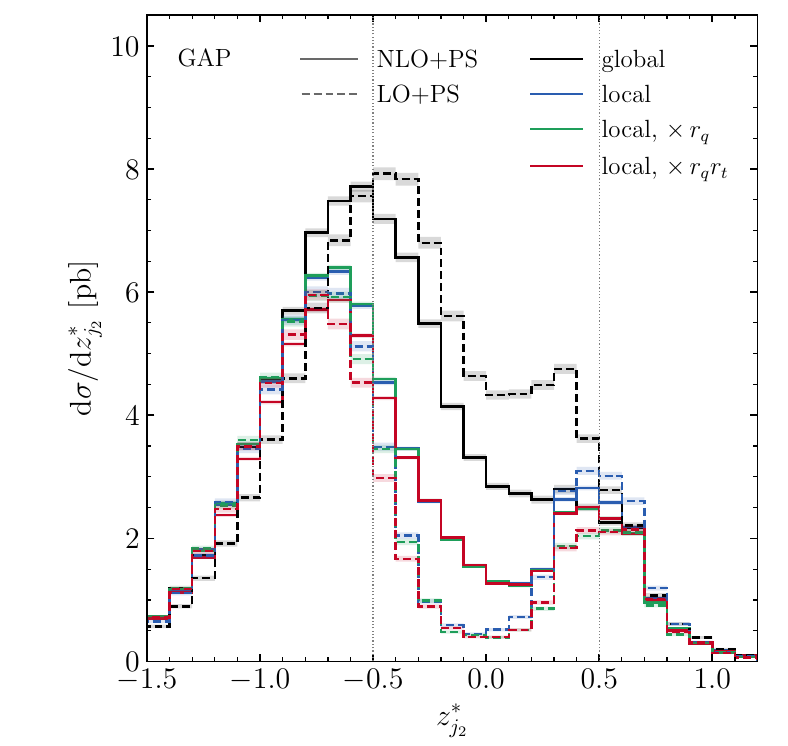}\hfill
  \includegraphics[width=0.49\textwidth]{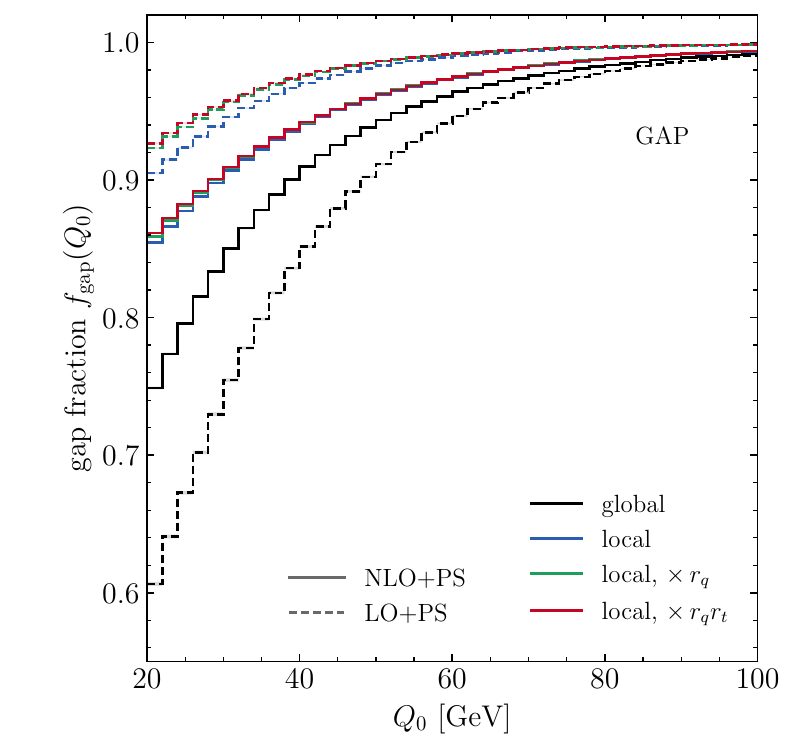}
  \caption{As figure~\ref{fig:lo_system}, for the oriented Zeppenfeld
    variable of the second jet, eq.~\eqref{eq:zstar}, with
    $|y(j_1)-y(t)|>1$ (left), and the gap fraction as a function of
    the veto scale $Q_0$ (right), both in the GAP selection, see
    figures~\ref{fig:zstar} and~\ref{fig:veto}.}
  \label{fig:lo_gap}
\end{figure}

The predictions of the two accuracies are compared in
figures~\ref{fig:lo_system} and~\ref{fig:lo_gap}. At LO+PS, the recoil
scheme also affects observables that the matched predictions describe
at NLO accuracy: with local recoil, for example, the leading jet is
less central than with global recoil (figure~\ref{fig:lo_system},
left). As expected, the matching removes most of this dependence. For
the radiation between the top quark and the leading jet, shown in
figure~\ref{fig:lo_gap}, the difference between global and local
recoil is much larger at LO+PS than at NLO+PS, and the NLO+PS
predictions lie between the LO+PS ones: with respect to the shower
alone, the matching reduces this radiation for global recoil and
increases it for local recoil.

The three local-recoil predictions at LO+PS show the effects of the kernel corrections on the shower itself, without MC
counterterms or G functions. The $r_q$ correction
reduces the rate of second jets close to the leading jet and in the
rapidity interval between the top quark and the leading jet
(figure~\ref{fig:lo_gap}, left), considerably more than at NLO+PS,
where the second jet is described at LO accuracy by the real-emission
matrix elements for all predictions. The $r_t$ correction slightly
reduces the rate of second jets close to the top quark, by a similar
amount at both accuracies. At small transverse momenta of the
top-quark--leading-jet system (figure~\ref{fig:lo_system}, right), the
three local-recoil predictions are close to each other at LO+PS: the
$r_t$ correction increases the fraction $F_{<5}$ of
eq.~\eqref{eq:lowrecoilfrac} by a few per cent only, compared to about
$50\%$ at NLO+PS. The large effect at NLO+PS is therefore not due to
the change of the shower radiation by the $r_t$ correction, but to the
matching, i.e., to the different MC counterterms of the two
predictions: the \loc and \locq predictions, whose MC counterterms
contain G functions and which depend strongly on the G-function width
in this region, see section~\ref{sec:gwidth}, lie well below their
LO+PS counterparts, whereas the \locqt prediction, which needs no G
functions, is much closer to its LO+PS counterpart.

\clearpage

\bibliographystyle{JHEP}
\bibliography{references}

@article{Frixione:2002ik,
    author = "Frixione, Stefano and Webber, Bryan R.",
    title = "{Matching NLO QCD computations and parton shower simulations}",
    eprint = "hep-ph/0204244",
    archivePrefix = "arXiv",
    reportNumber = "CAVENDISH-HEP-02-01, LAPTH-905-02, GEF-TH-2-2002",
    doi = "10.1088/1126-6708/2002/06/029",
    journal = "JHEP",
    volume = "06",
    pages = "029",
    year = "2002"
}

@article{Nason:2004rx,
    author = "Nason, Paolo",
    title = "{A New method for combining NLO QCD with shower Monte Carlo algorithms}",
    eprint = "hep-ph/0409146",
    archivePrefix = "arXiv",
    reportNumber = "BICOCCA-FT-04-11",
    doi = "10.1088/1126-6708/2004/11/040",
    journal = "JHEP",
    volume = "11",
    pages = "040",
    year = "2004"
}

@article{Frixione:2007vw,
    author = "Frixione, Stefano and Nason, Paolo and Oleari, Carlo",
    title = "{Matching NLO QCD computations with Parton Shower simulations: the POWHEG method}",
    eprint = "0709.2092",
    archivePrefix = "arXiv",
    primaryClass = "hep-ph",
    reportNumber = "BICOCCA-FT-07-9, GEF-TH-21-2007",
    doi = "10.1088/1126-6708/2007/11/070",
    journal = "JHEP",
    volume = "11",
    pages = "070",
    year = "2007"
}

@article{Alioli:2010xd,
    author = "Alioli, Simone and Nason, Paolo and Oleari, Carlo and Re, Emanuele",
    title = "{A general framework for implementing NLO calculations in shower Monte Carlo programs: the POWHEG BOX}",
    eprint = "1002.2581",
    archivePrefix = "arXiv",
    primaryClass = "hep-ph",
    reportNumber = "DESY-10-018, SFB-CPP-10-22, IPPP-10-11, DCPT-10-22",
    doi = "10.1007/JHEP06(2010)043",
    journal = "JHEP",
    volume = "06",
    pages = "043",
    year = "2010"
}

@article{Hoeche:2011fd,
    author = "Hoeche, Stefan and Krauss, Frank and Schonherr, Marek and Siegert, Frank",
    title = "{A critical appraisal of NLO+PS matching methods}",
    eprint = "1111.1220",
    archivePrefix = "arXiv",
    primaryClass = "hep-ph",
    reportNumber = "SLAC-PUB-14661, IPPP-11-67, DCPT-11-134, LPN11-58, FR-PHENO-2011-019, MCNET-11-24",
    doi = "10.1007/JHEP09(2012)049",
    journal = "JHEP",
    volume = "09",
    pages = "049",
    year = "2012"
}

@article{Platzer:2011bc,
    author = "Platzer, Simon and Gieseke, Stefan",
    title = "{Dipole Showers and Automated NLO Matching in Herwig++}",
    eprint = "1109.6256",
    archivePrefix = "arXiv",
    primaryClass = "hep-ph",
    reportNumber = "DESY-11-162, KA-TP-24-2011, HERWIG-11-01, MCNET-11-24",
    doi = "10.1140/epjc/s10052-012-2187-7",
    journal = "Eur. Phys. J. C",
    volume = "72",
    pages = "2187",
    year = "2012"
}

@article{Alwall:2014hca,
    author = "Alwall, J. and Frederix, R. and Frixione, S. and Hirschi, V. and Maltoni, F. and Mattelaer, O. and Shao, H. -S. and Stelzer, T. and Torrielli, P. and Zaro, M.",
    title = "{The automated computation of tree-level and next-to-leading order differential cross sections, and their matching to parton shower simulations}",
    eprint = "1405.0301",
    archivePrefix = "arXiv",
    primaryClass = "hep-ph",
    reportNumber = "CERN-PH-TH-2014-064, CP3-14-18, LPN14-066, MCNET-14-09, ZU-TH-14-14",
    doi = "10.1007/JHEP07(2014)079",
    journal = "JHEP",
    volume = "07",
    pages = "079",
    year = "2014"
}

@article{Frederix:2020trv,
    author = "Frederix, R. and Frixione, S. and Prestel, S. and Torrielli, P.",
    title = "{On the reduction of negative weights in MC@NLO-type matching procedures}",
    eprint = "2002.12716",
    archivePrefix = "arXiv",
    primaryClass = "hep-ph",
    reportNumber = "LU-TP 20-09, MCNET-20-08",
    doi = "10.1007/JHEP07(2020)238",
    journal = "JHEP",
    volume = "07",
    pages = "238",
    year = "2020"
}

@article{Frederix:2018nkq,
    author = "Frederix, R. and Frixione, S. and Hirschi, V. and Pagani, D. and Shao, H. -S. and Zaro, M.",
    title = "{The automation of next-to-leading order electroweak calculations}",
    eprint = "1804.10017",
    archivePrefix = "arXiv",
    primaryClass = "hep-ph",
    reportNumber = "Nikhef/2018-015, TUM-HEP-1138/18, NIKHEF-2018-015, TUM-HEP-1138-18",
    doi = "10.1007/JHEP07(2018)185",
    journal = "JHEP",
    volume = "07",
    pages = "185",
    year = "2018",
    note = "[Erratum: JHEP 11, 085 (2021)]"
}

@article{Sjostrand:2004ef,
    author = "Sjostrand, T. and Skands, Peter Z.",
    title = "{Transverse-momentum-ordered showers and interleaved multiple interactions}",
    eprint = "hep-ph/0408302",
    archivePrefix = "arXiv",
    reportNumber = "LU-TP-04-29",
    doi = "10.1140/epjc/s2004-02084-y",
    journal = "Eur. Phys. J. C",
    volume = "39",
    pages = "129--154",
    year = "2005"
}

@article{Bierlich:2022pfr,
    author = "Bierlich, Christian and others",
    title = "{A comprehensive guide to the physics and usage of PYTHIA 8.3}",
    eprint = "2203.11601",
    archivePrefix = "arXiv",
    primaryClass = "hep-ph",
    reportNumber = "LU-TP 22-16, MCNET-22-04, FERMILAB-PUB-22-227-SCD",
    doi = "10.21468/SciPostPhysCodeb.8",
    journal = "SciPost Phys. Codeb.",
    volume = "2022",
    pages = "8",
    year = "2022"
}

@article{Jager:2020hkz,
    author = {J{\"a}ger, Barbara and Karlberg, Alexander and Pl{\"a}tzer, Simon and Scheller, Johannes and Zaro, Marco},
    title = "{Parton-shower effects in Higgs production via Vector-Boson Fusion}",
    eprint = "2003.12435",
    archivePrefix = "arXiv",
    primaryClass = "hep-ph",
    reportNumber = "OUTP-20-01P, MCNET-20-14, UWTHPH 2020-4, TIF-UNIMI-2020-10,
  VBSCAN-PUB-01-20, TIF-UNIMI-2020-10, VBSCAN-PUB-01-20",
    doi = "10.1140/epjc/s10052-020-8326-7",
    journal = "Eur. Phys. J. C",
    volume = "80",
    number = "8",
    pages = "756",
    year = "2020"
}

@article{Hoche:2021mkv,
    author = {H{\"o}che, Stefan and Mrenna, Stephen and Payne, Shay and Preuss, Christian Tobias and Skands, Peter},
    title = "{A Study of QCD Radiation in VBF Higgs Production with Vincia and Pythia}",
    eprint = "2106.10987",
    archivePrefix = "arXiv",
    primaryClass = "hep-ph",
    reportNumber = "FERMILAB-PUB-21-289-SCD-T, MCNET-21-11",
    doi = "10.21468/SciPostPhys.12.1.010",
    journal = "SciPost Phys.",
    volume = "12",
    number = "1",
    pages = "010",
    year = "2022"
}

@article{Frixione:2013mta,
    author = "Frixione, Stefano and Torrielli, Paolo and Zaro, Marco",
    title = "{Higgs production through vector-boson fusion at the NLO matched with parton showers}",
    eprint = "1304.7927",
    archivePrefix = "arXiv",
    primaryClass = "hep-ph",
    reportNumber = "CERN-PH-TH-2013-086",
    doi = "10.1016/j.physletb.2013.08.030",
    journal = "Phys. Lett. B",
    volume = "726",
    pages = "273--282",
    year = "2013"
}

@article{Cabouat:2017rzi,
    author = {Cabouat, Baptiste and Sj{\"o}strand, Torbj{\"o}rn},
    title = "{Some Dipole Shower Studies}",
    eprint = "1710.00391",
    archivePrefix = "arXiv",
    primaryClass = "hep-ph",
    reportNumber = "MCNET-17-14, LU-TP-17-28",
    doi = "10.1140/epjc/s10052-018-5645-z",
    journal = "Eur. Phys. J. C",
    volume = "78",
    number = "3",
    pages = "226",
    year = "2018"
}

@article{Dasgupta:2018nvj,
    author = "Dasgupta, Mrinal and Dreyer, Fr{\'e}d{\'e}ric A. and Hamilton, Keith and Monni, Pier Francesco and Salam, Gavin P.",
    title = "{Logarithmic accuracy of parton showers: a fixed-order study}",
    eprint = "1805.09327",
    archivePrefix = "arXiv",
    primaryClass = "hep-ph",
    reportNumber = "CERN-TH-2018-113",
    doi = "10.1007/JHEP09(2018)033",
    journal = "JHEP",
    volume = "09",
    pages = "033",
    year = "2018",
    note = "[Erratum: JHEP 03, 083 (2020)]"
}

@article{Bewick:2019rbu,
    author = "Bewick, Gavin and Ferrario Ravasio, Silvia and Richardson, Peter and Seymour, Michael H.",
    title = "{Logarithmic accuracy of angular-ordered parton showers}",
    eprint = "1904.11866",
    archivePrefix = "arXiv",
    primaryClass = "hep-ph",
    reportNumber = "MAN/HEP/2019/003, CERN-TH-2019-047, MCnet-19-08, IPPP/19/30",
    doi = "10.1007/JHEP04(2020)019",
    journal = "JHEP",
    volume = "04",
    pages = "019",
    year = "2020"
}

@article{Dasgupta:2020fwr,
    author = "Dasgupta, Mrinal and Dreyer, Fr{\'e}d{\'e}ric A. and Hamilton, Keith and Monni, Pier Francesco and Salam, Gavin P. and Soyez, Gregory",
    title = "{Parton showers beyond leading logarithmic accuracy}",
    eprint = "2002.11114",
    archivePrefix = "arXiv",
    primaryClass = "hep-ph",
    reportNumber = "CERN-TH-2020-026",
    doi = "10.1103/PhysRevLett.125.052002",
    journal = "Phys. Rev. Lett.",
    volume = "125",
    number = "5",
    pages = "052002",
    year = "2020"
}

@article{Forshaw:2020wrq,
    author = {Forshaw, Jeffrey R. and Holguin, Jack and Pl{\"a}tzer, Simon},
    title = "{Building a consistent parton shower}",
    eprint = "2003.06400",
    archivePrefix = "arXiv",
    primaryClass = "hep-ph",
    reportNumber = "MAN/HEP/2020/002, UWTHPH-2020-8, MCnet-20-11",
    doi = "10.1007/JHEP09(2020)014",
    journal = "JHEP",
    volume = "09",
    pages = "014",
    year = "2020"
}

@article{vanBeekveld:2022zhl,
    author = "van Beekveld, Melissa and Ferrario Ravasio, Silvia and Salam, Gavin P. and Soto-Ontoso, Alba and Soyez, Gregory and Verheyen, Rob",
    title = "{PanScales parton showers for hadron collisions: formulation and fixed-order studies}",
    eprint = "2205.02237",
    archivePrefix = "arXiv",
    primaryClass = "hep-ph",
    reportNumber = "OUTP-22-06P",
    doi = "10.1007/JHEP11(2022)019",
    journal = "JHEP",
    volume = "11",
    pages = "019",
    year = "2022"
}

@article{Herren:2022jej,
    author = {Herren, Florian and H{\"o}che, Stefan and Krauss, Frank and Reichelt, Daniel and Schoenherr, Marek},
    title = "{A new approach to color-coherent parton evolution}",
    eprint = "2208.06057",
    archivePrefix = "arXiv",
    primaryClass = "hep-ph",
    reportNumber = "FERMILAB-PUB-22-556-T, IPPP/22/58, MCNET-22-14",
    doi = "10.1007/JHEP10(2023)091",
    journal = "JHEP",
    volume = "10",
    pages = "091",
    year = "2023"
}

@article{Stelzer:1997ns,
    author = "Stelzer, T. and Sullivan, Z. and Willenbrock, S.",
    title = "{Single top quark production via $W$ - gluon fusion at next-to-leading order}",
    eprint = "hep-ph/9705398",
    archivePrefix = "arXiv",
    doi = "10.1103/PhysRevD.56.5919",
    journal = "Phys. Rev. D",
    volume = "56",
    pages = "5919--5927",
    year = "1997"
}

@article{Harris:2002md,
    author = "Harris, B. W. and Laenen, Eric and Phaf, L. and Sullivan, Z. and Weinzierl, S.",
    title = "{The Fully Differential Single Top Quark Cross-Section in Next to Leading Order QCD}",
    eprint = "hep-ph/0207055",
    archivePrefix = "arXiv",
    reportNumber = "RMU-SEMS-011002, NIKHEF-2002-005, ITP-2002-29, FERMILAB-PUB-02-134-T, UPRF-2002-10",
    doi = "10.1103/PhysRevD.66.054024",
    journal = "Phys. Rev. D",
    volume = "66",
    pages = "054024",
    year = "2002"
}

@article{Campbell:2004ch,
    author = "Campbell, John M. and Ellis, R. Keith and Tramontano, Francesco",
    title = "{Single top production and decay at next-to-leading order}",
    eprint = "hep-ph/0408158",
    archivePrefix = "arXiv",
    reportNumber = "ANL-HEP-PR-04-70, FERMILAB-PUB-04-134-T, DSF-22-2004",
    doi = "10.1103/PhysRevD.70.094012",
    journal = "Phys. Rev. D",
    volume = "70",
    pages = "094012",
    year = "2004"
}

@article{Campbell:2009ss,
    author = "Campbell, John M. and Frederix, Rikkert and Maltoni, Fabio and Tramontano, Francesco",
    title = "{Next-to-Leading-Order Predictions for t-Channel Single-Top Production at Hadron Colliders}",
    eprint = "0903.0005",
    archivePrefix = "arXiv",
    primaryClass = "hep-ph",
    doi = "10.1103/PhysRevLett.102.182003",
    journal = "Phys. Rev. Lett.",
    volume = "102",
    pages = "182003",
    year = "2009"
}

@article{Brucherseifer:2014ama,
    author = "Brucherseifer, Mathias and Caola, Fabrizio and Melnikov, Kirill",
    title = "{On the NNLO QCD corrections to single-top production at the LHC}",
    eprint = "1404.7116",
    archivePrefix = "arXiv",
    primaryClass = "hep-ph",
    reportNumber = "SFB-CPP-14-23",
    doi = "10.1016/j.physletb.2014.06.075",
    journal = "Phys. Lett. B",
    volume = "736",
    pages = "58--63",
    year = "2014"
}

@article{Berger:2016oht,
    author = "Berger, Edmond L. and Gao, Jun and Yuan, C. -P. and Zhu, Hua Xing",
    title = "{NNLO QCD Corrections to t-channel Single Top-Quark Production and Decay}",
    eprint = "1606.08463",
    archivePrefix = "arXiv",
    primaryClass = "hep-ph",
    doi = "10.1103/PhysRevD.94.071501",
    journal = "Phys. Rev. D",
    volume = "94",
    number = "7",
    pages = "071501",
    year = "2016"
}

@article{Campbell:2020fhf,
    author = "Campbell, John and Neumann, Tobias and Sullivan, Zack",
    title = "{Single-top-quark production in the $t$-channel at NNLO}",
    eprint = "2012.01574",
    archivePrefix = "arXiv",
    primaryClass = "hep-ph",
    reportNumber = "FERMILAB-PUB-20-608-T, IIT-CAPP-20-05",
    doi = "10.1007/JHEP02(2021)040",
    journal = "JHEP",
    volume = "02",
    pages = "040",
    year = "2021"
}

@article{Bronnum-Hansen:2022tmr,
    author = "Br{\o}nnum-Hansen, Christian and Melnikov, Kirill and Quarroz, J{\'e}r{\'e}mie and Signorile-Signorile, Chiara and Wang, Chen-Yu",
    title = "{Non-factorisable contribution to t-channel single-top production}",
    eprint = "2204.05770",
    archivePrefix = "arXiv",
    primaryClass = "hep-ph",
    reportNumber = "TTP22-021, P3H-22-035",
    doi = "10.1007/JHEP06(2022)061",
    journal = "JHEP",
    volume = "06",
    pages = "061",
    year = "2022"
}

@article{Frederix:2019ubd,
    author = "Frederix, Rikkert and Pagani, Davide and Tsinikos, Ioannis",
    title = "{Precise predictions for single-top production: the impact of EW corrections and QCD shower on the $t$-channel signature}",
    eprint = "1907.12586",
    archivePrefix = "arXiv",
    primaryClass = "hep-ph",
    reportNumber = "LU-TP 19-29, TUM-HEP-1216/19",
    doi = "10.1007/JHEP09(2019)122",
    journal = "JHEP",
    volume = "09",
    pages = "122",
    year = "2019"
}

@article{Frixione:2005vw,
    author = "Frixione, Stefano and Laenen, Eric and Motylinski, Patrick and Webber, Bryan R.",
    title = "{Single-top production in MC@NLO}",
    eprint = "hep-ph/0512250",
    archivePrefix = "arXiv",
    reportNumber = "CAVENDISH-HEP-05-24, GEF-TH-12-2005, ITP-UU-05-57, NIKHEF-2005-026",
    doi = "10.1088/1126-6708/2006/03/092",
    journal = "JHEP",
    volume = "03",
    pages = "092",
    year = "2006"
}

@article{Alioli:2009je,
    author = "Alioli, Simone and Nason, Paolo and Oleari, Carlo and Re, Emanuele",
    title = "{NLO single-top production matched with shower in POWHEG: s- and t-channel contributions}",
    eprint = "0907.4076",
    archivePrefix = "arXiv",
    primaryClass = "hep-ph",
    doi = "10.1088/1126-6708/2009/09/111",
    journal = "JHEP",
    volume = "09",
    pages = "111",
    year = "2009",
    note = "[Erratum: JHEP 02, 011 (2010)]"
}

@article{Frederix:2012dh,
    author = "Frederix, Rikkert and Re, Emanuele and Torrielli, Paolo",
    title = "{Single-top t-channel hadroproduction in the four-flavour scheme with POWHEG and aMC@NLO}",
    eprint = "1207.5391",
    archivePrefix = "arXiv",
    primaryClass = "hep-ph",
    reportNumber = "ZU-TH-14-12, IPPP-12-54, DCPT-12-108, CERN-PH-TH-2012-206, MCNET-12-10, LPN12-084",
    doi = "10.1007/JHEP09(2012)130",
    journal = "JHEP",
    volume = "09",
    pages = "130",
    year = "2012"
}

@article{Frederix:2016rdc,
    author = "Frederix, Rikkert and Frixione, Stefano and Papanastasiou, Andrew S. and Prestel, Stefan and Torrielli, Paolo",
    title = "{Off-shell single-top production at NLO matched to parton showers}",
    eprint = "1603.01178",
    archivePrefix = "arXiv",
    primaryClass = "hep-ph",
    reportNumber = "CAVENDISH-HEP-16-03, TUM-HEP-1037-16",
    doi = "10.1007/JHEP06(2016)027",
    journal = "JHEP",
    volume = "06",
    pages = "027",
    year = "2016"
}

@article{vanBeekveld:2026mjv,
    author = "van Beekveld, Melissa and van Bijleveld, Robin and Ferrario Ravasio, Silvia and Jezo, Tomas and Saracco, Tommaso",
    title = "{A Powheg generator for $t$- and $s$-channel single-top production and decay including non-resonant effects}",
    eprint = "2610.03878",
    archivePrefix = "arXiv",
    primaryClass = "hep-ph",
    reportNumber = "Nikhef 2026-010, MS-TP-26-24",
    month = "10",
    year = "2026"
}

@article{CMS:2018lgn,
    author = "Sirunyan, Albert M and others",
    collaboration = "CMS",
    title = "{Measurement of the single top quark and antiquark production cross sections in the $t$ channel and their ratio in proton-proton collisions at $\sqrt{s}=$ 13 TeV}",
    eprint = "1812.10514",
    archivePrefix = "arXiv",
    primaryClass = "hep-ex",
    reportNumber = "CMS-TOP-17-011, CERN-EP-2018-321",
    doi = "10.1016/j.physletb.2019.135042",
    journal = "Phys. Lett. B",
    volume = "800",
    pages = "135042",
    year = "2020"
}

@article{CMS:2019jjp,
    author = "Sirunyan, Albert M and others",
    collaboration = "CMS",
    title = "{Measurement of differential cross sections and charge ratios for t-channel single top quark production in proton{\textendash}proton collisions at $\sqrt{s}=13\,\text {Te}\text {V}$}",
    eprint = "1907.08330",
    archivePrefix = "arXiv",
    primaryClass = "hep-ex",
    reportNumber = "CMS-TOP-17-023, CERN-EP-2019-138",
    doi = "10.1140/epjc/s10052-020-7858-1",
    journal = "Eur. Phys. J. C",
    volume = "80",
    number = "5",
    pages = "370",
    year = "2020"
}

@article{ATLAS:2024ojr,
    author = "Aad, Georges and others",
    collaboration = "ATLAS",
    title = "{Measurement of t-channel production of single top quarks and antiquarks in pp collisions at 13 TeV using the full ATLAS Run 2 data sample}",
    eprint = "2403.02126",
    archivePrefix = "arXiv",
    primaryClass = "hep-ex",
    reportNumber = "CERN-EP-2023-289",
    doi = "10.1007/JHEP05(2024)305",
    journal = "JHEP",
    volume = "05",
    pages = "305",
    year = "2024",
    note = "[Erratum: JHEP 06, 024 (2025)]"
}

@article{Barone:2025jey,
    author = "Barone, Gaetano and others",
    title = "{Higgs production via vector-boson fusion at the LHC}",
    eprint = "2507.22574",
    archivePrefix = "arXiv",
    primaryClass = "hep-ph",
    reportNumber = "LHCHWG-2025-003, CERN-TH-2025-126, FERMILAB-PUB-25-0410-T, FR-PHENO-25-08, MCNET-25-16, TIF-UNIMI-2025-14, TTK-25-19",
    doi = "10.21468/SciPostPhysCommRep.13",
    journal = "SciPost Phys. Comm. Rep.",
    volume = "13",
    month = "7",
    year = "2025"
}

@article{Frederix:2024psm,
    author = "Frederix, Rikkert and Gellersen, Leif and Nasufi, Jasmina",
    title = "{Matrix element corrections in top quark decays for the $t\overline{t}W^{\pm }$ process}",
    eprint = "2402.12893",
    archivePrefix = "arXiv",
    primaryClass = "hep-ph",
    doi = "10.1140/epjc/s10052-024-12737-2",
    journal = "Eur. Phys. J. C",
    volume = "84",
    number = "4",
    pages = "410",
    year = "2024"
}

@article{Schumann:2007mg,
    author = "Schumann, Steffen and Krauss, Frank",
    title = "{A Parton shower algorithm based on Catani-Seymour dipole factorisation}",
    eprint = "0709.1027",
    archivePrefix = "arXiv",
    primaryClass = "hep-ph",
    reportNumber = "DCPT-07-86, IPPP-07-43",
    doi = "10.1088/1126-6708/2008/03/038",
    journal = "JHEP",
    volume = "03",
    pages = "038",
    year = "2008"
}

@article{Platzer:2009jq,
    author = "Platzer, Simon and Gieseke, Stefan",
    title = "{Coherent Parton Showers with Local Recoils}",
    eprint = "0909.5593",
    archivePrefix = "arXiv",
    primaryClass = "hep-ph",
    reportNumber = "HERWIG-09-06, KA-TP-15-2009, MCNET-09-15",
    doi = "10.1007/JHEP01(2011)024",
    journal = "JHEP",
    volume = "01",
    pages = "024",
    year = "2011"
}

@article{Frixione:1995ms,
    author = "Frixione, S. and Kunszt, Z. and Signer, A.",
    title = "{Three jet cross-sections to next-to-leading order}",
    eprint = "hep-ph/9512328",
    archivePrefix = "arXiv",
    reportNumber = "SLAC-PUB-7073, SLAC-PUB-95-7073, ETH-TH-95-42",
    doi = "10.1016/0550-3213(96)00110-1",
    journal = "Nucl. Phys. B",
    volume = "467",
    pages = "399--442",
    year = "1996"
}

@article{Frixione:1997np,
    author = "Frixione, S.",
    title = "{A General approach to jet cross-sections in QCD}",
    eprint = "hep-ph/9706545",
    archivePrefix = "arXiv",
    reportNumber = "ETH-TH-97-14",
    doi = "10.1016/S0550-3213(97)00574-9",
    journal = "Nucl. Phys. B",
    volume = "507",
    pages = "295--314",
    year = "1997"
}

@article{Frederix:2009yq,
    author = "Frederix, Rikkert and Frixione, Stefano and Maltoni, Fabio and Stelzer, Tim",
    title = "{Automation of next-to-leading order computations in QCD: The FKS subtraction}",
    eprint = "0908.4272",
    archivePrefix = "arXiv",
    primaryClass = "hep-ph",
    reportNumber = "CERN-TH-2009-157, CP3-09-39",
    doi = "10.1088/1126-6708/2009/10/003",
    journal = "JHEP",
    volume = "10",
    pages = "003",
    year = "2009"
}

@article{Catani:1996vz,
    author = "Catani, S. and Seymour, M. H.",
    title = "{A General algorithm for calculating jet cross-sections in NLO QCD}",
    eprint = "hep-ph/9605323",
    archivePrefix = "arXiv",
    reportNumber = "CERN-TH-96-029, CERN-TH-96-29",
    doi = "10.1016/S0550-3213(96)00589-5",
    journal = "Nucl. Phys. B",
    volume = "485",
    pages = "291--419",
    year = "1997",
    note = "[Erratum: Nucl.Phys.B 510, 503--504 (1998)]"
}

@article{Catani:2002hc,
    author = "Catani, Stefano and Dittmaier, Stefan and Seymour, Michael H. and Trocsanyi, Zoltan",
    title = "{The Dipole formalism for next-to-leading order QCD calculations with massive partons}",
    eprint = "hep-ph/0201036",
    archivePrefix = "arXiv",
    reportNumber = "CERN-TH-2001-305, DESY-01-099",
    doi = "10.1016/S0550-3213(02)00098-6",
    journal = "Nucl. Phys. B",
    volume = "627",
    pages = "189--265",
    year = "2002"
}

@article{Frixione:2003ei,
    author = "Frixione, Stefano and Nason, Paolo and Webber, Bryan R.",
    title = "{Matching NLO QCD and parton showers in heavy flavor production}",
    eprint = "hep-ph/0305252",
    archivePrefix = "arXiv",
    reportNumber = "BICOCCA-FT-03-11, CAVENDISH-HEP-03-03, CERN-TH-2003-102, GEF-TH-5-2003",
    doi = "10.1088/1126-6708/2003/08/007",
    journal = "JHEP",
    volume = "08",
    pages = "007",
    year = "2003"
}

@article{Norrbin:2000uu,
    author = "Norrbin, E. and Sjostrand, T.",
    title = "{QCD radiation off heavy particles}",
    eprint = "hep-ph/0010012",
    archivePrefix = "arXiv",
    reportNumber = "LU-TP-00-42",
    doi = "10.1016/S0550-3213(01)00099-2",
    journal = "Nucl. Phys. B",
    volume = "603",
    pages = "297--342",
    year = "2001"
}

@article{Frixione:2023hwz,
    author = "Frixione, Stefano and Amoroso, Simone and Mrenna, Stephen",
    title = "{Matrix element corrections in the Pythia8 parton shower in the context of matched simulations at next-to-leading order}",
    eprint = "2308.06389",
    archivePrefix = "arXiv",
    primaryClass = "hep-ph",
    reportNumber = "FERMILAB-PUB-23-413-CSAID",
    doi = "10.1140/epjc/s10052-023-12154-x",
    journal = "Eur. Phys. J. C",
    volume = "83",
    number = "10",
    pages = "970",
    year = "2023"
}

@article{Ball:2012cx,
    author = "Ball, Richard D. and others",
    title = "{Parton distributions with LHC data}",
    eprint = "1207.1303",
    archivePrefix = "arXiv",
    primaryClass = "hep-ph",
    reportNumber = "EDINBURGH-2012-08, IFUM-FT-997, FR-PHENO-2012-014, RWTH-TTK-12-25, CERN-PH-TH-2012-037, SFB-CPP-12-47",
    doi = "10.1016/j.nuclphysb.2012.10.003",
    journal = "Nucl. Phys. B",
    volume = "867",
    pages = "244--289",
    year = "2013"
}

@article{Cacciari:2008gp,
    author = "Cacciari, Matteo and Salam, Gavin P. and Soyez, Gregory",
    title = "{The anti-$k_t$ jet clustering algorithm}",
    eprint = "0802.1189",
    archivePrefix = "arXiv",
    primaryClass = "hep-ph",
    reportNumber = "LPTHE-07-03",
    doi = "10.1088/1126-6708/2008/04/063",
    journal = "JHEP",
    volume = "04",
    pages = "063",
    year = "2008"
}

@article{Cacciari:2011ma,
    author = "Cacciari, Matteo and Salam, Gavin P. and Soyez, Gregory",
    title = "{FastJet User Manual}",
    eprint = "1111.6097",
    archivePrefix = "arXiv",
    primaryClass = "hep-ph",
    reportNumber = "CERN-PH-TH-2011-297",
    doi = "10.1140/epjc/s10052-012-1896-2",
    journal = "Eur. Phys. J. C",
    volume = "72",
    pages = "1896",
    year = "2012"
}

@article{Jezo:2015aia,
    author = "Je{\v{z}}o, Tom{\'a}{\v{s}} and Nason, Paolo",
    title = "{On the Treatment of Resonances in Next-to-Leading Order Calculations Matched to a Parton Shower}",
    eprint = "1509.09071",
    archivePrefix = "arXiv",
    primaryClass = "hep-ph",
    doi = "10.1007/JHEP12(2015)065",
    journal = "JHEP",
    volume = "12",
    pages = "065",
    year = "2015"
}

@article{Jadach:2015mza,
    author = "Jadach, S. and P{\l}aczek, W. and Sapeta, S. and Si{\'o}dmok, A. and Skrzypek, M.",
    title = "{Matching NLO QCD with parton shower in Monte Carlo scheme {\textemdash} the KrkNLO method}",
    eprint = "1503.06849",
    archivePrefix = "arXiv",
    primaryClass = "hep-ph",
    reportNumber = "IFJPAN-IV-2015-1, CERN-PH-TH-2015-061, MCNET-15-06",
    doi = "10.1007/JHEP10(2015)052",
    journal = "JHEP",
    volume = "10",
    pages = "052",
    year = "2015"
}

@article{Jadach:2016qti,
    author = "Jadach, S. and Nail, G. and P{\l}aczek, W. and Sapeta, S. and Siodmok, A. and Skrzypek, M.",
    title = "{Monte Carlo simulations of Higgs-boson production at the LHC with the KrkNLO method}",
    eprint = "1607.06799",
    archivePrefix = "arXiv",
    primaryClass = "hep-ph",
    reportNumber = "IFJPAN-IV-2016-10, MAN-HEP-2016-13, MCNET-16-27, CERN-TH-2016-166, CERN-PH-TH-2016-166, KA-TP-23-2016",
    doi = "10.1140/epjc/s10052-017-4733-9",
    journal = "Eur. Phys. J. C",
    volume = "77",
    number = "3",
    pages = "164",
    year = "2017"
}

@article{Sarmah:2024hdk,
    author = "Sarmah, Pratixan and Si{\'o}dmok, Andrzej and Whitehead, James",
    title = "{KrkNLO matching for colour-singlet processes}",
    eprint = "2409.16417",
    archivePrefix = "arXiv",
    primaryClass = "hep-ph",
    reportNumber = "MCnet-24-14",
    doi = "10.1007/JHEP01(2025)062",
    journal = "JHEP",
    volume = "01",
    pages = "062",
    year = "2025"
}

@article{Sarmah:2025vnb,
    author = "Sarmah, Pratixan and Si{\'o}dmok, Andrzej and Whitehead, James",
    title = "{KrkNLO matching and phenomenology for vector boson processes}",
    eprint = "2511.16605",
    archivePrefix = "arXiv",
    primaryClass = "hep-ph",
    reportNumber = "CERN-TH-2025-231/MCNET-25-26, CERN-TH-2025-231, MCNET-25-26",
    month = "11",
    year = "2025"
}

@article{vanBeekveld:2025lpz,
    author = "van Beekveld, Melissa and Ferrario Ravasio, Silvia and Helliwell, Jack and Karlberg, Alexander and Salam, Gavin P. and Scyboz, Ludovic and Soto-Ontoso, Alba and Soyez, Gregory and Zanoli, Silvia",
    title = "{Logarithmically-accurate and positive-definite NLO shower matching}",
    eprint = "2504.05377",
    archivePrefix = "arXiv",
    primaryClass = "hep-ph",
    reportNumber = "CERN-TH-2025-004, OUTP-25-01P, Nikhef 2025-003",
    doi = "10.1007/JHEP10(2025)038",
    journal = "JHEP",
    volume = "10",
    pages = "038",
    year = "2025"
}

@article{Nason:2007vt,
    author = "Nason, Paolo",
    title = "{MINT: A Computer program for adaptive Monte Carlo integration and generation of unweighted distributions}",
    eprint = "0709.2085",
    archivePrefix = "arXiv",
    primaryClass = "hep-ph",
    reportNumber = "BICOCCA-FT-07-13",
    month = "9",
    year = "2007"
}

@article{Frederix:2023hom,
    author = "Frederix, Rikkert and Torrielli, Paolo",
    title = "{A new way of reducing negative weights in MC@NLO}",
    eprint = "2310.04160",
    archivePrefix = "arXiv",
    primaryClass = "hep-ph",
    doi = "10.1140/epjc/s10052-023-12243-x",
    journal = "Eur. Phys. J. C",
    volume = "83",
    number = "11",
    pages = "1051",
    year = "2023"
}

@article{Carrazza:2018mix,
    author = "Carrazza, Stefano and Frederix, Rikkert and Hamilton, Keith and Zanderighi, Giulia",
    title = "{MINLO t-channel single-top plus jet}",
    eprint = "1805.09855",
    archivePrefix = "arXiv",
    primaryClass = "hep-ph",
    reportNumber = "CERN-TH-2018-124",
    doi = "10.1007/JHEP09(2018)108",
    journal = "JHEP",
    volume = "09",
    pages = "108",
    year = "2018"
}

@article{vanBeekveld:2023chs,
    author = "van Beekveld, Melissa and Ferrario Ravasio, Silvia",
    title = "{Next-to-leading-logarithmic PanScales showers for Deep Inelastic Scattering and Vector Boson Fusion}",
    eprint = "2305.08645",
    archivePrefix = "arXiv",
    primaryClass = "hep-ph",
    reportNumber = "CERN-TH-2023-079, OUTP-23-05P",
    doi = "10.1007/JHEP02(2024)001",
    journal = "JHEP",
    volume = "02",
    pages = "001",
    year = "2024"
}

@article{Rainwater:1996ud,
    author = "Rainwater, David L. and Szalapski, R. and Zeppenfeld, D.",
    title = "{Probing color singlet exchange in $Z$ + two jet events at the CERN LHC}",
    eprint = "hep-ph/9605444",
    archivePrefix = "arXiv",
    reportNumber = "MADPH-96-943, KEK-TH-485, KEK-PREPRINT-96-24",
    doi = "10.1103/PhysRevD.54.6680",
    journal = "Phys. Rev. D",
    volume = "54",
    pages = "6680--6689",
    year = "1996"
}

\end{document}